\documentclass[%
reprint,
superscriptaddress,
amsmath,amssymb,
aps,
prl,
]{revtex4-2}
\usepackage{ragged2e}

\PassOptionsToPackage{colorlinks,allcolors=cyan}{hyperref}
\usepackage{hyperref} 
\usepackage{orcidlink}  
\usepackage[caption=false]{subfig}

\usepackage{graphicx}
\usepackage{dcolumn}
\usepackage{bm}
\usepackage[capitalise]{cleveref}
\usepackage{physics}
\usepackage{xcolor}
\usepackage[printwatermark]{xwatermark}
\usepackage{comment}
\usepackage{mathtools}
\usepackage{bbold}
\usepackage{soul}

\newif\ifSM
\SMtrue
\newif\ifmainText
\mainTexttrue 

\begin{document}
\setlength{\intextsep}{10pt plus 2pt minus 2pt}

\title{Probing the universality class of the three-dimensional Ising-Higgs multicritical point via a cluster kernel sampling algorithm}
 
\author{Omer Paz \orcidlink{0009-0005-3943-5540}}
    \affiliation{Racah Institute of Physics, The Hebrew University of Jerusalem, Jerusalem 91904, Israel}
\author{Snir Gazit \orcidlink{0000-0002-2375-0440}}
    \affiliation{Racah Institute of Physics, The Hebrew University of Jerusalem, Jerusalem 91904, Israel}
    \affiliation{The Fritz Haber Research Center for Molecular Dynamics, The Hebrew University of Jerusalem, Jerusalem 91904, Israel}

\date{\today}

\begin{abstract}
We put forward a Monte Carlo algorithm that suppresses critical slowing down at the multicritical point of the three-dimensional Ising-Higgs model. The key insight is mapping the stochastic sampling to a linear algebra problem of computing a matrix kernel in the joint cluster-manifold representation. We devise a geometrically inspired cluster kernel sampling (CKS) scheme that accomplishes this task at a favorable computational cost. The resulting dynamical exponent is dramatically reduced from $z\approx2.48$ down to $z\approx0.67$. This methodological headway enables access to significantly larger system sizes, up to $L=192$, with controlled statistical errors. We report our numerical estimate for the correlation length exponent to be $1/\nu=1.495(6)$ and the scaling dimension of the duality-symmetry breaking order parameter $x_A=1.231(3)$. Remarkably, our approach enables reliable computation of the Fredenhagen-Marcu order parameter, which is notoriously difficult to obtain using standard local updates.  
\end{abstract}
\maketitle

{\bf Introduction -- } Lattice gauge theories (LGTs) provide a particularly rich platform for studying collective phenomena and critical behavior beyond the conventional Landau-Ginzburg-Wilson theory of symmetry breaking \cite{wen2004quantum,sachdev2023quantum, fradkin1979phase, kitaev2003fault}. A key ingredient in the formulation of LGTs is the presence of a local, rather than global, gauge symmetry. By virtue of Elitzur's theorem, a gauge symmetry cannot be spontaneously broken, and the nature of the associated phase transitions is therefore markedly distinct \cite{elitzur1975impossibility}. A case in point is the Ising-Higgs gauge theory, which exhibits confinement and Higgs transitions associated with the proliferation of flux and charge-like excitations, respectively \cite{fradkin1979phase,somoza2021self}.

In this context, a particularly intriguing scenario, which has attracted a great deal of recent interest, is realized along the self-dual line of the three-dimensional (3D) Ising-Higgs model, where the Higgs and confinement transitions occur in tandem  \cite{wegner2017duality,somoza2021self, serna2024worldsheet, tupitsyn2010topological}. The continuum field theory governing this exotic multicritical point (MCP) remains debated \cite{somoza2021self, Bonati2024,oppenheim2024machine,xu2025critical}. Early studies suggested that the MCP belongs to the 3D XY universality class \cite{bonati2022multicritical,bonati2025three}. However, this identification has a drawback: it fails to account for the mutual statistics between flux and charge quasiparticles \cite{somoza2021self,serna2024worldsheet,xu2025critical, ji2026self}. Moreover, a numerical calculation based on a real-space mutual-information neural estimator found that the conformal field theory spectrum does not contain a current operator, which is in tension with the predicted emergence of a continuous $U(1)$ symmetry \cite{oppenheim2024machine}. Most recently, Ref. \cite{ji2026self} introduced an alternative $SO(4)$ Chern-Simons-Higgs continuum field theory for the MCP, comprising a four-component scalar field coupled to a fluctuating $SO(4)$ gauge field with a Chern-Simons term. Crucially, this field theory does not predict an emergent enlarged symmetry at criticality beyond the discrete self-duality symmetry and is therefore at odds with the XY universality class scenario.

From the numerical perspective, a key obstacle in studies of the 3D Ising-Higgs model is the critical slowing down that plagues Monte Carlo simulations near criticality. The Monte Carlo time required to generate decorrelated samples increases rapidly with system size, which restricts practical simulations to moderate lattice sizes \cite{somoza2021self,bonati2025critical}. Standard approaches such as cluster \cite{wolff1989critical, wolff1989collective, swendsen1987nonuniversal} or worm \cite{prokof2001worm} updates typically rely heavily on the presence of a global symmetry. Their effectiveness, therefore, is restricted to certain pure LGTs \cite{brower1990random,ben1990critical,pizzimenti2025generalized,duncan2025topological}, for which the confinement transition is mappable to models of conventional global symmetry breaking, and they fail in the presence of matter fields. To the best of our knowledge, devising a method to overcome critical slowing down in the Ising-Higgs model remains an open problem of considerable interest in light of recent theoretical proposals.

In this Letter, we put forward an efficient sampling method based on the joint cluster-manifold representation \cite{eldridge2026cellular, zhang2020loop}. The key advancement is the recasting of the Monte Carlo sampling task to a linear algebra problem of computing a matrix kernel, for which we devise an efficient geometrically inspired computational solution. This methodological progress significantly tames critical slowing down and opens the door to accurate simulation of the Ising-Higgs multicriticality on lattices with linear size up to $L=192$. This, in turn, allows us to provide improved estimates of critical data and to compute otherwise challenging observables such as the Fredenhagen-Marcu order parameter \cite{fredenhagen1983charged, fredenhagen1986confinement, xu2025critical}. Lastly, we outline future algorithmic improvements and applications of our approach to a broader family of lattice models.

\begin{figure*}[t]
    \centering
    \subfloat[\label{subfig:lattice}]{%
        \includegraphics[width=0.25\linewidth]{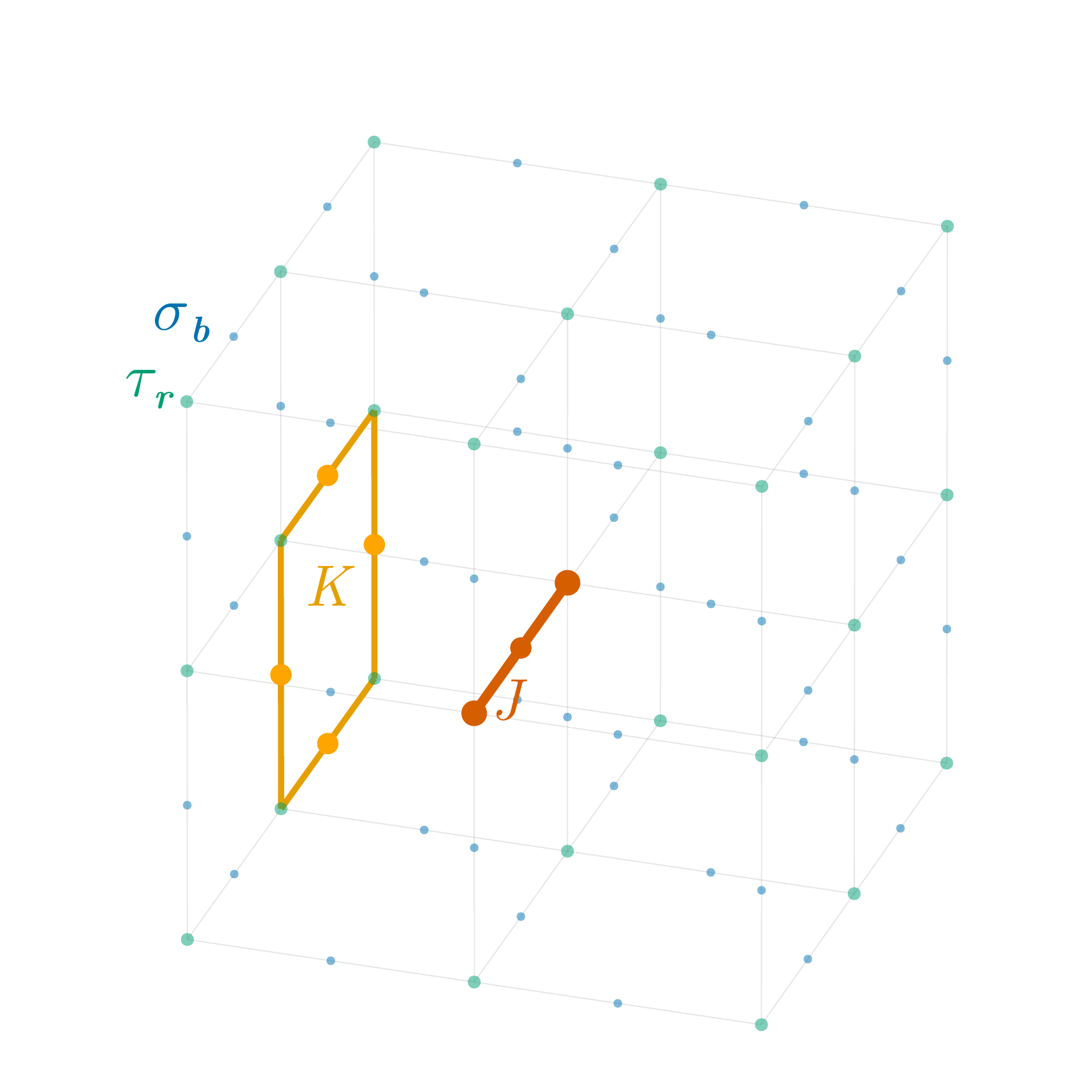}
    }\hfill
    \subfloat[\label{subfig:phasediag}]{%
        \includegraphics[width=0.34\linewidth]{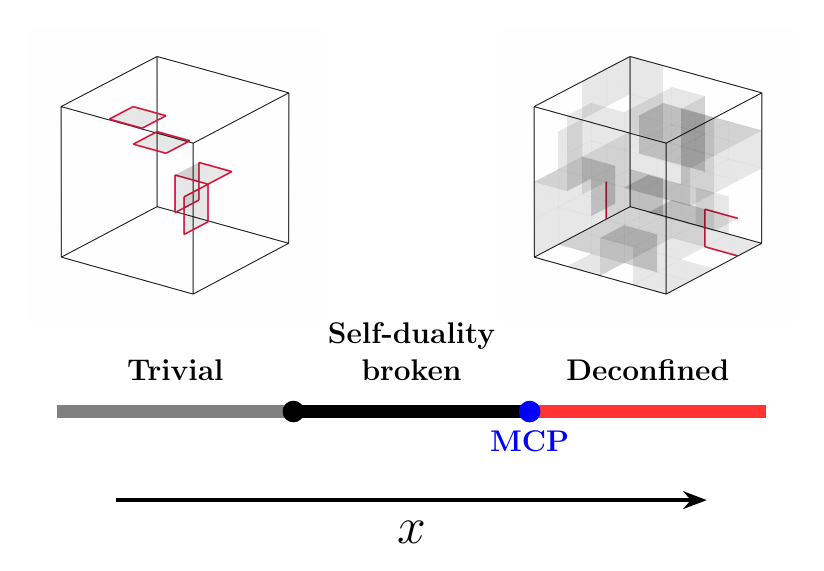}
    }\hfill
    \subfloat[\label{subfig:algo}]{%
        \includegraphics[width=0.39\linewidth]{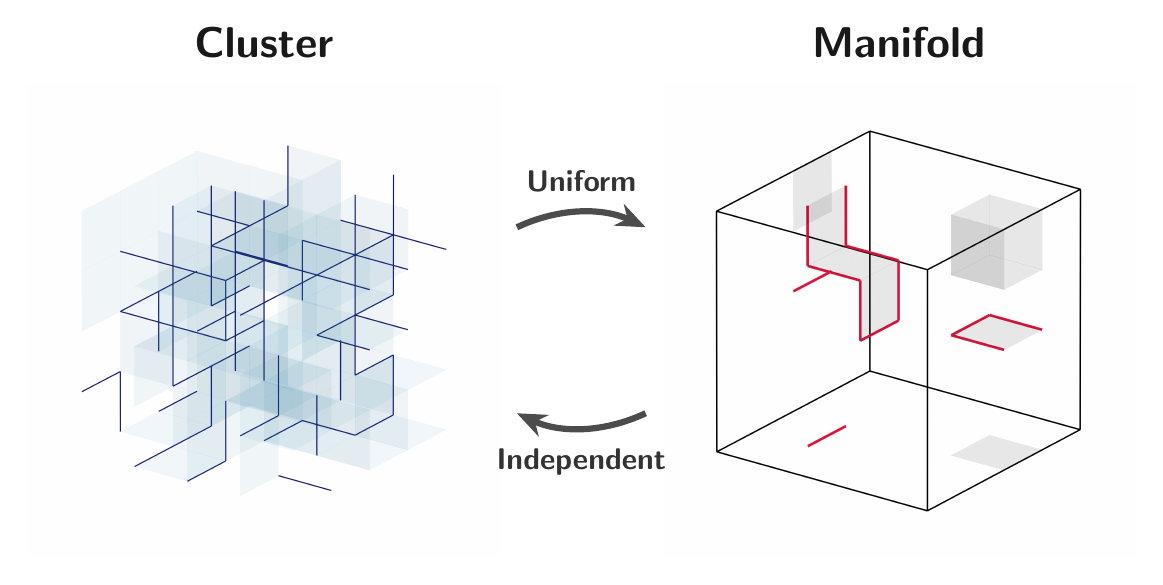}
    }
    
    \caption{ \textbf{(a)} Graphical illustration of the 3D Ising-Higgs model degrees of freedom and interaction terms. \textbf{(b)} Phase diagram along the self-dual line as a function of $x$, shaded plaquettes and red bonds define the manifold structure: (i) the trivial phase ($x\ll1$) associated with localized manifolds; (ii) the deconfined phase ($x\rightarrow1$) characterized by proliferation of extended manifolds; (iii) the intermediate self-duality broken phase. The Higgs-confinement MCP is marked by a blue dot. \textbf{(c)} An illustration of the Monte Carlo scheme: (i) a cluster configuration (left) is defined by a set of active bonds and plaquettes; (ii) a manifold configuration (right) obeys the constraint in \cref{eq:manifold with a boundary}. Given a cluster state, manifolds are sampled uniformly over its support. Given a manifold configuration, clusters are generated by randomly occupying plaquettes and bonds, each sampled independently.}
    \label{fig:model and algo}
\end{figure*}

{\bf Model, phase diagram, and observables -- } We consider the 3D Ising-Higgs theory defined on a cubic lattice with periodic boundary conditions, and a linear dimension $L$ (with volume $V=L^3$), see \cref{subfig:lattice}. Ising matter spins, $\tau_{\mathbf{r}} = \pm 1$, reside on the vertices $\mathbf{r}$, and Ising gauge spins, $\sigma_{\mathbf{b}}= \pm 1$, are defined on the bonds $\mathbf{b}=(\mathbf{r},\mu)$ with $\mu$ being one of the cubic lattice primitive vectors. The action is a sum over the conventional plaquette ($\square$) and bond terms with coupling strengths $K$ and $J$, respectively. The partition function reads \cite{wegner2017duality,kogut1979introduction}:
\begin{equation}
    \label{eq:Ising-Higgs action}
        \mathcal{Z}=\sum_{\{\sigma,\tau \}}\exp\biggl(K\sum_{\square}\prod_{\mathbf{b}\in\square} \sigma_{\mathbf{b}} +J\sum_{\mathbf{b}=(\mathbf{r},\mu)} \tau_{\mathbf{r}} \sigma_{\mathbf{b}}\tau_{\mathbf{r}+\mu} \biggr)
\end{equation}

The action is invariant under local gauge transformations at each site $\mathbf{r}$. Explicitly, for $\eta_{\mathbf{r}}=\pm1$, the action is invariant under the mapping $\tau_{\mathbf{r}}\rightarrow\eta_{\mathbf{r}}\tau_{\mathbf{r}}$ and $\sigma_{\mathbf{r},\mu}\rightarrow\eta_{\mathbf{r}}\eta_{\mathbf{r}+\mu}\sigma_{\mathbf{r},\mu}$. 
In the limit $J\rightarrow0$, the only remaining terms in \cref{eq:Ising-Higgs action} are plaquette interactions, resulting in a pure $\mathbb{Z}_2$ gauge theory. As a function of $K$, the system undergoes a confinement-deconfinement transition at $K_c\approx0.761$. In the complementary limit $K\rightarrow\infty$, gauge field fluctuations are frozen, and the model undergoes a Higgs transition at $J_c\approx 0.222$ \cite{ferrenberg2018pushing}. Both transitions belong to the $\text{Ising}^*$ universality class \cite{fradkin1979phase, kogut1979introduction}. 

The model admits a Kramers-Wannier duality transformation, exchanging the roles of bond and plaquette interactions. We define the reduced coupling constants, $x=\tanh K, \;\; y=\tanh J$, such that the duality transformation reads $x'=\frac{1-y}{1+y}$ and $y'=\frac{1-x}{1+x}$. Along the self-dual line $x=x'$ and the duality is an exact $\mathbb{Z}_2$ symmetry \cite{somoza2021self, serna2024worldsheet}. The pair of aforementioned $\text{Ising}^*$ transition lines meet at the MCP along the self-dual line, see \cref{subfig:phasediag}. Previous works have shown that the MCP is further enriched by a spontaneous breaking of the $\mathbb{Z}_2$ self-duality symmetry \cite{somoza2021self}. Investigating the universal properties of the emergent MCP is the main focus of this work.

To characterize the critical fluctuations near the MCP, we consider the two operators that are relevant in the renormalization group (RG) sense \cite{somoza2021self}, which are the duality-symmetric ($S$) and duality-antisymmetric ($A$) operators, defined locally as:
\begin{subequations}
\label{eq: dual operators}
\begin{align}
    S_{\text{cube}} &=\langle B\rangle_{\text{cube}} -\frac{2x}{1-x^2}\langle P \rangle_{\text{cube}}+\frac{1+x^{2}}{1-x^{2}}\label{eq: dual symmetric operator} \\
    A_{\mathrm{cube}} &= \langle B\rangle_{\mathrm{cube}}
  + \frac{2x}{1-x^{2}}\,\langle P\rangle_{\mathrm{cube}}
  - \frac{1+x^{2}}{1-x^{2}}
\label{eq: dual anti symmetric operator}
\end{align}
\end{subequations}

where $\langle P \rangle_{\text{cube}}$ and $\langle B \rangle_{\text{cube}}$ are the values of the plaquette and bond interactions averaged over the $12$ bonds and $6$ plaquettes of a cube. The lattice average is defined as $A=\frac{1}{V}\sum_{\text{cubes}}A_{\text{cube}}$. Fluctuations of $A$ provide a direct probe of duality symmetry breaking.  

{\bf Joint cluster-manifold representation -- } Our sampling scheme relies on the joint cluster-manifold representation of \cref{eq:Ising-Higgs action}, as we outline below (see also \cite{eldridge2026cellular, SM}). In this setting, the lattice plaquettes and bonds are the fundamental degrees of freedom. It is therefore useful to jointly enumerate all plaquettes and bonds by a unified index $i$. Within the cluster representation, we assign a binary variable $b_i=0/1$ to each interaction term (either plaquette or bond) in \cref{eq:Ising-Higgs action}. A cluster $\mathcal{C}$ is then defined by the set of active interactions, i.e. those with $b_i=1$. The resulting cluster representation is a generalization of the Swendsen-Wang representation of the Ising model \cite{swendsen1987nonuniversal, edwards1988generalization}, and is given by \cite{duncan2025topological, vazirani2025code, brower1990random, brower1991dynamic, aizenman1983sharp}:
\begin{equation}
    \label{eq:cluster representation after lin alg}
    \mathcal{Z}_{\mathcal{C}}=\sum_{\{\mathcal{C}\}}\mathcal{N}^\mathcal{C}_S\prod_{i}\biggl(p_i\delta_{b_i,1}+(1-p_i)\delta_{b_i,0}\biggr).
\end{equation}

Here, $p_i=1-e^{-2K}$ for plaquettes and $p_i=1-e^{-2J}$ for bonds. The prefactor, $\mathcal{N}^\mathcal{C}_S$, counts the number of spin configurations in \cref{eq:Ising-Higgs action}, where for all $b_i=1$ the corresponding interaction term $i$ takes the ground-state value $1$ \cite{SM}. 

The high-temperature expansion of \cref{eq:Ising-Higgs action} yields a sum over manifolds obeying a geometric restriction. Specifically, we introduce the binary variable $n_i=0/1$. A given bond or plaquette $i$ belongs to the manifold if and only if $n_i=1$. With the above definitions, a manifold $\mathcal{M}=(n_\square,n_\mathbf{b})$ is defined as a vector of plaquette and bond occupations satisfying the local condition at each bond 
$\textbf{b}$: \begin{equation}
    \label{eq:manifold with a boundary}
    \left(\partial_2 n_\square\right)_{\textbf{b}} \oplus n_{\textbf{b}}=0,
\end{equation}
where the linear map $\partial_2$ takes an occupied plaquette to its boundary and $\oplus$ is a sum modulo 2. The resulting manifold partition function is given by:

\begin{equation}
    \label{eq:manifold action}
    \mathcal{Z}_{\mathcal{M}}=\sum_{\{\mathcal{M}\}}\prod_{i}\biggl(\frac{p_i}{2}\delta_{n_i,1}+(1-\frac{p_i}{2})\delta_{n_i,0}\biggr)
\end{equation}

We now turn to present the joint cluster-manifold representation \cite{eldridge2026cellular,SM}:
\begin{multline}
    \label{eq:joint action}
\mathcal{Z}_{\mathcal{J}}=\sum_{\{\mathcal{C},\mathcal{M} \}}\prod_{i}\biggl[\frac{p_i}{2}\delta_{n_i=1,b_i=1} + \frac{p_i}{2}\delta_{n_i=0,b_i=1}+  \\ +(1-p_i )\delta_{n_i=0,b_i=0}\biggr]
\end{multline}

We first note that only manifold configurations restricted to a cluster $\mathcal{C}$, namely $n_j=0$ for all $b_j=0$, contribute a nonvanishing weight to the partition function sum. Crucially, summing over manifolds yields $\mathcal{Z}_{\mathcal{C}}$ up to a constant factor, and, conversely, summing over clusters results in $\mathcal{Z}_{\mathcal{M}}$, see \cite{SM}. 

For a given manifold, the conditional probability of including an interaction term in the cluster is \textit{independent} for each term and is given by $P(b_i=1|n_i=1)=1$ and $P(b_i=1|n_i=0)=\frac{p_i/2}{1-p_i/2}$. Complementarily, fixing a cluster configuration, the set of manifolds is restricted to the support of the cluster and is distributed uniformly:

\begin{equation}
    \label{eq:uniform manifolds}
    P(\mathcal{M}|\mathcal{C})=\frac{1}{\mathcal{N}_\mathcal{M}^\mathcal{C}}\prod_i \left(1-\delta_{b_i=0,n_i=1}\right),
\end{equation}
where $\mathcal{N}_\mathcal{M}^\mathcal{C}$ is the number of manifold configurations restricted to the cluster, as enforced by the product in the above equation. 

The joint representation motivates the following Monte Carlo scheme, in which cluster and manifold states are updated sequentially:
\begin{enumerate}
    \item Given a manifold configuration $\mathcal{M}$, we include the $i$th interaction term in the cluster with probability $P(b_i=1|n_i)$.
    \item Given a cluster configuration, we uniformly sample manifolds supported only on the cluster.
\end{enumerate}

The key challenge in realizing the above scheme is efficiently sampling all allowed manifold configurations associated with a given cluster state.

{\bf Sampling from the cluster-restricted manifold ensemble -- } 
The space of manifolds supported only on $\mathcal{C}$, $\{\mathcal{M}\}_\mathcal{C}=\{\left(n_\square,n_{\textbf{b}}\right)\}_\mathcal{C}$, is a linear space over $\mathbb{F}_2=\{0,1\}$, defined by the manifold condition in \cref{eq:manifold with a boundary} together with the restriction to the cluster. In particular, if $\mathcal{M}^\alpha,\mathcal{M}^\beta \in \{\mathcal{M}\}_\mathcal{C}$, then their sum $\mathcal{M}^\gamma=\mathcal{M}^\alpha \oplus \mathcal{M}^\beta \in \{\mathcal{M}\}_\mathcal{C}$ is also a manifold. Explicitly, in terms of the manifold vector elements, addition takes the form $n^\gamma_i=n^\alpha_i \oplus n^\beta_i$. To uniformly sample $\{\mathcal{M}\}_\mathcal{C}$ (exponentially large with the cluster size), it is sufficient to identify a basis, $\{\mathcal{M}\}_\mathcal{C}=\textbf{span}\left(\mathcal{M}_\ell\right)$. A random manifold is then the mod-$2$ sum of basis vectors, each included independently with probability $\frac{1}{2}$. 

A key observation is that the problem of identifying a basis for $\{\mathcal{M}\}_\mathcal{C}$ is equivalent to finding the solution space to the manifold condition (projected to the cluster) appearing in \cref{eq:manifold with a boundary}. This task is identical to computing the null space (kernel) of the left hand side of \cref{eq:manifold with a boundary}, viewed as a linear operator \cite{SM}.

A naive brute-force Gaussian elimination approach for constructing a basis for the kernel is prohibitively expensive, which we have found to scale as $V^2$ near criticality. To address this issue, we introduce the cluster kernel sampling (CKS) algorithm, which exploits the geometric properties inherent in the manifold condition. As we demonstrate below, the computational cost is dramatically reduced, enabling an efficient algorithm that drastically outperforms local Metropolis moves. Explicit details of the CKS algorithm are given in \cite{SM}.

\begin{figure}[t]
    \centering
    \subfloat[\label{subfig:cpu exp}]{%
        \includegraphics[width=0.48\linewidth]{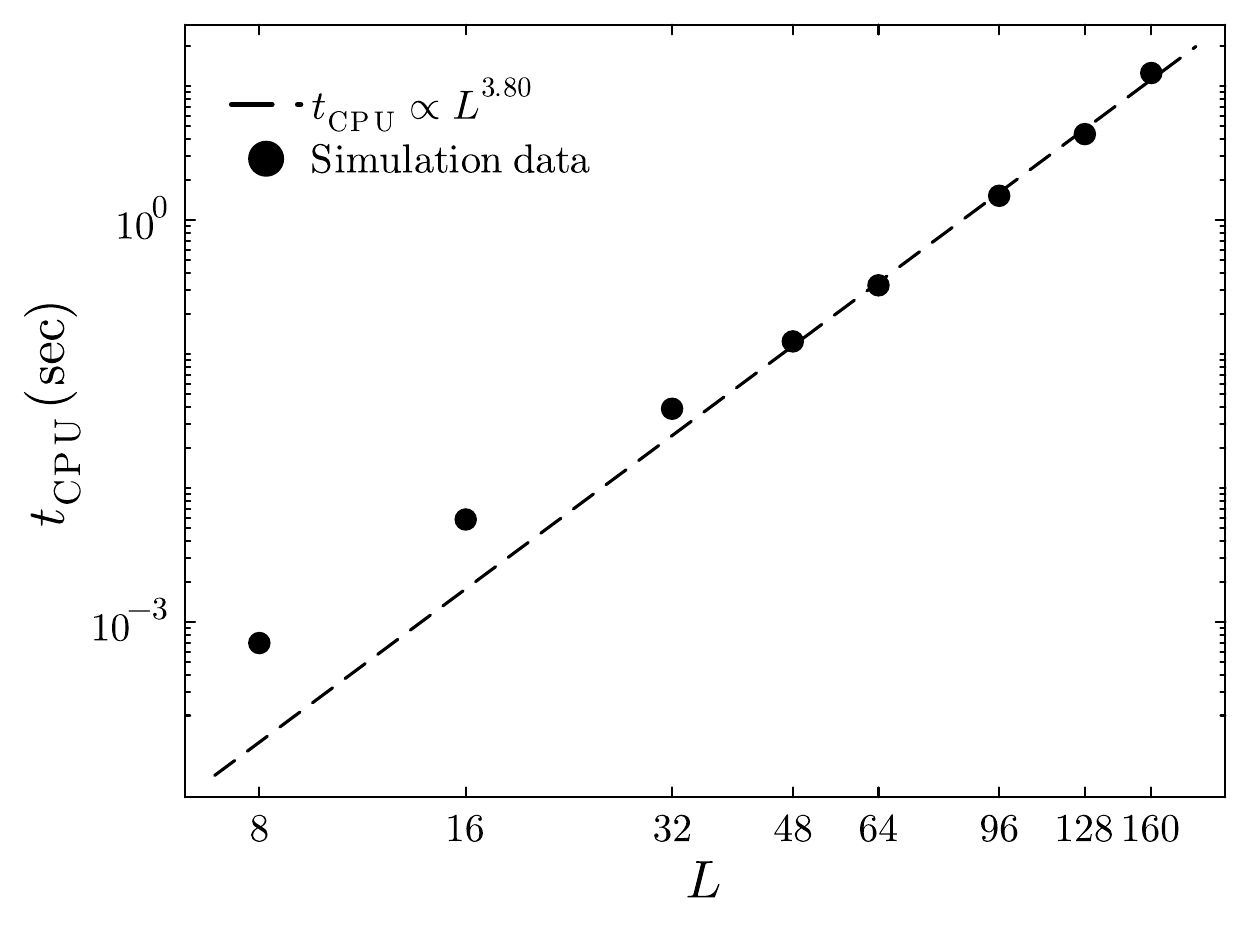}
    }\hfill
    \subfloat[\label{subfig:dynamical exp}]{%
        \includegraphics[width=0.48\linewidth]{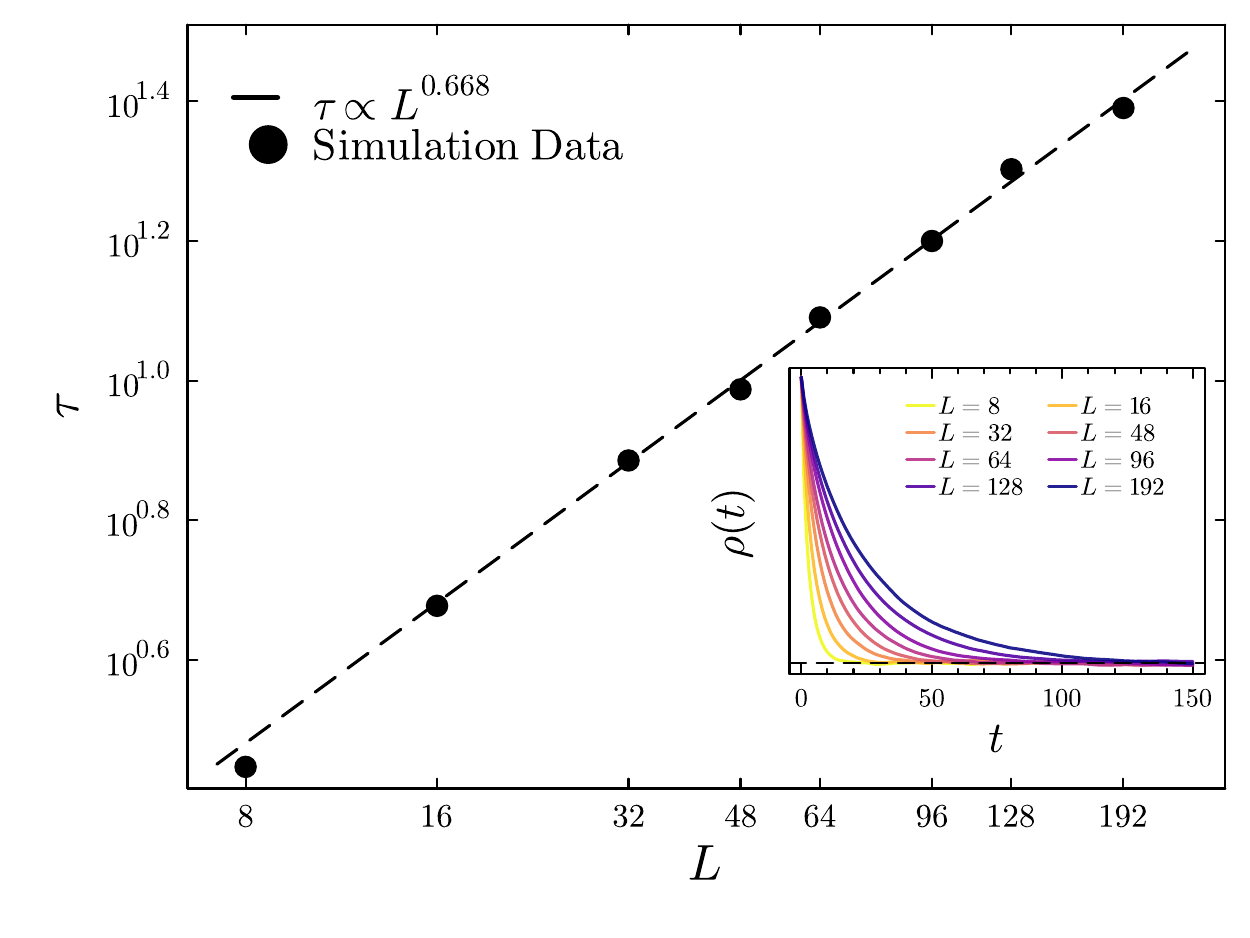}
    }\hfill    
    \caption{\textbf{Dynamical and computational scaling of the algorithm.} Simulations are carried out close to $x_c$ at $x=0.636697$. The scaling of the actual runtime takes into account both the CPU time a single sweep takes \textbf{(a)} and the autocorrelation time of an observable \textbf{(b)}. The autocorrelation of $A^2$, $\rho(t)$, is displayed in the inset, and is described by the typical decay time $\tau \propto L^z$, fitted for $L\geq32$.}
    \label{fig:scaling}
\end{figure}

{\bf Results -- } We now turn to present our numerical results. For concreteness, we focus on the self-dual line and perform scans of $x$ in the vicinity of the MCP critical coupling $x_c$ for an increasing set of linear system sizes up to $L=192$. In addition, we employ the weighted histogram analysis method (WHAM) \cite{Ferrenberg_1989}, allowing us to continuously extend the simulation grid to arbitrary $x$ values in the vicinity of the parameter region of interest.  

\begin{figure*}[t]
    \centering
    \subfloat[\label{subfig:1/nu_flow}]{%
        \includegraphics[width=0.24\linewidth]{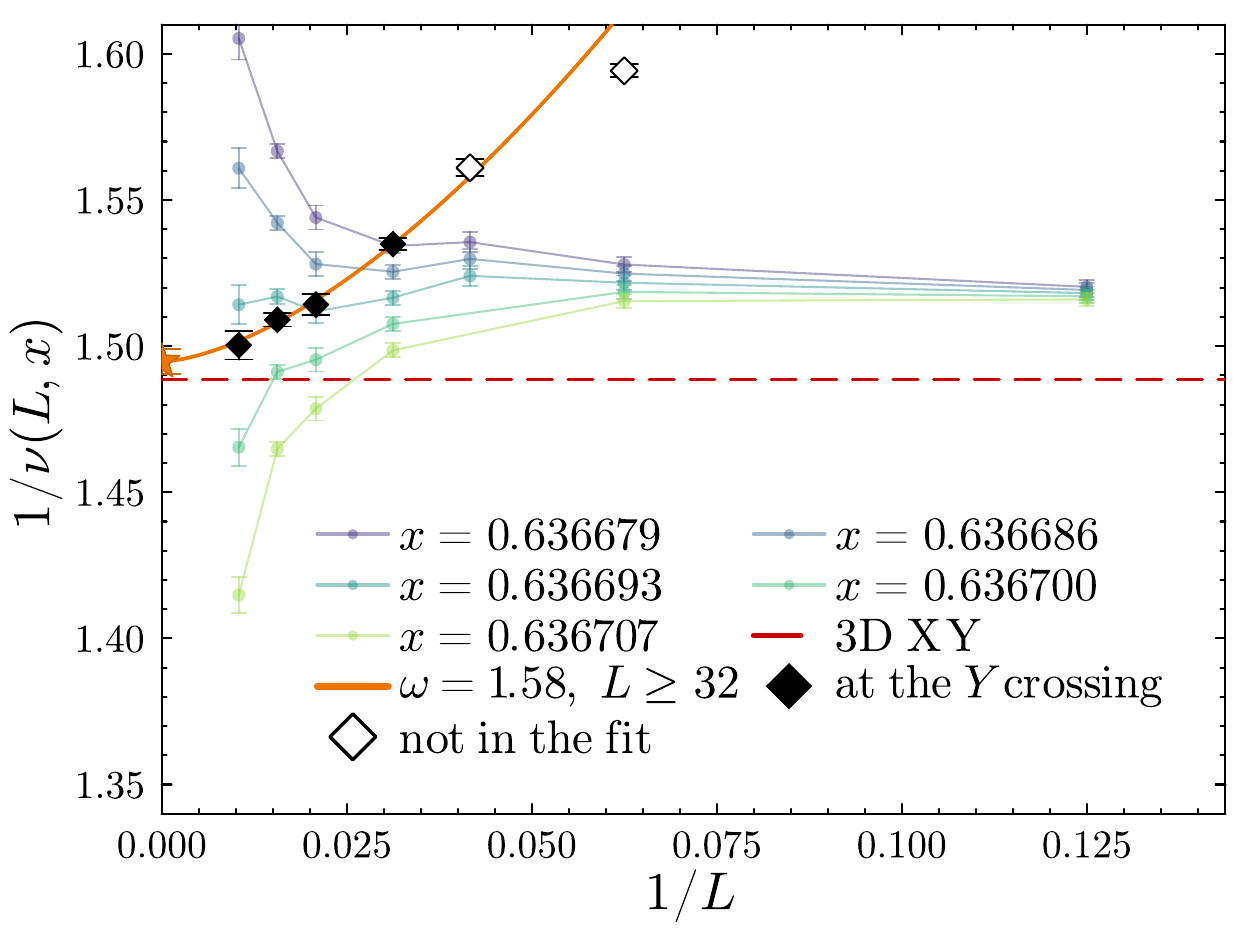}
    }\hfill
    \subfloat[\label{subfig:xi_inset}]{%
        \includegraphics[width=0.24\linewidth]{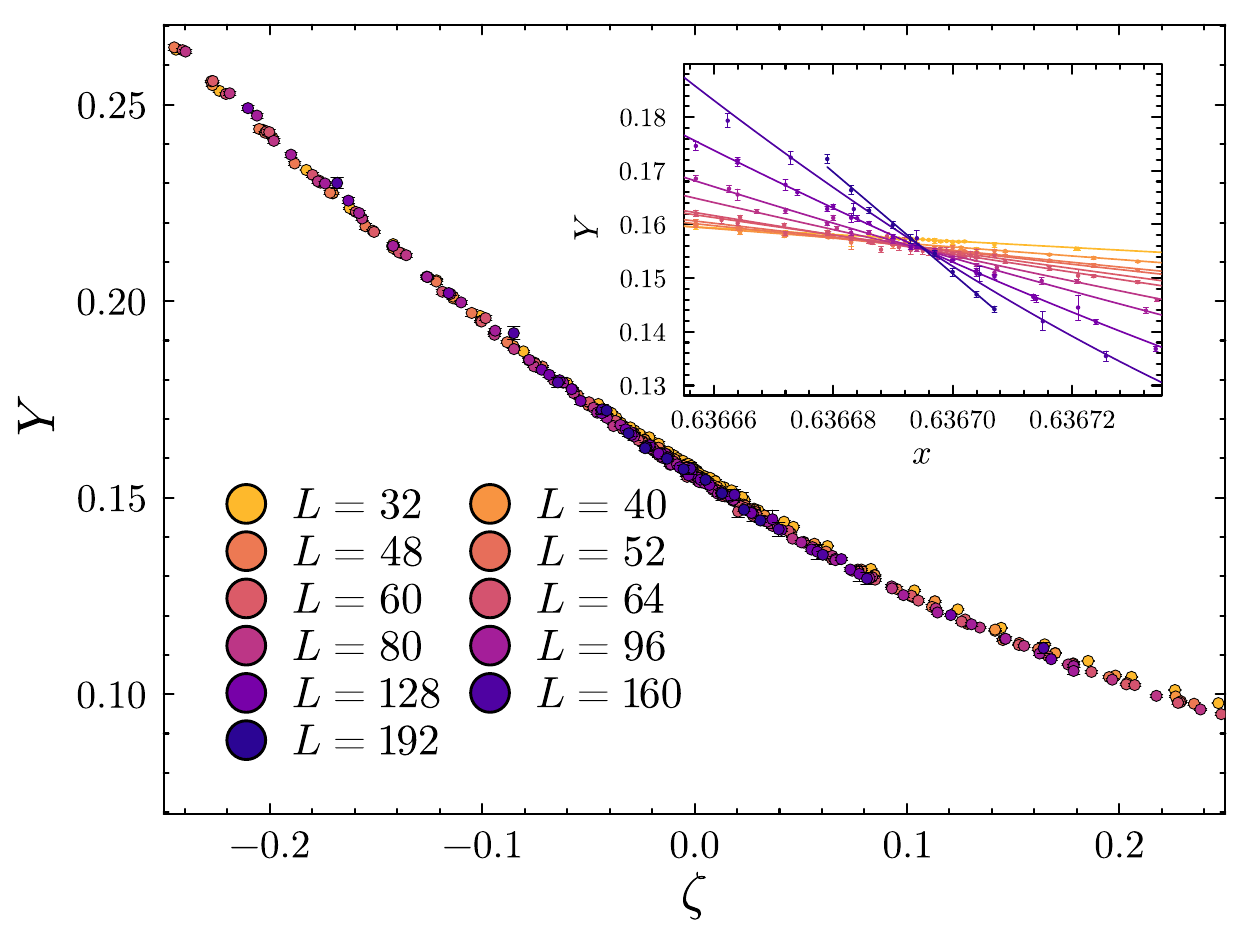}
    }\hfill
    \subfloat[\label{subfig:xA flow}]{%
        \includegraphics[width=0.24\linewidth]{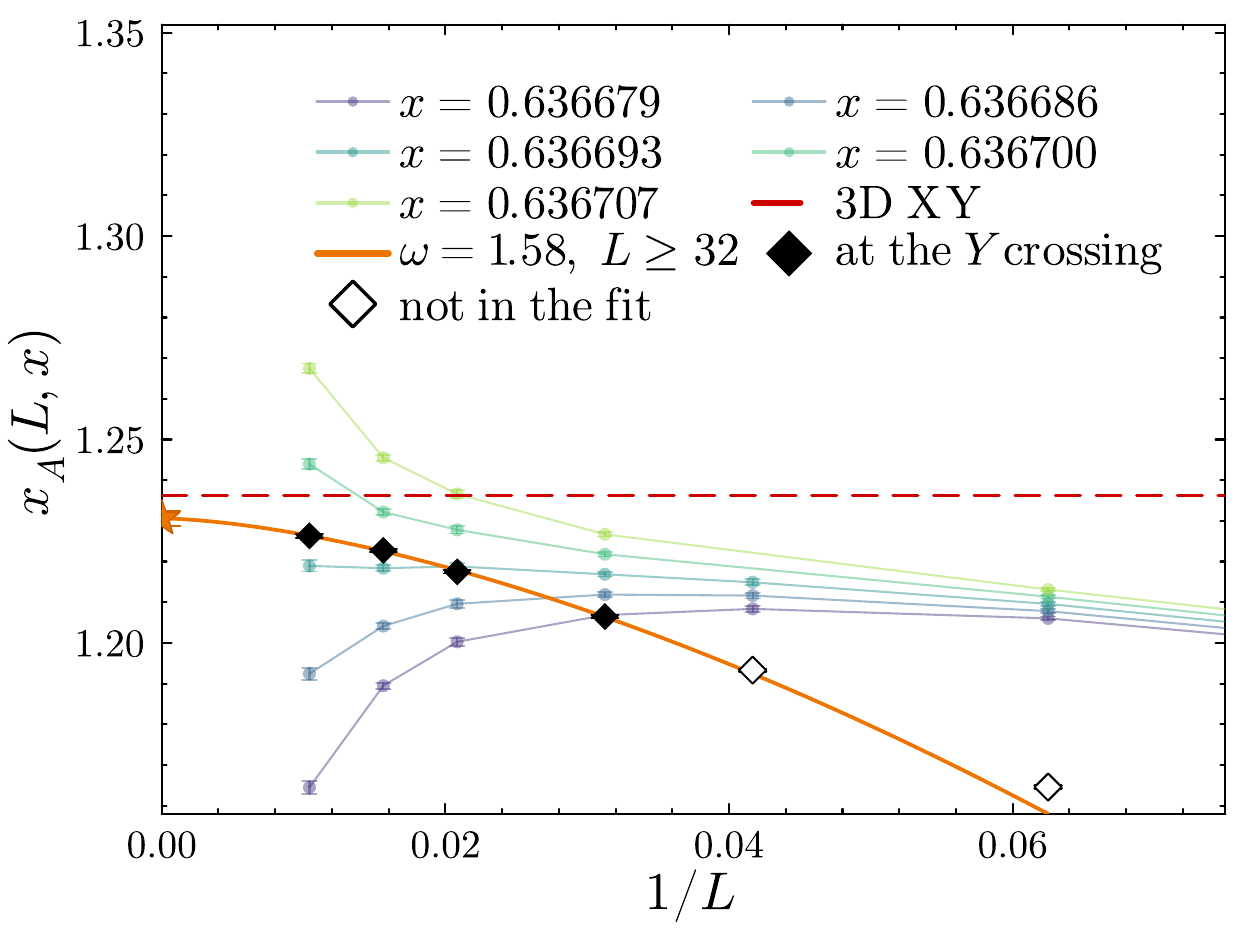}
    }\hfill
    \subfloat[\label{subfig:a2_inset}]{%
        \includegraphics[width=0.24\linewidth]{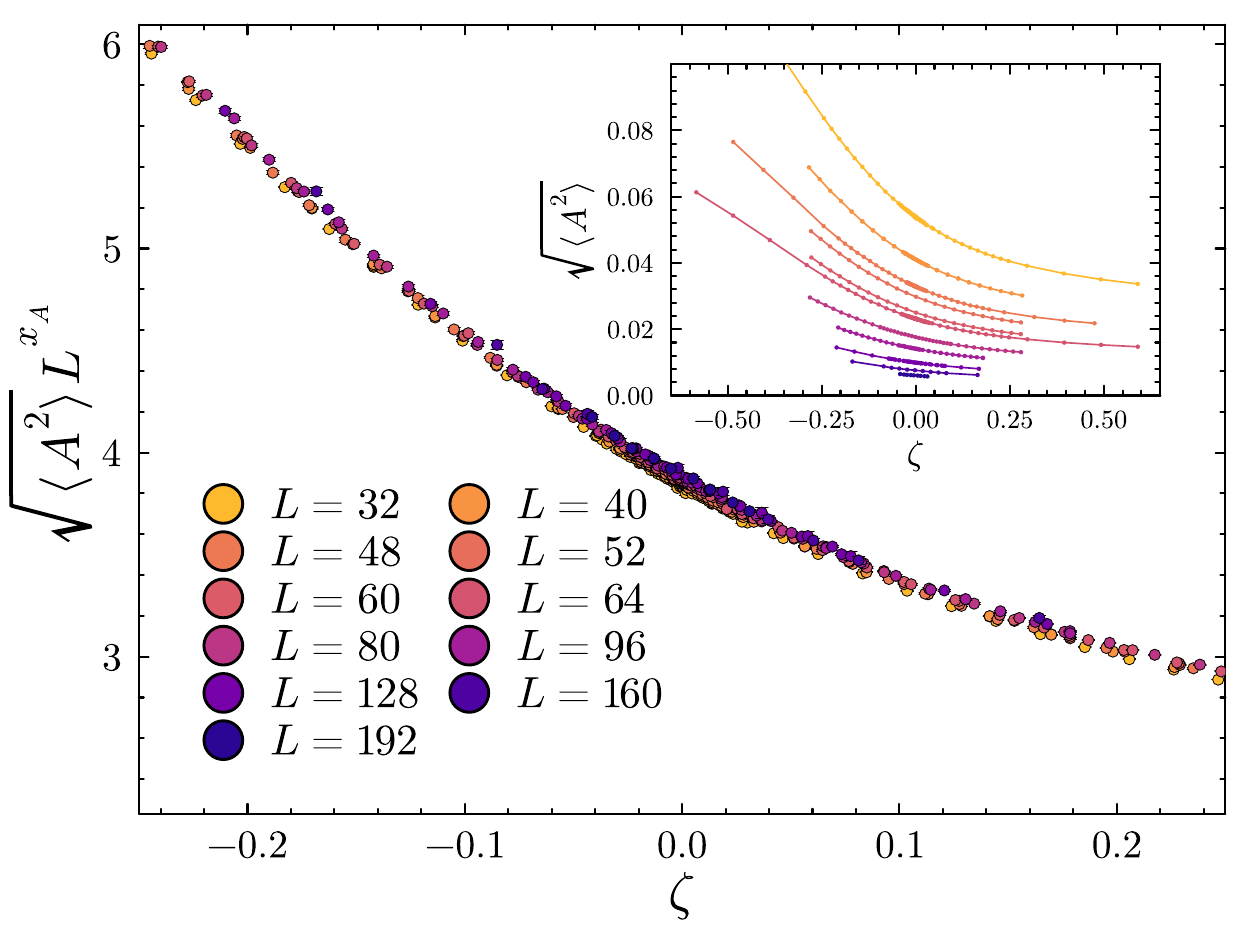}
    }
    \caption{\textbf{Finite-size scaling and data collapse.} \textbf{(a)} Flow of $1/\nu(L,x)$ as a function of inverse system size for different values of $x$. The finite-size exponent evaluated at the crossing points of $Y(L),Y(2L)$ is shown in black for points used for the fit, and white for points not in the fit. The red line corresponds to the 3D XY value of $1/\nu=1.4886(2)$. \textbf{(b)} Curve collapse analysis of $\frac{\xi_A}{L}$, and raw data (inset). \textbf{(c)} Flow of $x_A(L,x)$ as a function of inverse system size for different values of $x$. The finite-size exponent evaluated at the crossing points of $Y(L),Y(2L)$ is shown in black for points used for the fit, and white for points not in the fit. The red line corresponds to the 3D XY value of $x_{A}=1.2363(1)$. \textbf{(d)} Curve collapse analysis of $\sqrt{\langle A^2 \rangle}$, and raw data (inset).}  
    \label{fig:scaling function}
\end{figure*}

Our first task is to assess the computational advantage of our proposed algorithm. To that end, we estimate the scaling of the computational cost per sweep, which comprises a full cluster update and the related CKS step, as detailed above. In \cref{subfig:cpu exp}, we depict the average CPU time per sweep as a function of the linear system size $L$. Crucially, we find that our geometrically inspired Gaussian elimination approach yields a power-law scaling of $L^\alpha$ with $\alpha\approx3.8$, much smaller than the brute-force approach, which scales as $\alpha\approx6$. 

Next, we turn to estimating the Monte Carlo autocorrelation time, $\tau_{A^2}$, associated with the duality-symmetry breaking order parameter $A^2$ near criticality. The decay of the autocorrelation function for varying system sizes is shown in the inset of \cref{subfig:dynamical exp}. We observe a clear exponential decay, from which we extract $\tau_{A^2}(L)$. In \cref{subfig:dynamical exp}, we fit to a power-law scaling ansatz, $\tau_{A^2}\sim L^{z}$, providing an estimate of the dynamical exponent $z\approx0.67$. This value is markedly smaller than the dynamical exponent associated with local Metropolis updates, $z_{M}\approx2.48$ \cite{somoza2021self}. Putting everything together, we conclude that the computational cost for obtaining a single uncorrelated sample scales as $L^{z+\alpha}\approx L^{4.47}$. Thus, the joint cluster-manifold sampling algorithm significantly alleviates the effect of critical slowing down compared to local Metropolis updates. 

Motivated by the above advance, we now turn to extract critical data associated with the MCP. We anticipate a buildup of long-range correlations associated with the spontaneous breaking of self-duality close to criticality \cite{somoza2021self}. To probe this effect, we extract the associated diverging correlation length, $\xi_A$, by assuming an Ornstein-Zernike form at long wavelengths. Explicitly, we estimate $\xi_A$ as follows \cite{ballesteros2000critical}:
\begin{equation}
    Y(L,x)=\frac{\xi_A(L,x)}{L}=\frac{1}{2\pi}\sqrt{\frac{G_\mathbf{0}}{G_{\mathbf{q_1}}}-1}
    \label{eq: Xi formula}
\end{equation}
where $G_q=\expval{|A_\textbf{q}|^2}$, with $A_{\mathbf{q}}=\frac{1}{\sqrt{V}}\sum_{\text{cubes}}e^{i\mathbf{q\cdot r_{\text{cube}}}}A_{\text{cube}}$ and $|\mathbf{q}_1|=\frac{2\pi}{L}$ is the smallest nonzero momentum. 

Importantly, $Y$ is a universal amplitude with a vanishing scaling dimension, which motivates the simple scaling ansatz $Y(L,x)\sim f_Y\left(\zeta\right)$. Here, $\zeta=(x-x_c)L^{1/\nu}$ is the scaling coordinate, $\nu$ is the correlation-length scaling exponent, and $f_Y$ is a universal scaling function. 

Indeed, in the inset of \cref{subfig:xi_inset}, we observe a clear crossing point of curves belonging to different system sizes, with a diverging slope at criticality. We define the finite-size critical coupling $x_c(L)$ via the crossing point of $Y$ curves belonging to a pair of system sizes $L,2L$, and find $x_c=0.636695(1)$ \cite{SM}.

We estimate $1/\nu$ by examining the diverging slope of the correlation length as a function of system size close to criticality. To that end, we evaluate the derivative of $Y$ directly from the Monte Carlo data, circumventing finite difference errors and fitting bias \cite{Ferrenberg_1991}. We define the finite-size and finite-detuning correlation length exponent $1/\nu(L,x)=\frac{1}{\log2}\log\left(\frac{Y'(2L,x)}{Y'(L,x)} \right)$ and examine its RG flow in \cref{subfig:1/nu_flow}. 

To estimate leading corrections to scaling, we assume the standard power-law form $1/\nu(L,x_c(L))=1/\nu+bL^{-\omega}$. The fitting procedure is outlined in the supplemental material \cite{SM}, from which we obtain $1/\nu=1.495(6)$. Using these numerical estimates, we now depict $Y$ as a function of the scaling coordinate $\zeta$, see \cref{subfig:xi_inset}. Indeed, we find that curves from different system sizes collapse onto a single universal curve. As a complementary analysis, we apply the standard curve-collapse analysis using Bayesian Scaling Analysis (BSA) \cite{harada2011bayesian,harada2015kernel}, see further details in \cite{SM}.

Next, we estimate the scaling dimension of the duality-antisymmetric operator $A$. This is accomplished by assuming the scaling form $\sqrt{\expval{A^2}}=L^{-x_A} f_A(\zeta)$, with $x_A$ being the scaling dimension of $A$. As before, we track the RG flow of the finite-size and finite-detuning ratios $x_A(L,x)=-\frac{1}{2\log2}\log\left(\frac{\langle A^2\rangle (2L,x)}{\langle A^2\rangle (L,x)}\right)$, see \cref{subfig:xA flow}. We compute $x_A(L,x_c(L))$ for increasing system sizes and observe a clear power-law decay of the finite-size corrections. We extrapolate $x_A(L,x_c(L))=x_A+cL^{-\omega}$ to obtain $x_A=1.231(3)$. Using all the above critical data, we perform a Widom scaling of the duality symmetry breaking order parameter $\sqrt{\langle A^2\rangle}$ using the above critical exponents in \cref{subfig:a2_inset}, which indeed leads to an accurate curve collapse when plotted against the scaling variables.

Lastly, we compute the Fredenhagen-Marcu (FM) order parameter, which serves as an indicator of the Higgs-confinement transitions in the presence of a gauge field and dynamical matter field \cite{xu2025critical}. Inspired by the dual nature of our problem, we consider both the electric (Wilson) and magnetic ('t Hooft) lines, $W^{\mathbf{e}}$ and $W^{\mathbf{m}}$, respectively. The calculation involves a ratio of the expectation values of two line operators: a closed square with edges of length $R$, $W^{\mathbf{e}/\mathbf{m}}_R$, and an (open) half-square segment, $\tilde{W}^{\mathbf{e}/\mathbf{m}}_{R/2}$ \cite{fredenhagen1983charged,fredenhagen1986confinement}:
\begin{equation}
    \label{eq: FM definition}
    O^{\mathbf{e}/\mathbf{m}}_{\text{FM}}=\lim_{R\rightarrow \infty}\frac{\tilde{W}^{\mathbf{e}/\mathbf{m}}_{R/2}}{\sqrt{W^{\mathbf{e}/\mathbf{m}}_{R}}}
\end{equation}

For a finite-size system, we take $R=L/2$. To compute Wilson lines, we follow the approach introduced in Refs.~ \cite{brower1990random,brower1991dynamic,duncan2025topological,eldridge2026cellular, SM}, in the context of the cluster-spin representation. We further introduce an estimator for the 't Hooft line in the cluster-manifold representation. Importantly, the 't Hooft line calculation exhibits favorable computational scaling compared to the Wilson lines, see \cite{SM}.  

We note that the FM order parameter is particularly challenging to compute in Monte Carlo simulations, since both the numerator and denominator vanish exponentially with the system size. Therefore, an accurate calculation involves resolving a delicate ratio of zeros from noisy samples. Although our approach does not directly remedy this issue, the dramatic reduction in statistical error allows us to reliably compute the magnetic FM order parameter for system sizes $L\leq128$, significantly larger than those accessible with standard Metropolis sampling.

\begin{figure}[t]
    \centering
    \subfloat[\label{subfig:FM magnetization curve}]{%
        \includegraphics[width=0.48\linewidth]{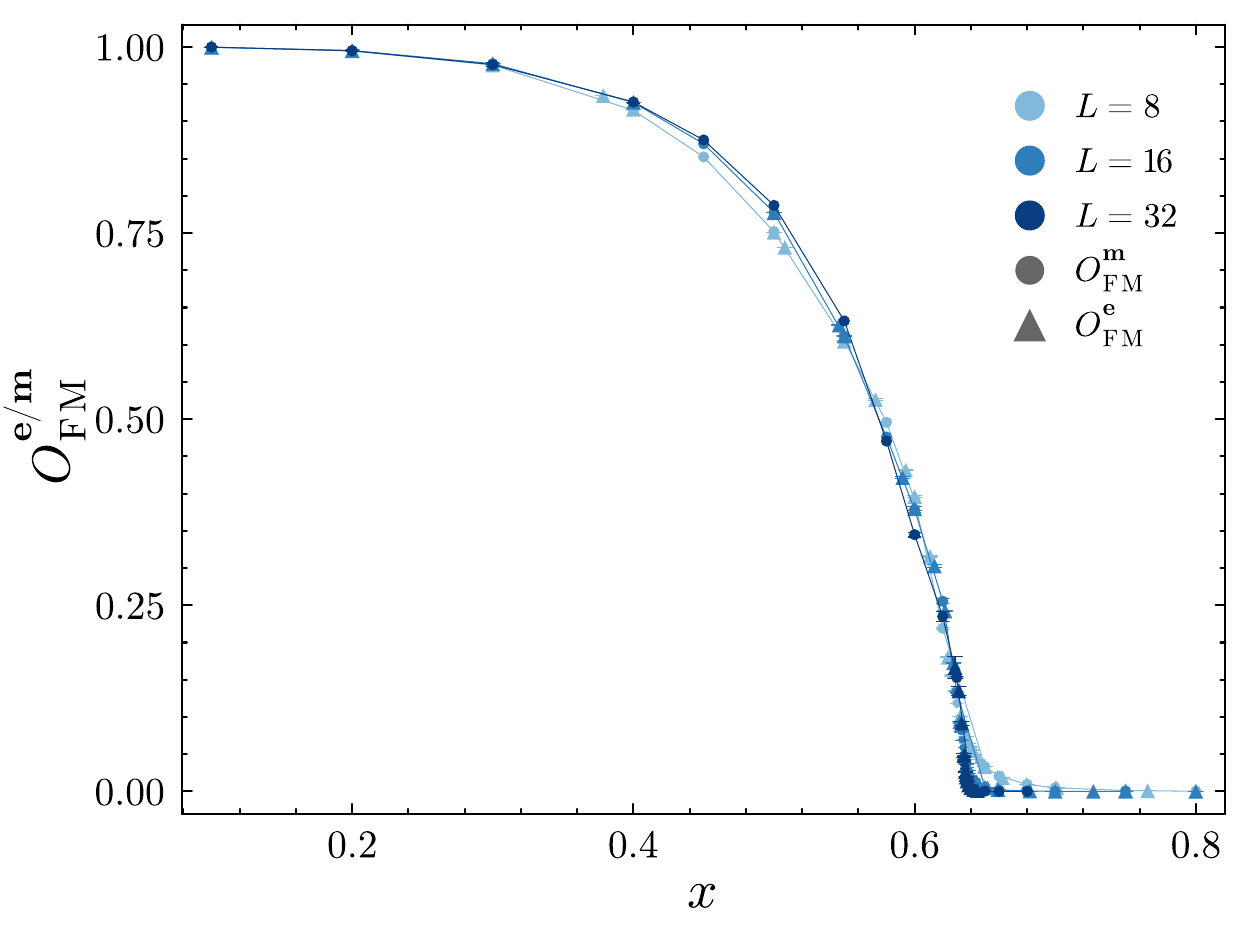}
    }\hfill
    \subfloat[\label{subfig:FM collapse}]{%
        \includegraphics[width=0.48\linewidth]{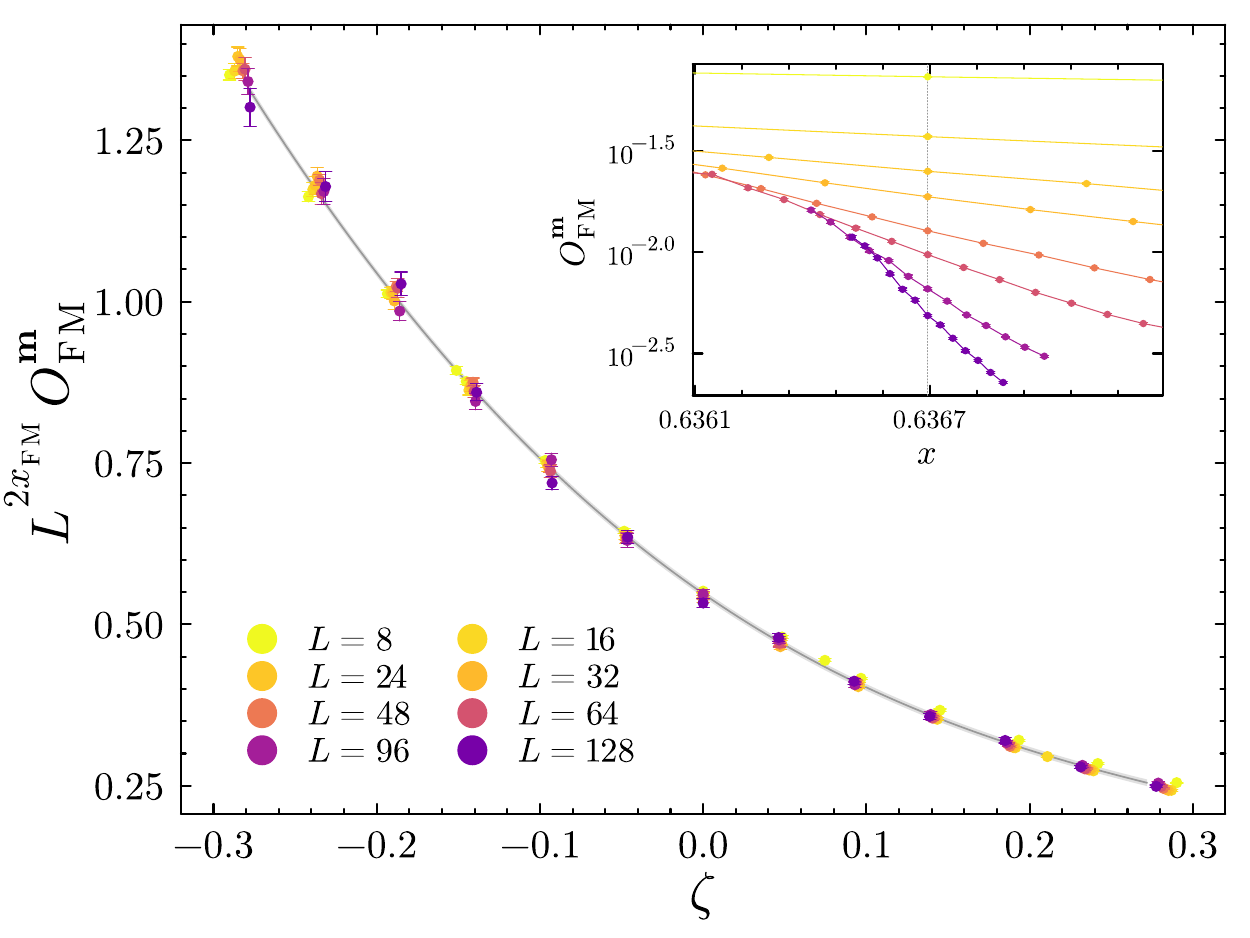}
    }\hfill    
    \caption{\textbf{Fredenhagen-Marcu order parameter.} \textbf{(a)} The magnetic (circles) and electric (triangles) FM order parameter as a function of the coupling throughout the self-dual line. Magnetic and electric loops are dual and therefore are equal on this line. \textbf{(b)} Curve collapse analysis of the magnetic FM order parameter.}
    \label{fig:FM}
\end{figure}

The results of this analysis are shown in \cref{fig:FM}. Crucially, the magnetic and electric line computations are in full agreement, as dictated by self-duality. Deep in the trivial phase, $O_{\text{FM}}$ approaches unity, whereas in the deconfined phase it vanishes, marking the MCP. As $x$ is tuned toward criticality from $x<x_c$, $O_{\text{FM}}$ approaches zero continuously, see \cref{subfig:FM magnetization curve}. Near the critical point, we postulate the scaling form $O_{\text{FM}}=L^{-2x_{\text{FM}}}h\left(\zeta\right)$. Using the aforementioned curve-collapse method and fixing $ 1/\nu$ and $ x_c$ to our above estimates, we find $x_\text{FM}=0.483(5)$. The resulting curve collapse is shown in \cref{subfig:FM collapse}. We note that the scaling dimension found here is consistent with the value found in \cite{xu2025critical} using infinite projected entangled pair states (iPEPS), $x_\text{FM}^{\text{iPEPS}}=0.51(6)$. 

{\bf Summary and Discussion -- }  Our main contribution is recasting the standard Monte Carlo sampling problem into a linear algebra problem of computing a matrix kernel, for which we derive the computationally efficient CKS algorithm. This, in turn, tames the effect of critical slowing down near the MCP of the 3D Ising-Higgs model. Our large-scale Monte Carlo simulations, with linear system sizes reaching up to $ L=192$, provide improved estimates of critical data associated with the MCP and access to otherwise challenging observables such as the FM order parameter.

The higher-quality data allow us to compute critical data with greater accuracy than previous Monte Carlo simulations \cite{somoza2021self,bonati2022multicritical}. Our numerical estimates are remarkably close (about $0.5\%$) to the 3D XY universality-class predictions. Simulations at even larger system sizes, which are beyond our computational resources, are required to firmly discriminate between the aforementioned competing scenarios.

We conclude by highlighting potential future extensions of our approach. The highly nonlocal CKS update scheme presented above provides a powerful alternative for systems in which standard cluster or loop updates fail. While the methodology generalizes naturally to any classical $\mathbb{Z}_2$ partition function with positive couplings (with potential extensions to Potts-like models \cite{eldridge2026cellular}), the precise geometric structure, which originates from the high-temperature expansion, varies across models. A key open question is identifying approaches to leverage the emergent geometric structure to reduce the scaling of the numerical kernel computation.  

Lastly, it is desirable to improve upon our Gaussian elimination scheme and prove rigorous bounds on the algorithmic scaling required to compute a basis set for the manifold space, beyond our empirical estimate. On the algorithmic front, significant performance gains may be achieved both through additional geometric structure, such as patching of matter loops \cite{serna2024worldsheet}, and employing computational tools such as parallelization of manifold searches and GPU acceleration of linear algebra tasks. These interesting directions are left to future work.

\begin{acknowledgments}
{\it Acknowledgments} -- We thank Zohar Ringel, Daniel Podolsky, Adam Nahum, and Andrés M. Somoza for useful discussions. S.G. acknowledges support from the Israel Science Foundation (ISF) Grant No. 586/22. O.P. acknowledges support from the Milner Foundation Doctoral Fellowship.
\end{acknowledgments}

\makeatletter
\def\@bibsetup#1{\relax}
\makeatother
\bibliography{z2_cluster}

\widetext
\newpage

\begin{center}
\textbf{\large Supplemental Material}
\end{center}
\setcounter{equation}{0}
\setcounter{figure}{0}
\setcounter{table}{0}
\setcounter{page}{1}
\pagestyle{plain}         
\makeatletter
\let\sectionmark\@gobble   
\let\subsectionmark\@gobble
\makeatother
\setcounter{section}{0}          
\setcounter{secnumdepth}{3}      

\makeatletter
\renewcommand{\theequation}{S\arabic{equation}}
\renewcommand{\thefigure}{S\arabic{figure}}
\renewcommand{\theHequation}{S\arabic{equation}}
\renewcommand{\theHfigure}{S\arabic{figure}}
\renewcommand{\theHtable}{S\arabic{table}}
\renewcommand{\theHsection}{S\arabic{section}}
\renewcommand{\bibnumfmt}[1]{[S#1]}
\renewcommand{\citenumfont}[1]{#1}
\makeatother
\hypersetup{pageanchor=false}
\section{Derivation of cluster and manifold representations}

In this section, we derive the joint cluster-manifold representation of the 3D Ising-Higgs model, \cref{eq:Ising-Higgs action}, following \cite{zhang2020loop,eldridge2026cellular}. As a starting point, it is useful to consider the shifted (Potts) partition function (equivalent to \cref{eq:Ising-Higgs action}):
\begin{equation}
    \label{sup eq: Potts-Higgs action}
    \mathcal{Z}_{\text{P}}=e^{3V(K+J)}\sum_{\{\sigma,\tau \}}\exp\biggl(2K\sum_{\{\square\}}(\delta_{\prod_{\mathbf{b}\in\square} \sigma_{\mathbf{b}},1}-1)+2J\sum_{\mathbf{b}=(\mathbf{r},\mu)} (\delta_{\tau_{\mathbf{r}} \sigma_{\mathbf{b}}\tau_{\mathbf{r}+\mu},1}-1) \biggr)
\end{equation}

We begin by deriving the cluster representation, following \cite{vazirani2025code}. To that end, we define a cluster by introducing an auxiliary set of binary variables $b_i\in\{0,1\}$, associated with each plaquette and bond. As in the main text, for simplicity we enumerate plaquettes and bonds using a single combined index $i$.  In addition, we label both the $\sigma$ and $\tau$ fields using a combined Ising variable $s_j$. The label $j$ denotes a site (bond) when $s_j$ is a matter (gauge) field, $\tau_j$ ($\sigma_j$). We denote by $c_i$ the set of spins that participate in interaction $i$ (either plaquette or bond), namely $c_i=\{s_{j_1(i)},s_{j_2(i)},...\}$.

For a specific cluster $\mathcal{C}$, i.e. an assignment of the variables $b_i$, we define the parity-check matrix by:
\begin{equation}
    \label{sup eq:parity-check matrix}
(H_\mathcal{C})_{ij}=\delta_{b_i,1}\delta_{s_j\in c_{i}}
\end{equation}

We regard this matrix as an operator over $\mathbb{F}_2=\{ 0,1\}$. It is of size $\mathcal{N}_I \times \mathcal{N}_S$, where $\mathcal{N}_I$ is the number of interactions in the action, and $\mathcal{N}_S$ is the total number of spin variables, including both matter and gauge. $H_C$ is closely related to the prefactors $\mathcal{N}_S^{\mathcal{C}}$ from \cref{eq:cluster representation after lin alg} and $\mathcal{N}_{\mathcal{M}}^{\mathcal{C}}$ from \cref{eq:uniform manifolds}, as we now demonstrate. 

We first examine the right action of \(H_{\mathcal C}\) on a binary vector \(\mathbf v\), whose components encode the Ising spin configurations according to
$
v_j=\frac{1-s_j}{2}\in\mathbb F_2,
$ so that $
s_j=(-1)^{v_j}
$. It follows that \(H_{\mathcal C}\mathbf v=\mathbf 0\) if and only if every active interaction, for which \(b_i=1\), contains an even number of spins with \(v_j=1\), or, equivalently, all active interactions are satisfied. Inactive interactions, for which \(b_i=0\), impose no additional constraint because their corresponding rows in \(H_{\mathcal C}\) vanish. Thus, the spin configurations compatible with the cluster \(\mathcal C\) are in one-to-one correspondence with the vectors in \(\ker H_{\mathcal C}\). Their number is therefore
\[
\mathcal N_S^{\mathcal C}
=2^{\dim\ker H_{\mathcal C}}.
\]

Next, we aim to provide an interpretation for the kernel of $H_\mathcal{C}^T$, namely vectors that satisfy $H_\mathcal{C}^T\textbf{w}=\textbf{0}$. Each entry $w_i$ is identified with the occupation $n_i=0/1$. The image vector $H_\mathcal{C}^T\textbf{w}$ has $N_S$ entries, one per spin. For instance, activating a single plaquette or bond in $\textbf{w}$ yields, after multiplying by $H_\mathcal{C}^T$, the vector $s_j=\delta_{s_j\in c_i}$, namely activating the spins participating in the interaction. To obtain a null vector, each of the spins must appear in the image of an even number of active interactions, translating precisely to the manifold condition \cref{eq:manifold with a boundary}. To expose the cluster structure, it is convenient to introduce the reduced matrix $\tilde{H}_\mathcal{C}$, restricted to active rows $i$ for which $b_i=1$. Explicitly it is of size $|\mathcal{C}|\times\mathcal{N}_S$. With the above definitions, we find that $\ker \tilde{H}_\mathcal{C}^T$ is exactly the space of manifolds supported on the cluster $\mathcal{C}$, i.e. $\mathcal{N}^\mathcal{C}_\mathcal{M}=2^{\dim \ker \tilde{H}_\mathcal{C}^T}$.

 The rank-nullity theorem (stated explicitly in \cref{sup eq:rank nullity}) implies here that $\dim \ker \tilde{H}_\mathcal{C} + \text{Rank } \tilde{H}_\mathcal{C} = \mathcal{N}_{\text{S}}$, and $\dim \ker \tilde{H}_\mathcal{C}^T + \text{Rank }\tilde{H}_\mathcal{C}^T=|\mathcal{C}|$. Using the fact that $\text{Rank } \tilde{H}_\mathcal{C} = \text{Rank } \tilde{H}_\mathcal{C}^T$, we obtain the identity:
\begin{equation}
    \label{sup eq: euler relation}
    \dim \ker \tilde{H}_\mathcal{C} = \dim \ker \tilde{H}_\mathcal{C}^T + \mathcal{N}_S-|\mathcal{C}|
\end{equation}

Lastly, as will become important later, $\dim \ker \tilde{H}_\mathcal{C} = \dim \ker H_\mathcal{C}$ since adding a row of zeros does not alter the kernel, implying:

\begin{equation}
    \label{sup eq: euler relation final}
    \dim \ker H_\mathcal{C} = \dim \ker \tilde{H}_\mathcal{C}^T + \mathcal{N}_S-|\mathcal{C}|
\end{equation}

We are now in a position to introduce the cluster representation by considering the joint partition function for both spins and clusters ($\mathcal{Z}_{\text{cluster-spin}}$), and examine the marginalization over each set of variables. Explicitly  

\begin{equation}
    \label{sup eq: joint cluster spin}
    \mathcal{Z}_{\text{cluster-spin}}=\sum_{\{s,\mathcal{C}\}}\prod_{i}(\delta_{b_i,1}\delta_{\left(\prod_{s_j\in c_i}s_j\right),1} p_i + \delta_{b_i,0}(1-p_i))=\sum_{\{s,C\}}W(s,\mathcal{C})
\end{equation}

where $W(s,\mathcal{C})$ is the joint Boltzmann weight. The weights $p_i=1-e^{-2K}$ for plaquettes and $p_i=1-e^{-2J}$ for bonds are as previously defined. 

Keeping the spins fixed in a specific configuration, we now sum over all possible cluster configurations. Since the cluster is unconstrained, we may sum over each $b_i$ independently. If the interaction $c_i$ is satisfied for this specific spin configuration, we obtain  $1$ and otherwise $1-p_i$. 

\begin{equation}
    \label{sup eq: sum over C first step}
    \sum_{\{\mathcal{C}\}}W(s,\mathcal{C})= \prod_i\sum_{b_i=0,1}((1-p_i)\delta_{b_i,0}+p_i\delta_{\prod_{s_j\in c_i}s_j,1}\delta_{b_i,1})=\prod_i((1-p_i)+p_i\delta_{\prod_{s_j\in c_i}s_j,1}) \propto W_\mathcal{S}(s)
\end{equation}

where $W_\mathcal{S}(s)$ equals the Boltzmann weight of the spin configuration $s$ in \cref{sup eq: Potts-Higgs action}, which follows from the identity $e^{2K(\delta_{s,1}-1)}=p_i\delta_{s,1}+(1-p_i)$ for $s=-1,1$.

From the complementary perspective, we now sum over all spin configurations while keeping the cluster state fixed. We note that if $b_i=1$ the interaction must be satisfied by the spin configuration, otherwise the corresponding term vanishes. Crucially, each spin configuration obeying the above condition has precisely the same value of $W(s,\mathcal{C})$. Explicitly, 
\begin{equation}
    \label{sup eq: sum over C second step}
    \sum_{\{s\}}W(s,\mathcal{C})=2^{\dim \ker H_C}\prod_{\{i|b_i=1\}}p_i\prod_{\{i|b_i=0\}}(1-p_i)= W_{\mathcal{C}}(\mathcal{C})
\end{equation}

where the prefactor $\mathcal{N}_S^\mathcal{C}=2^{\dim \ker H_\mathcal{C}}$ equals the number of spin configurations compatible with the active interactions in the cluster, and $W_\mathcal{C}(\mathcal{C})$ is the Boltzmann weight of the cluster configuration. 

We now briefly introduce the manifold representation that follows from the high-temperature expansion:
\begin{equation}
    \label{sup eq:Ising-Higgs high T}
    \mathcal{Z}\propto\sum_{\{\sigma,\tau \}}\prod_{\{\square\}}(1+\tanh K\prod_{\mathbf{b}\in\square}\sigma_{\mathbf{b}}) \prod_{\{\mathbf{b}=(\mathbf{r},\mu)\}}(1+\tanh J\tau_{\bf{r}}\sigma_{\mathbf{b}}\tau_{\mathbf{r}+\mu}) = \sum_{\{\sigma,\tau, n \}}\prod_{\{\square\}}(\tanh K\prod_{\mathbf{b}\in\square}\sigma_{\mathbf{b}})^{n_{\square}} \prod_{\{\mathbf{b}=(\mathbf{r},\mu)\}}(\tanh J\tau_{\mathbf{r}}\sigma_{\mathbf{b}}\tau_{\mathbf{r}+\mu})^{n_{\textbf{r},\mu}}
\end{equation}

In the above equation we introduce the expansion variables $n_{\square}, n_{\textbf{r},\mu}=0/1$. As before it is convenient to use the unified notation $n_i$, where the index $i$ runs over all plaquettes and bonds. Expanding the product and summing over the spin configurations leads to two geometric constraints on $n_i$, representing the manifold condition \cref{eq:manifold with a boundary}. Identifying $\frac{p_i/2}{1-p_i/2}=\tanh{K}$ for plaquettes, and similarly for bonds, the resulting partition function is:

\begin{equation}
\label{sup eq:manifold action}
    \mathcal{Z}\propto\sum_{\{\mathcal{M}\}}\prod_{i\in \mathcal{M}}\frac{p_i/2}{1-p_i/2}\propto\sum_{\{\mathcal{M}\}}\prod_{i\in \mathcal{M}}\frac{p_i}{2}\prod_{i\notin \mathcal{M}}\left(1-\frac{p_i}{2}\right)=\sum_{\{\mathcal{M}\}} W_\mathcal{M}(\mathcal{M})=\mathcal{Z}_{\mathcal{M}}
\end{equation}

At last, we are in a position to prove that marginalizing the joint partition function \cref{eq:joint action}, indeed yields either the cluster or manifold representation. 

\begin{equation}    
    \label{sup eq:joint action}
    \mathcal{Z}_{\mathcal{J}}=\sum_{\{\mathcal{C},\mathcal{M} \} }\prod_{i}\biggl[\frac{p_i}{2}\delta_{n_i=1,b_i=1} + \frac{p_i}{2}\delta_{n_i=0,b_i=1} +(1-p_i )\delta_{n_i=0,b_i=0}\biggr] = \sum_{\{\mathcal{C},\mathcal{M}\}} W_{\mathcal{J}}(\mathcal{C},\mathcal{M})
\end{equation}

For a given valid manifold  $\{ n_i \}$, we sum over all cluster configurations. Since the cluster variables are not constrained, we can sum over $b_i=0,1$ for every $i$, giving a contribution of  $p_i/2$ for $n_i=1$ and $(1-p_i/2)$ for $n_i=0$ as required, see \cref{eq:manifold action}.

Next, we fix the cluster state and sum over all valid manifolds. If the manifold occupies any interactions outside the cluster, we obtain a vanishing contribution. Otherwise, for $b_i=1$ we obtain a factor of $p_i/2$ regardless of the value of $n_i$. Outside the cluster, $b_i=0$ enforces $n_i=0$, and we obtain a factor of $1-p_i$. Consequently, each manifold supported on the cluster has the same weight, resulting in:
\begin{equation}
    \label{sup eq: sum over WJ}
    \sum_{\{\mathcal{M}\}} W_{\mathcal{J}}(\mathcal{C},\mathcal{M})= 2^{\dim \ker \tilde{H}_\mathcal{C}^T}\prod_{\{i|b_i=1\}}\frac{p_i}{2}\prod_{\{i|b_i=0\}}(1-p_i)
\end{equation}

Using \cref{sup eq: euler relation final} leads to \cref{eq:cluster representation after lin alg} up to a constant, as required.

In the main text, we introduce the plaquette and bond expectation values, as well as the duality-symmetric and duality-antisymmetric operators $S,A$, in the spin representation. The mapping of the observables $A,S$ between the spin model and the manifold model is described in detail in \cite{somoza2021self}.

\section{Details of the CKS Algorithm }
\label{supp sec: details of algo}
As discussed in the main text, the main difficulty in devising an efficient Monte Carlo algorithm for sampling from the joint partition function \cref{eq:joint action}, is the uniform sampling of the space of manifolds restricted to a cluster $\mathcal{C}$. The key insight is that determining the space of such manifolds is equivalent to computing the kernel of the matrix:

\begin{equation}
   D_\mathcal{C}=\begin{pmatrix}
  \begin{matrix} \partial_2|_\mathcal{C} \end{matrix} & I_B|_\mathcal{C}\;\begin{matrix}  \end{matrix}
\end{pmatrix}
\label{eq: boundary matrix}
\end{equation}

where $\partial_2|_\mathcal{C}$ and $I_B|_\mathcal{C}$ are the boundary and identity operators restricted to a cluster $\mathcal{C}$. Note $D_\mathcal{C}$ coincides with $\tilde{H}_\mathcal{C}^T$ once we fix the gauge by setting $\tau=1$ for all matter spins, i.e. once all matter rows are dropped.

In principle, the kernel of an arbitrary matrix can be systematically found using Gaussian elimination. Such an approach, however, presents two main challenges that must be overcome for the algorithm to be applicable to large systems. The first obstacle is that the computational complexity of standard Gaussian elimination tends to scale as $O(|\mathcal{C}|^2)$, as we find empirically. Since $|\mathcal{C}|\sim V$ near criticality, the naive brute-force scaling is prohibitive. The second hurdle is the memory requirement, which renders the computation impractical even for moderate system sizes. 

In the following, we describe our approach, which takes advantage of the geometric properties of the problem. This allows us to dramatically reduce the computational cost of a single move to $O({L^{3.8}})$. We divide our algorithm into a preprocessing phase that allows for a significant reduction of the Gaussian elimination problem, followed by an efficient geometrically informed Gaussian elimination.

\begin{figure}[htbp]
    \centering
    \subfloat[\label{subfig:pruning_before}]{%
    \includegraphics[trim=3cm 2cm 3cm 1cm, clip, width=0.3\linewidth]{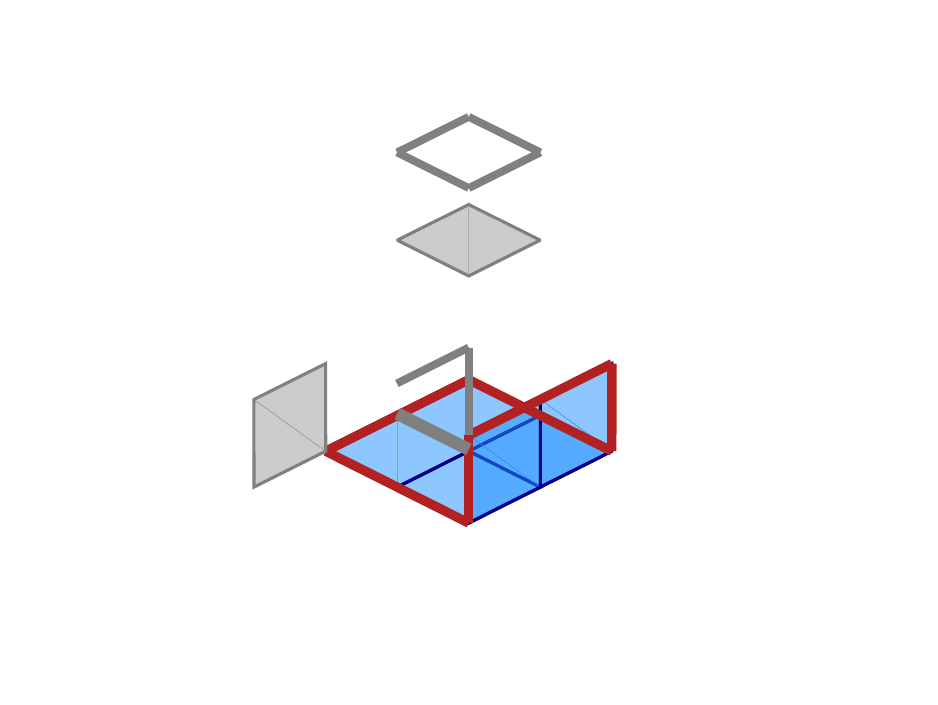}%
    }\hspace{0.1cm}
    \subfloat[\label{subfig:pruning_after}]{%
        \includegraphics[trim=3cm 2cm 3cm 2cm, clip, width=0.3\linewidth]{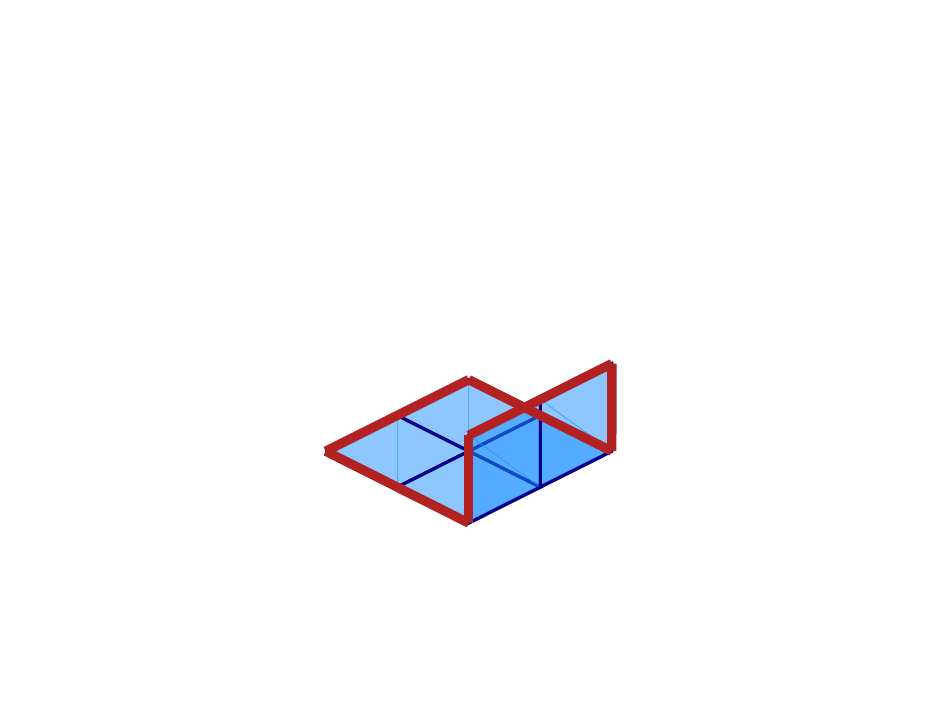}%
    }
    \caption{\textbf{Pruning example -} (a) A cluster configuration before pruning, containing redundant interactions such as a floating plaquette, a dangling bond chain, and a bond not belonging to any loop. (b) The same cluster after the geometric pruning step, leaving only the valid core structure.}
    \label{supp fig:pruning}
\end{figure}

First, we carry out a \textit{Pruning} stage, in which we identify redundant plaquettes and bonds which cannot participate in any valid manifold. These are defined by the following three geometric conditions, see \cref{supp fig:pruning}:
\begin{enumerate}
    \item A plaquette is redundant if it has at least one edge that is not touched by any other interaction (bond or plaquette) in the cluster.
    \item A bond is redundant if no plaquette in the cluster touches it. 
    \item A bond is redundant if it is not a part of a closed loop of bonds \footnote{To derive the closed loop condition define $\partial_1$ which takes bonds to their vertices. Direct calculation shows $\partial_1\circ\partial_2=0$. Applying $\partial_1$ on \cref{eq:manifold with a boundary} gives $\partial_1 n_b=0$, which is the wanted equation.}.
\end{enumerate}
As will turn out to be useful in the following, we will now prove that for each identified manifold, one can consider a reduced cluster, defined by removing from the original cluster a single bond or plaquette belonging to the manifold. Crucially, this procedure still allows us to compute a basis for the kernel of $D_\mathcal{C}$. In particular, the identified manifold, along with a basis of the manifold space of the reduced cluster, span the entire manifold space of the original cluster. 

To prove the above, consider a manifold, and for simplicity assume it is closed, i.e. that it contains no bonds. We now claim that removing a single plaquette of this manifold from the cluster reduces the dimension of $\ker D_\mathcal{C}$ by $1$. To see why this is the case, note that $\mathcal{M}=\{p_1,p_2,...,p_m\}$ being a manifold is equivalent to the statement $\partial_2(p_1\oplus p_2 \oplus...\oplus p_m)=0$ where $\oplus$ is summation mod-$2$. Now, remove $p_m$ from the cluster. The rank-nullity theorem states
\begin{equation}
    \label{sup eq:rank nullity}
    \text{Rank }D_\mathcal{C} +\dim \ker D_\mathcal{C}= N_{\text{columns}}
\end{equation}

where the $\text{Rank}$ of a matrix is the dimension of its image, and $N_{\text{columns}}$ is the number of columns. Removing $p_m$ from the cluster reduces the number of columns by $1$, and thus either the rank \textit{or} the dimension of the kernel is reduced by $1$. However, since $\mathcal{M}$ is a manifold, the image of $p_m$ can be written as a linear combination of the rest of plaquettes in the manifold, namely  $\partial_2p_m=\partial_2(p_1\oplus ...\oplus p_{m-1})$. This implies that we did not change the image of the matrix by removing $p_m$. Consequently, $\dim \ker D_\mathcal{C}$ must be reduced by $1$. Additionally, $\mathcal{M}$ is no longer in the kernel, meaning the only information lost is contained in the manifold we already found. The remaining independent basis vectors of the kernel of $D_\mathcal{C}$ are contained in the kernel of the reduced $D_{\mathcal{C}'}$. The generalization to manifolds with a boundary is straightforward by taking into account the presence of bonds in the manifold constraint. 

This points to an efficient algorithm, in which we identify a large portion of the manifold basis, using efficient geometric approaches, without resorting to the expensive Gaussian elimination stage. Crucially, the sequential removal of degrees of freedom as outlined above associated with each manifold combined with pruning, triggers a cascade of elimination of degrees of freedom and dramatically reduces the size of the effective matrix processed. Below we describe several computationally inexpensive methods for identifying manifolds. 

\begin{figure}[htbp]
    \centering
    \subfloat[\label{}]{%
        \includegraphics[trim=1cm 1cm 1cm 1cm, clip, width=0.31\linewidth]{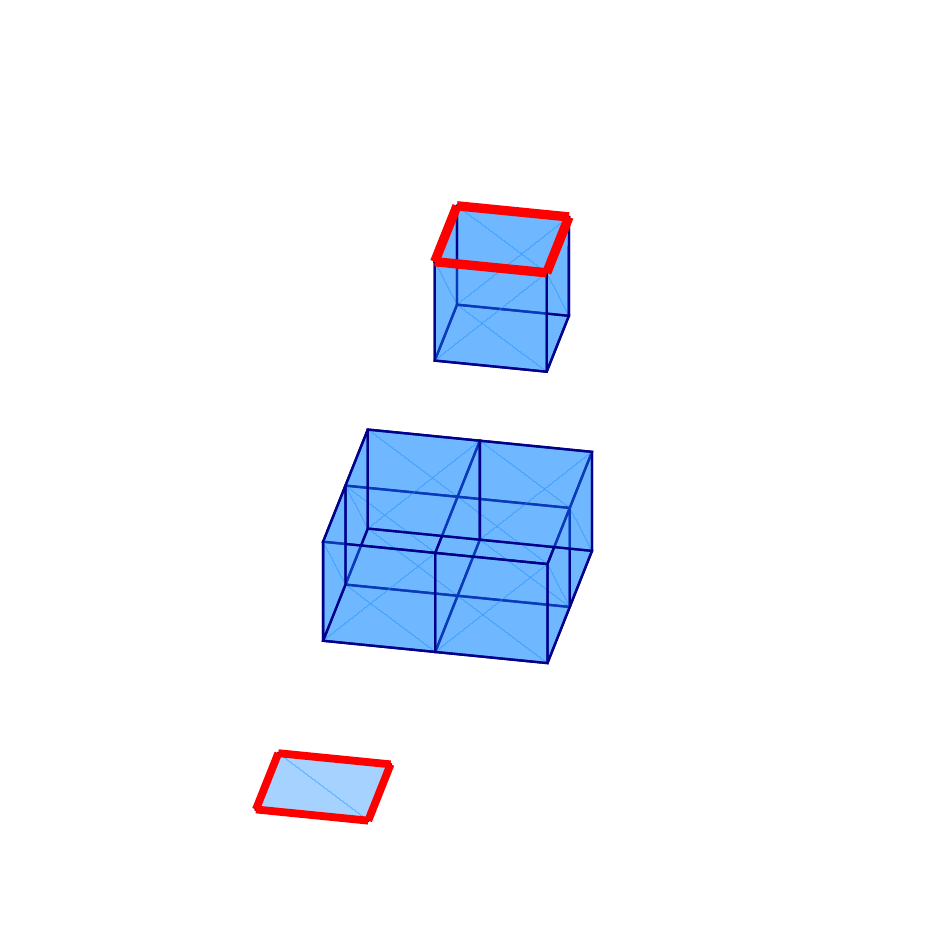}%
    }\hspace{0.1cm}
    \subfloat[\label{subfig:cascade_punctured}]{%
        \includegraphics[trim=1cm 1cm 1cm 1cm, clip, width=0.31\linewidth]{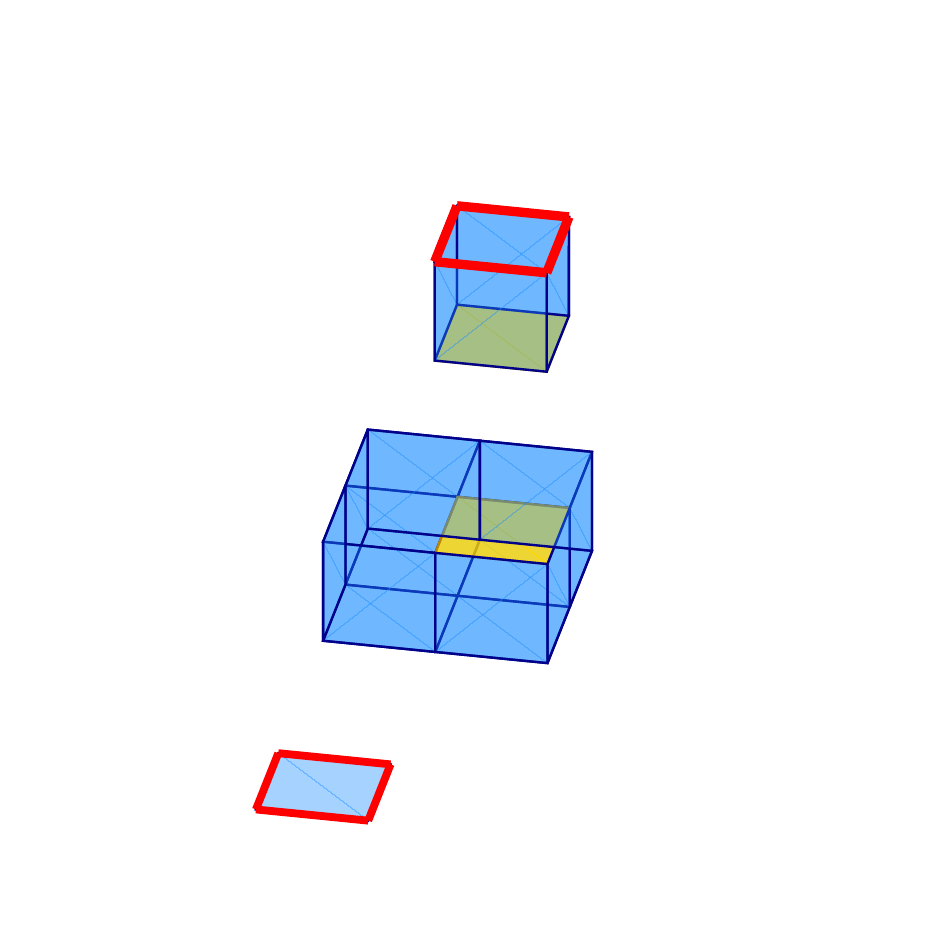}%
    }\hspace{0.1cm}
    \subfloat[\label{subfig:cascade_pruned}]{%
        \includegraphics[trim=1cm 1cm 1cm 1cm, clip, width=0.31\linewidth]{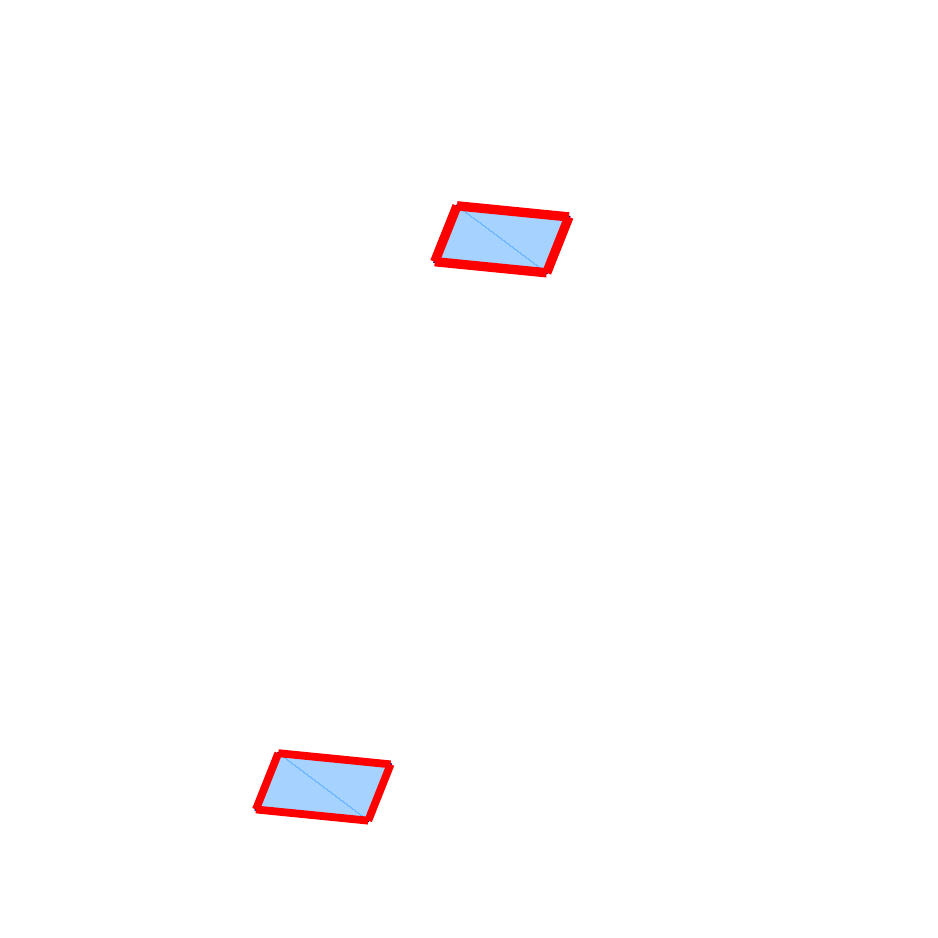}%
    }
    \caption{\textbf{Contractible manifold example -} (a) Initial cluster state containing two closed, contractible manifolds (a cube and a rectangular box) alongside two manifolds composed of a plaquette and a bond loop. (b) The two closed manifolds are found, and a single plaquette (yellow) is artificially removed from each, creating an open boundary. (c) The resulting state after the pruning rules are applied. The rectangular box completely vanishes, while the cube collapses until the cascade is halted by the bond loop, leaving only the top face intact.}
    \label{supp fig: closed manifolds}
\end{figure}

The first method, which we empirically find to detect approximately $90\%$ of the basis of the complete manifold space, is to identify a basis for closed, contractible manifolds, see \cref{supp fig: closed manifolds}. Topologically, such manifolds are shaped like a box, and, by definition, being contractible means that each is the boundary of a connected set of cubes in the lattice. We map these volumes by defining the dual lattice with vertices on the cubes. Two vertices are connected only if the cubes are neighbors, and the plaquette between them is \textit{not} in the cluster. This procedure turns plaquettes into rigid walls, partitioning the volume of the dual lattice. In practice, we use a breadth-first search (BFS) to compute this partition in linear time $O(V)$.  

Going beyond closed manifolds, one can also identify simple manifolds with boundary by searching for bond loops of length $4$ and $6$ together with their enclosed minimal plaquette surfaces. This computation is also linear in the volume. It also has the benefit of allowing the elimination of bonds associated with each found manifold with a boundary.

Finally, the Gaussian elimination itself can be optimized by exploiting constraints dictated by the geometry, through one further preprocessing stage.

\begin{figure}[htbp]
    \centering
    \subfloat[\label{subfig:gluing_before}]{%
        \includegraphics[trim=1cm 1cm 1cm 1cm, clip, width=0.25\linewidth]{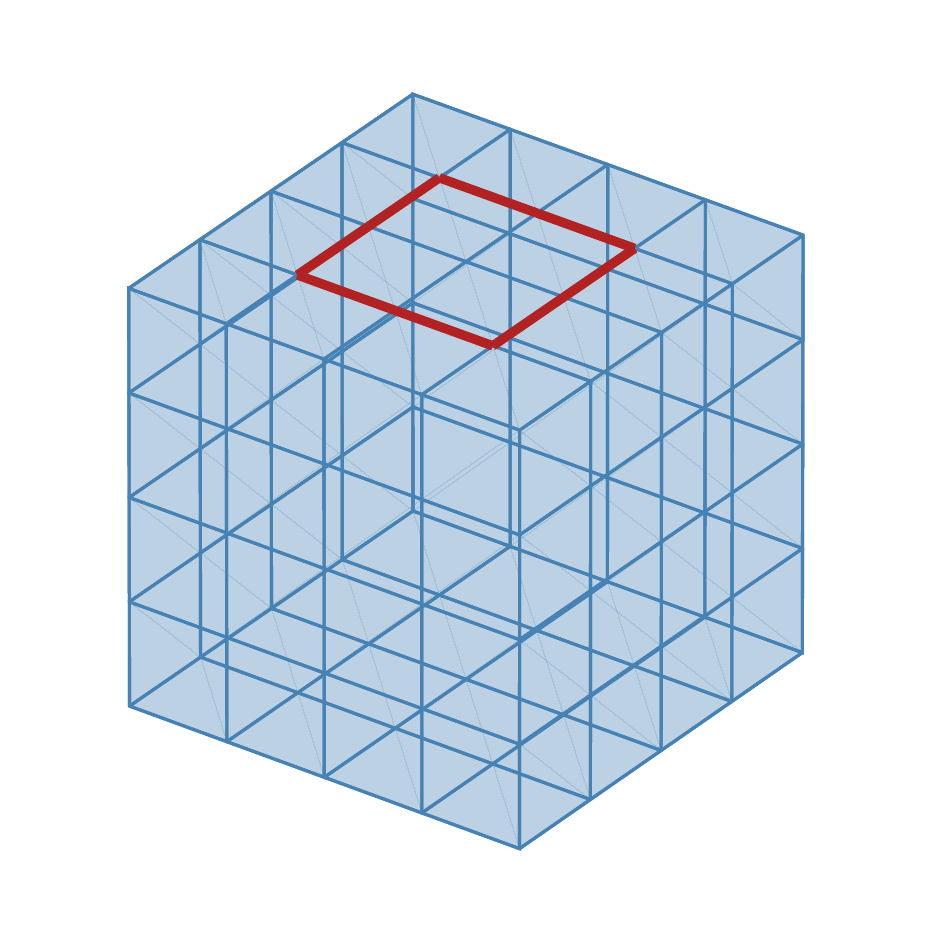}%
    }\hspace{0.3cm}
    \subfloat[\label{subfig:gluing_after}]{%
        \includegraphics[trim=1cm 1cm 1cm 1cm, clip, width=0.25\linewidth]{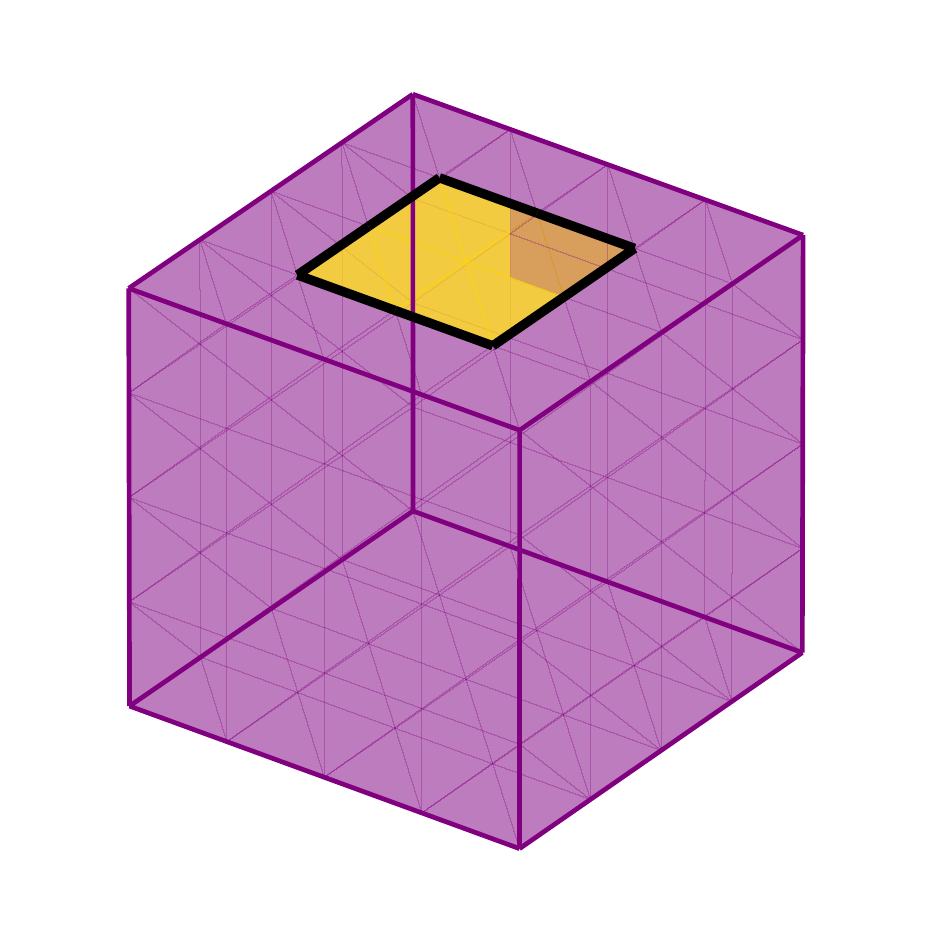}%
    }
    \caption{\textbf{Gluing example -} (a) A cluster containing a closed surface of plaquettes and a loop of bonds, with many independent microscopic variables. (b) After gluing, the local manifold constraints bind these variables, resulting in three macro-variables: the plaquettes enclosed by the bond loop (yellow), the plaquettes outside the loop (purple), and the loop itself (black).}
    \label{supp fig:gluing}
\end{figure}

Consider an edge in the lattice. Four plaquettes and one bond interaction can contain it. The special case where exactly two interactions in the cluster touch it allows us to simplify the problem. Indeed, if a manifold contains one of these two interactions, to obey \cref{eq:manifold with a boundary} it must contain the other as well. Practically, we may now replace the two microscopic variables by a single glued variable, which is $\partial_2p_1\oplus \partial_2p_2$ for the case of two plaquettes and $\partial_2p\oplus b$ for a plaquette and a bond. We glue together sets of plaquettes and bonds obeying this condition, which is equivalent to carrying out column operations in the Gaussian elimination, see \cref{supp fig:gluing}. Calculating these macroscopic variables is done in linear time via disjoint set union (DSU). 
We summarize our algorithm:

\begin{enumerate}
    \item For every manifold found in the following, add it to the manifold state with probability $\frac{1}{2}$.
    \item Find all closed loops of size $4,6$ whose enclosed plaquettes belong to the cluster. For every
    loop found, choose a bond from it and remove it from the cluster.
    \item Find all closed contractible manifolds using BFS. For every such manifold, choose a plaquette from it and remove it from the cluster.
    \item Prune the cluster.
    \item Perform optimized Gaussian elimination over the full cluster to find the remaining manifolds.
\end{enumerate}

\section{Measuring the Fredenhagen--Marcu Order Parameter}

We first derive the contractibility estimator used for the Wilson and
Fredenhagen--Marcu lines. The formulation below generalizes the argument
of Refs.~\cite{brower1990random,eldridge2026cellular} to an arbitrary
binary interaction matrix $H_{\mathcal C}$ and includes open lines with
matter endpoints.

Let $\mathbf v\in\mathbb F_2^{N_S}$ encode the matter and gauge
spins according to $s_j=(-1)^{v_j}$. For a fixed cluster $\mathcal C$,
the joint cluster--spin weight $W(\mathbf v,\mathcal C)$ defined in
\cref{sup eq: joint cluster spin} is identical for all compatible spin
configurations and vanishes for incompatible ones. Since compatibility
is equivalent to $H_{\mathcal C}\mathbf v=\mathbf 0$, the compatible
configurations are uniformly distributed over $\ker H_{\mathcal C}$.

Let
$\boldsymbol{\gamma}_{\ell}
=(\gamma_{\ell,1},\ldots,\gamma_{\ell,N_S})$
denote the support vector of the line operator, where
$\gamma_{\ell,j}=1$ if the spin $s_j$ belongs to the line and
$\gamma_{\ell,j}=0$ otherwise. Thus, its nonzero entries mark the
gauge-bond spins along the path and, for an open line, the matter spins
at its two endpoints. In the matter--gauge ordering,
$
    \boldsymbol{\gamma}_{\ell}=(\partial_1\ell,\ell)
$, where $\partial_1\ell$ vanishes for a closed loop. The corresponding
line operator is
\begin{equation}
    W_{\ell}(\mathbf v)
    =\prod_{j=1}^{N_S}s_j^{\gamma_{\ell,j}}
    =(-1)^{\mathbf v\cdot\boldsymbol{\gamma}_{\ell}},
    \qquad
    \mathbf v\cdot\boldsymbol{\gamma}_{\ell}
    \equiv
    \bigoplus_{j=1}^{N_S}v_j\gamma_{\ell,j}.
\end{equation}
Because compatible configurations have equal conditional weight,
\begin{equation}
    \left\langle W_{\ell}\middle|\mathcal C\right\rangle
    =
    \frac{1}{2^{\dim\ker H_{\mathcal C}}}
    \sum_{\mathbf v\in\ker H_{\mathcal C}}
    (-1)^{\mathbf v\cdot\boldsymbol{\gamma}_{\ell}}.
    \label{sup:eq:conditional-line-average}
\end{equation}

A line is contractible within $\mathcal C$ if its support can be
constructed as a sum modulo two of the spin supports of active
interactions, namely if
$\boldsymbol{\gamma}_{\ell}\in\operatorname{Im}H_{\mathcal C}^T$.
Since
$\operatorname{Im}H_{\mathcal C}^T=(\ker H_{\mathcal C})^\perp$,
a contractible line is orthogonal to every compatible spin
configuration. Therefore,
$\mathbf v\cdot\boldsymbol{\gamma}_{\ell}=0$ for every
$\mathbf v\in\ker H_{\mathcal C}$, and every compatible configuration
contributes $W_{\ell}=1$.

Conversely, if the line is not contractible, then
$\boldsymbol{\gamma}_{\ell}\notin(\ker H_{\mathcal C})^\perp$.
Consequently, there exists at least one
$\mathbf u\in\ker H_{\mathcal C}$ such that
$\mathbf u\cdot\boldsymbol{\gamma}_{\ell}=1$. Fix any $\mathbf u\in\ker H_{\mathcal C}$ satisfying
$\mathbf u\cdot\boldsymbol{\gamma}_{\ell}=1$. This condition implies
$\mathbf u\neq\mathbf 0$, since the zero vector has vanishing inner
product with every vector. Hence
$\mathbf v\oplus\mathbf u\neq\mathbf v$ for every compatible
configuration $\mathbf v$. Applying the map twice returns the original
configuration. The compatible configurations therefore divide into
disjoint pairs of the form
$\{\mathbf v,\mathbf v\oplus\mathbf u\}$. The two configurations in
each pair contribute opposite signs because
$
    W_{\ell}(\mathbf v\oplus\mathbf u)
    =-W_{\ell}(\mathbf v)
$.
Thus, the contributions cancel pairwise and the conditional expectation
vanishes.
Combining the two cases gives
\begin{equation}
    \left\langle W_{\ell}\middle|\mathcal C\right\rangle
    =
    \mathbf 1\!\left[
        \boldsymbol{\gamma}_{\ell}
        \in\operatorname{Im}H_{\mathcal C}^T
    \right].
    \label{sup:eq:conditional-contractibility}
\end{equation}
This result holds for any binary interaction matrix
$H_{\mathcal C}$ and any observable whose spin support is represented
by a binary vector.

We now specialize to the Ising--Higgs model. Writing a combination of
active interactions as a vector $(P,B)$, where $P$ and $B$ specify active
plaquettes and bonds, respectively, gives
\begin{equation}
    H_{\mathcal C}^T(P,B)
    =
    \left(\partial_1B,\partial_2P\oplus B\right).
\end{equation}
It follows that
\begin{equation}
    \boldsymbol{\gamma}_{\ell}
    \in\operatorname{Im}H_{\mathcal C}^T
    \quad\Longleftrightarrow\quad
    \exists(P,B)\subseteq\mathcal{C} \text{ such that }\ell=\partial_2P\oplus B
    \quad\Longleftrightarrow\quad
    \ell\in\operatorname{Im}D_{\mathcal C}.
    \label{sup:eq:H-D-equivalence}
\end{equation}
The matter endpoints are reproduced automatically because applying
$\partial_1$ to $\ell=\partial_2P\oplus B$ gives
$\partial_1\ell=\partial_1B$, where we used
$\partial_1\partial_2=0$. Thus, membership in
$\operatorname{Im}H_{\mathcal C}^T$ is equivalent to the line being
contractible within the cluster.

Averaging over the cluster distribution therefore gives
\begin{equation}
    \left\langle W_{\ell}\right\rangle
    =
    \Pr_{\mathcal C}\!\left[
        \ell\in\operatorname{Im}D_{\mathcal C}
    \right],
    \label{sup:eq:contractibility-estimator}
\end{equation}
where $\Pr_{\mathcal C}$ denotes probability with respect to the cluster
marginal. In particular, the finite-size Fredenhagen--Marcu estimator is
\begin{equation}
    O_{\mathrm{FM}}(R)
    =
    \frac{
        \Pr_{\mathcal C}\!\left[
            \ell_{R/2}^{\mathrm{open}}
            \in\operatorname{Im}D_{\mathcal C}
        \right]
    }{
        \sqrt{
            \Pr_{\mathcal C}\!\left[
                \ell_R^{\mathrm{closed}}
                \in\operatorname{Im}D_{\mathcal C}
            \right]
        }
    }.
\end{equation}

Crucially, the above is an improved estimator, as it carries out the summation over all compatible spin configurations, similarly to the well-known Swendsen-Wang improved estimator.

To determine whether a path belongs to
$\operatorname{Im}D_{\mathcal C}$, we perform Gaussian elimination on
$D_{\mathcal C}$ and obtain a basis for its column space. In this basis, the matrix has an upper-triangular (echelon) form. To determine whether a given vector belongs to the image, one must verify that it is a linear combination of the basis vectors. We perform this check iteratively by eliminating each nonzero entry of the bond vector $\ell$.
Starting with the nonzero entry that has the highest index, we sum it
with a basis column having the same highest index. This eliminates this entry, lowering the highest-index nonzero entry. This procedure is repeated
until the vector either vanishes or no matching basis vector is available. A
vanishing remainder proves that the vector belongs to the image, and hence that the line is contractible. By contrast, encountering a
nonzero remainder with no corresponding basis vector means that $\ell$ does not belong to the image, and hence it is not contractible.

Measuring contractibility requires Gaussian elimination on the full
cluster matrix, without the pruning and gluing simplifications described
above. The computational cost of this procedure restricts the
calculation to systems of size $L\leq64$.

We now derive an estimator for the magnetic 't Hooft line. For a given dual path, $\tilde{\gamma}$, defined on the dual cubic lattice, we denote by $\tilde{\boldsymbol{\gamma}}_F$ its indicator vector. That is, for each plaquette the path $\tilde{\gamma}$ traverses an odd number of times, we set the appropriate index to $(\tilde{\boldsymbol{\gamma}}_F)_i=1$, and $0$ otherwise. Note that, as before, the index $i$  enumerates all interactions and hence it trivially holds that $(\tilde{\boldsymbol{\gamma}}_F)_i=0$ for a bond interaction $i$. The magnetic 't Hooft line is then defined as the ratio  $W^{\mathbf{m}}_{\tilde{\gamma}}=\frac{\mathcal{Z}[\tilde{\boldsymbol{\gamma}}_F]}{\mathcal{Z}}$ where $Z[\tilde{\boldsymbol{\gamma}}_F]$ is the partition function with the plaquette coupling $K$ switched to $-K$ wherever $(\tilde{\boldsymbol{\gamma}}_F)_i=1$ \cite{de2001t}. In the manifold representation, this quantity takes the form  $W^{\mathbf{m}}_{\tilde{\gamma}}=\langle (-1)^{\textbf{n}\cdot \tilde{\boldsymbol{\gamma}}_F}\rangle_{\mathcal{M}}$, as can be inferred from \cref{sup eq:Ising-Higgs high T} by changing the sign of the appropriate plaquette coupling in the high-temperature expansion. Here, \textbf{n} is the vector representing the manifold state, with $n_i=1$ indicating an occupied interaction and $n_i=0$ an unoccupied one, and the dot product is over $\mathbb{F}_2$. 

In the cluster-manifold representation, we can evaluate $W^{\mathbf{m}}_{\tilde{\gamma}}$ using the joint representation defined in the main text. Fixing a cluster $\mathcal{C}$, and once again using the fact that all manifolds supported only on $\mathcal{C}$ have equal conditional weight, we obtain the sum

\begin{equation}
   \langle W^{\mathbf{m}}_{\tilde{\gamma}}|\mathcal{C}\rangle = \frac{1}{2^{\dim \ker \tilde{H}_C^T}}\sum_{\mathbf{n}\in \ker \tilde{H}_C^T} (-1)^{\textbf{n}\cdot \tilde{\boldsymbol{\gamma}}_F|_C}
\end{equation}

Here we have used the reduced matrix $\tilde{H}_C^T$, as discussed in the detailed derivation of the joint representation. Correspondingly, the dot product is now between a manifold and the dual path vector restricted to the cluster, $\tilde{\boldsymbol{\gamma}}_F|_C$. Plaquettes crossed by the dual path but lying outside of the cluster do not contribute to the sum as the manifolds are not supported there, i.e. $\mathbf{n}_i=0$ outside the cluster. 

In an analogous calculation to the one above, we find that if $\tilde{\boldsymbol{\gamma}}_F|_C$ is perpendicular to the entire manifold space, then the sum equals $1$, and it is $0$ otherwise, that is

\begin{equation}
   \langle W^{\mathbf{m}}_{\tilde{\gamma}}|\mathcal{C}\rangle = \textbf{1}[\tilde{\boldsymbol{\gamma}}_F|_C \in (\ker \tilde{H}_C^T)^\perp]
   \label{sup eq: magnetic fm perp condition}
\end{equation}

Using the fact that $\operatorname{Im}\tilde{H}_{\mathcal C}=(\ker \tilde{H}_{\mathcal C}^T)^\perp$, together with the above relation between $\tilde{H}_C$ and $D_C$, averaging over the cluster distribution gives

\begin{equation}
    \left \langle W^{\mathbf{m}}_{\tilde{\gamma}}\right\rangle
    =
    \Pr_{\mathcal C}\!\left[
        \tilde{\boldsymbol{\gamma}}_F|_C\in\operatorname{Im}D_{\mathcal C}^T
    \right],
    \label{sup eq: magnetic final}
\end{equation}

Crucially, as opposed to the Wilson line estimator, this quantity is readily evaluated within the existing machinery of our CKS algorithm, since at each step we obtain a basis for the manifold space. Indeed, the vector $\tilde{\gamma}_F|_C$ is orthogonal to $\ker \tilde{H}_C^T$ if and only if it is orthogonal to each basis vector.

\section{Improved Estimators}
\label{supp sec: improved est}

In this section, we derive a class of improved estimators that carry out an exact averaging over the ensemble of manifolds restricted to a certain cluster, as is naturally generated during the evolution of our Markov chain. We focus on observables that are linear in the manifold representation \cref{eq:manifold action}:
\begin{equation}
    \label{supp eq: general linear operator}
    O_\mathcal{M}=c+\sum_j w_j n_j.
\end{equation}
Here, $n_j$ are the components of the occupation vector defining the manifold $\mathcal{M}$.
Important instances of such observables are the duality-symmetric and duality-antisymmetric operators, $S$ and $A$, respectively.
Given a basis for the manifold space $\{\mathcal{M}_\ell\}_{\ell=1}^k$, any manifold can be written as the linear combination $\mathcal{M}_{\kappa}=\bigoplus_{\ell=1}^k \kappa_\ell\mathcal{M}_\ell$, where the binary coefficients $\kappa_\ell=0,1$ indicate whether we include a certain basis element in the manifold. For a given cluster $\mathcal{C}$, all manifolds carry an equal weight. So for an observable $f(O)$ we can write the improved estimator
\begin{equation}
    \label{supp eq: improved est definition}
    \langle f(O)\rangle = \frac{1}{2^k}\sum_{\{\kappa\}} f(O_{\mathcal{M}_{\kappa}})
\end{equation}

Our focus will be on quadratic functions $f(O)=O^2$. We define dynamical (frozen) variables as interactions that (do not) belong to any basis manifold. A \textit{class} is a set of interactions that belong to exactly the same set of basis manifolds. This definition is basis-independent, and it is valid even with an overcomplete basis.

With the above definitions, we compute an improved estimator for a product of two interactions labeled  $B_i,B_j$:
\begin{equation}
    \label{supp eq: product of plaqs improved est}
    \langle B_iB_j\rangle=\frac{1}{2^k}\sum _{\{\kappa\}}\tilde{n}_{i,\kappa} \tilde{n}_{j,\kappa},
\end{equation}
 where we define $\tilde{n}_{i,\kappa}=\delta_{B_i\in M_\kappa}=\oplus_{\ell=1}^k \kappa_\ell \delta_{B_i\in\mathcal{M}_\ell}$. We note that $\tilde{n}_{i,\kappa}$ is the mod-$2$ sum of independent coin tosses $\kappa_\ell$ projected onto the constraint $\delta_{B_i\in\mathcal{M}_\ell}$. If $B_i$ and $B_j$ are dynamical but \textit{not} in the same class, the pair $\tilde{n}_{i,\kappa},\tilde{n}_{j,\kappa}$ is an independent pair of binary variables since at least one of them contains an independent coin toss. Therefore, the sum over $\kappa$ in \cref{supp eq: product of plaqs improved est} averages to $\frac{1}{4}$. On the other hand, if they are in the same class, then $\tilde{n}_{i,\kappa}\tilde{n}_{j,\kappa}=\tilde{n}_{i,\kappa}$ and averaging (a binary variable) gives $\frac{1}{2}$. Lastly, if at least one of the pair $B_i,B_j$ is frozen, each term in the sum vanishes and we obtain $0$.

The general form of a linear operator squared is given by \cref{supp eq: improved est definition}:
\begin{equation}
    \label{supp eq: improved est open parenthesis}
    \langle O^2 \rangle = \frac{1}{2^k}\sum_{\{\kappa \}}\biggl(\sum_{i,j}w_i w_j \tilde{n}_{i,\kappa} \tilde{n}_{j,\kappa} + 2c\sum_{i}w_i\tilde{n}_{i,\kappa} +  c^2 \biggr)
\end{equation}

Given the above discussion, we can split the double sum into three cases: (i) at least one frozen variable; (ii) both variables are dynamical but in different classes; and (iii) both variables are dynamical and in the same class. We label the classes by $\eta$ and define the weight of the class by $W_\eta=\sum_{j\in\eta}w_j$. 

The double sum over $i,j$ in \cref{supp eq: improved est open parenthesis} can be rearranged as a sum over classes:

\begin{equation}
    \label{supp eq: improved est almost final}
    \langle O^2 \rangle = \frac{1}{2}\sum_{\eta}W_\eta^2 + \frac{1}{4}\sum_{\eta\neq \eta'}W_{\eta} W_{\eta'}+c\sum_{\eta}W_{\eta}+c^2=\left(\frac{1}{2}\sum_\eta W_\eta +c\right)^2 +\frac{1}{4}\sum_{\eta}W_\eta^2
\end{equation}

where we used the identity $\left(\sum_{\eta}W_\eta\right)^2=\sum_{\eta}W_{\eta} ^2+\sum_{\eta \neq \eta'}W_\eta W_{\eta '}$.

The first term in the right hand side of \cref{supp eq: improved est almost final} is identified with $\langle O\rangle^2$ and the second term equals $\text{Var}(O)$, where the variance is with respect to this uniform ensemble of manifolds. We find that the improved estimators for $A^2,S^2$ defined by the observables in \cref{eq: dual operators} reduce variance by a modest factor of approximately $1.4$.

\section{Swendsen-Wang Monte Carlo Simulations}
\label{supp sec: SW MC}

Here we briefly present a Swendsen-Wang (SW) type algorithm for the Ising-Higgs model and discuss some results. A full derivation of the Monte Carlo scheme for general $\mathbb{Z}_2$ systems with positive couplings can be found in \cite{vazirani2025code}.

The algorithm is based on the SW partition function, coupling the spins and clusters (this is equivalent to \cref{sup eq: joint cluster spin}):

\begin{equation}
    \label{supp eq: SW partition function}
    \mathcal{Z}_{\text{SW}} = \sum_{\{s,\mathcal{C}\}}\Delta(s,\mathcal{C})\prod_{i}\left(p_i\delta_{b_i,1} +(1-p_i)\delta_{b_i,0} \right)
\end{equation}
where, as before, $i$ iterates over the interactions and $p_i$ is defined in the main text. The function $\Delta(s,\mathcal{C})$ equals $1$ if all interactions in $\mathcal{C}$ are in their ground state for the spin configuration $s$, and $0$ otherwise.

One can verify that summing over either set of variables yields the partition function of the other.

The algorithm is given by the following generalization of the SW algorithm:

\begin{enumerate}
    \item Given $s$, go over all interactions. For every interaction $i$, if it is satisfied, add it to the cluster with probability $p_i$.
    \item The cluster sampled in the previous step has an associated parity-check matrix $H_\mathcal{C}$. Sample a spin configuration $\tilde{s} \in \ker H_\mathcal{C}$ uniformly, and update the state by $s\rightarrow s\cdot \tilde{s}$.
\end{enumerate}

Refs. \cite{ben1990critical,pizzimenti2025generalized} apply this algorithm to several pure LGTs, including the pure $\mathbb{Z}_2$ gauge theory. In that case, the authors show the algorithm overcomes critical slowing down. 

\begin{figure}
    \centering
    \includegraphics[width=0.5\linewidth]{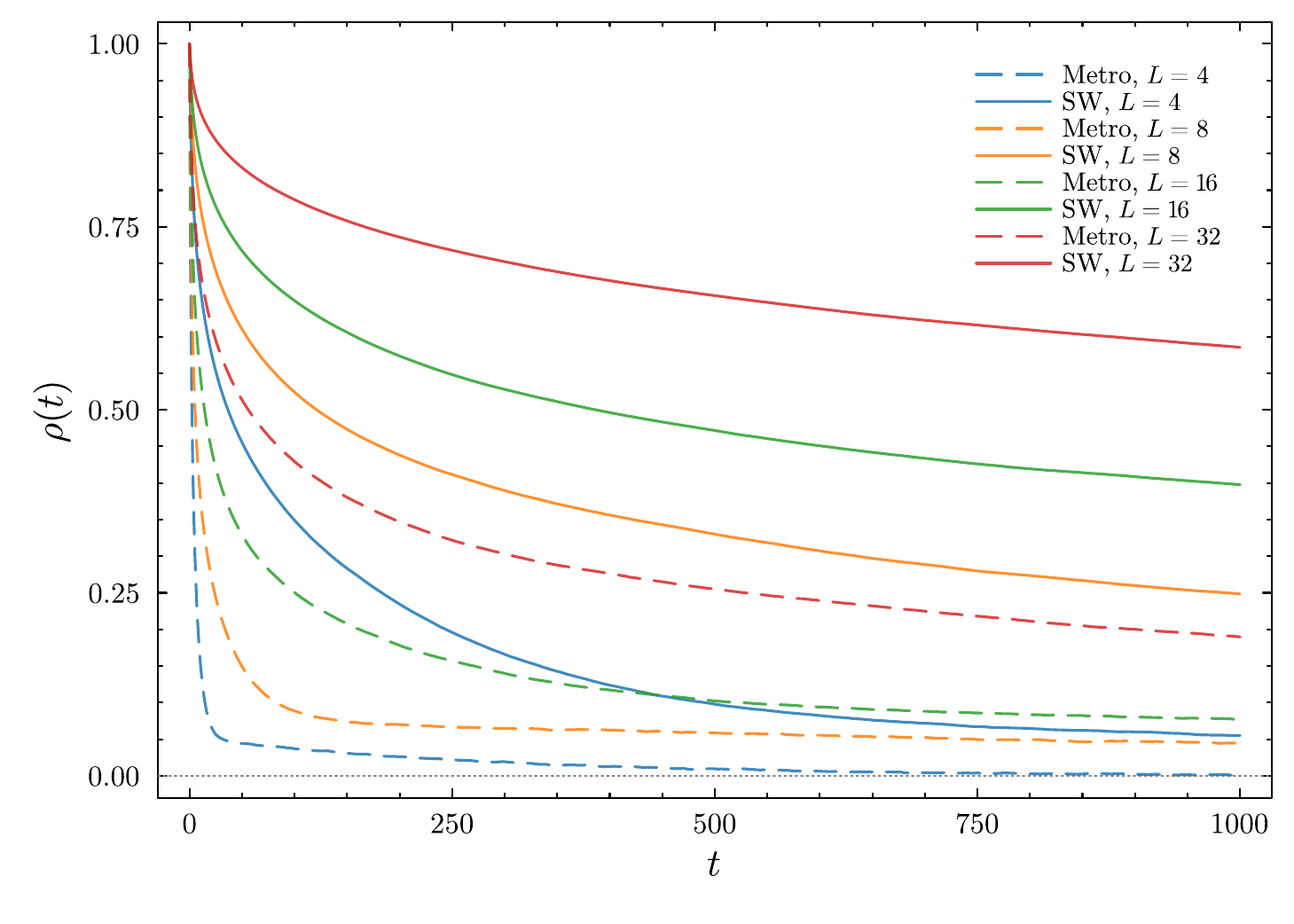}
    \caption{\textbf{Autocorrelation decay of Metropolis and SW algorithms - } The autocorrelation function of $A^2$ for the Metropolis (dashed) and SW (solid) algorithms shows that the cluster algorithm is no better than the standard, single spin, Metropolis update.}
    \label{fig:sw vs metro}
\end{figure}

Upon introducing matter, the spin updates within a connected cluster are what we call truncated gauge transformations. Given a cluster $\mathcal{C}$ and a vertex in the cluster, we apply a gauge transformation only on bonds within $\mathcal{C}$. We may apply a truncated gauge transformation for every vertex in the cluster with probability $1/2$, picking a random element of the kernel as needed. We find that this move does not improve the Monte Carlo dynamics, as indicated in \cref{fig:sw vs metro}. 

A heuristic explanation for this fact is as follows. Step 2 applies a symmetry of the Ising-Higgs action in \cref{eq:Ising-Higgs action}, where the symmetries are gauge transformations. Applying a truncated gauge transformation to a state changes the physical observables only at the boundary of the cluster, diminishing the algorithm's effectiveness. This is in contrast to systems with a global symmetry, such as the Ising model, which is dual to the pure $\mathbb{Z}_2$ LGT.

\section{Additional details regarding finite-size scaling}

\subsection{Convergence of the crossings to the critical point}
\label{supp sec: xc crossing points}

The observables $Y(L,x)=\frac{\xi_A}{L}$, $1/\nu(L,x)$ and $x_A(L,x)$ are all RG-invariant quantities up to finite-size corrections, which cross at the critical point $x_c$ in the thermodynamic limit. Specifically, $Y$ crosses at some universal amplitude, while $1/\nu(L,x)$ and $x_A(L,x)$ cross at the values of the corresponding critical exponents. For each of these observables, we denote by $x_c(L)$ the crossing point of the curves belonging to $L$ and $2L$ in the case of $Y$, or to the pairs $(L,2L)$ and $(2L,4L)$ in the other cases. These finite-size critical points converge to $x_c$ in the thermodynamic limit.

\begin{figure*}[b]
    \centering
    \subfloat[\label{subfig:crossings Y}]{%
        \includegraphics[width=0.24\linewidth]{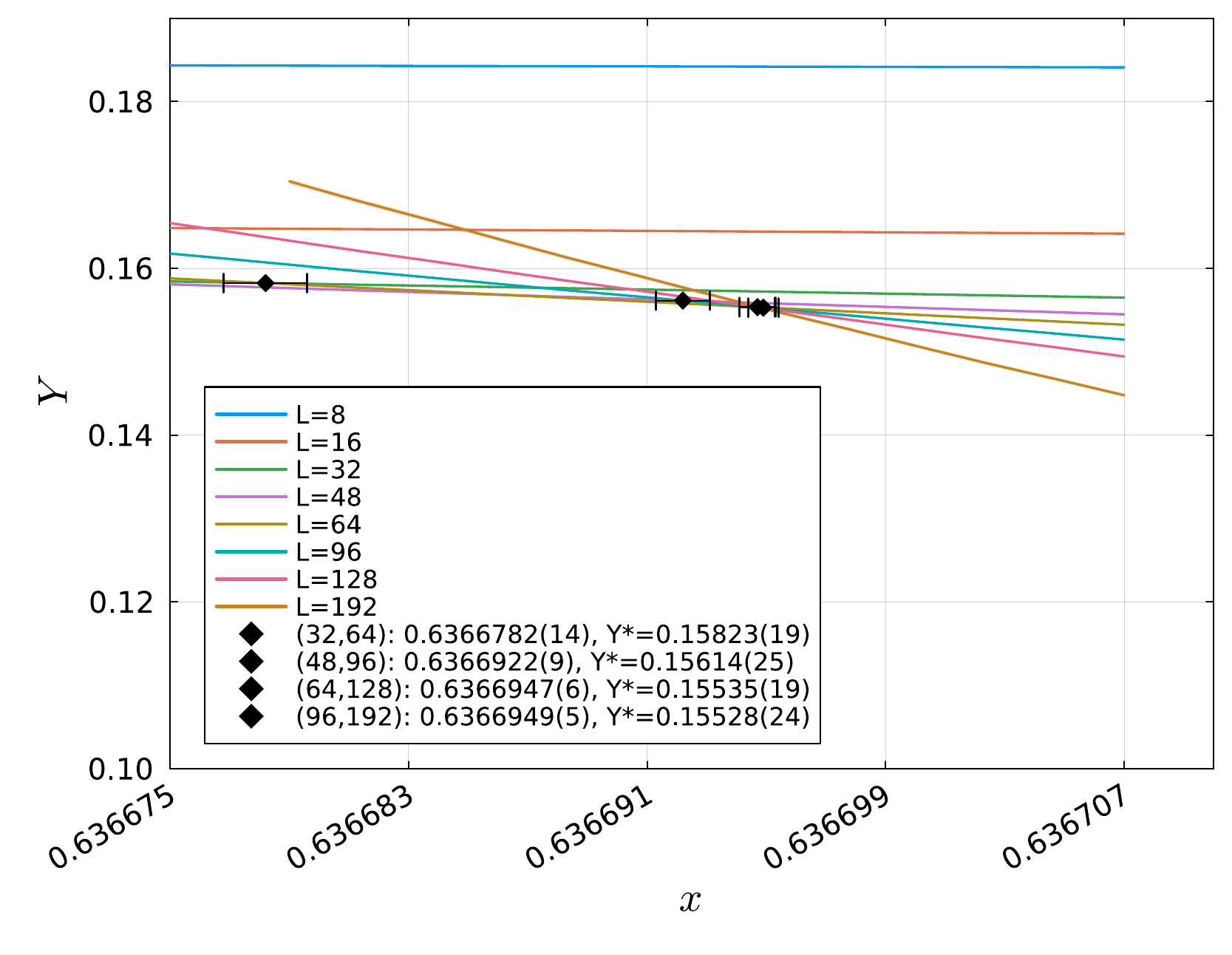}
    }\hfill
    \subfloat[\label{subfig:crossings 1/nu}]{%
        \includegraphics[width=0.24\linewidth]{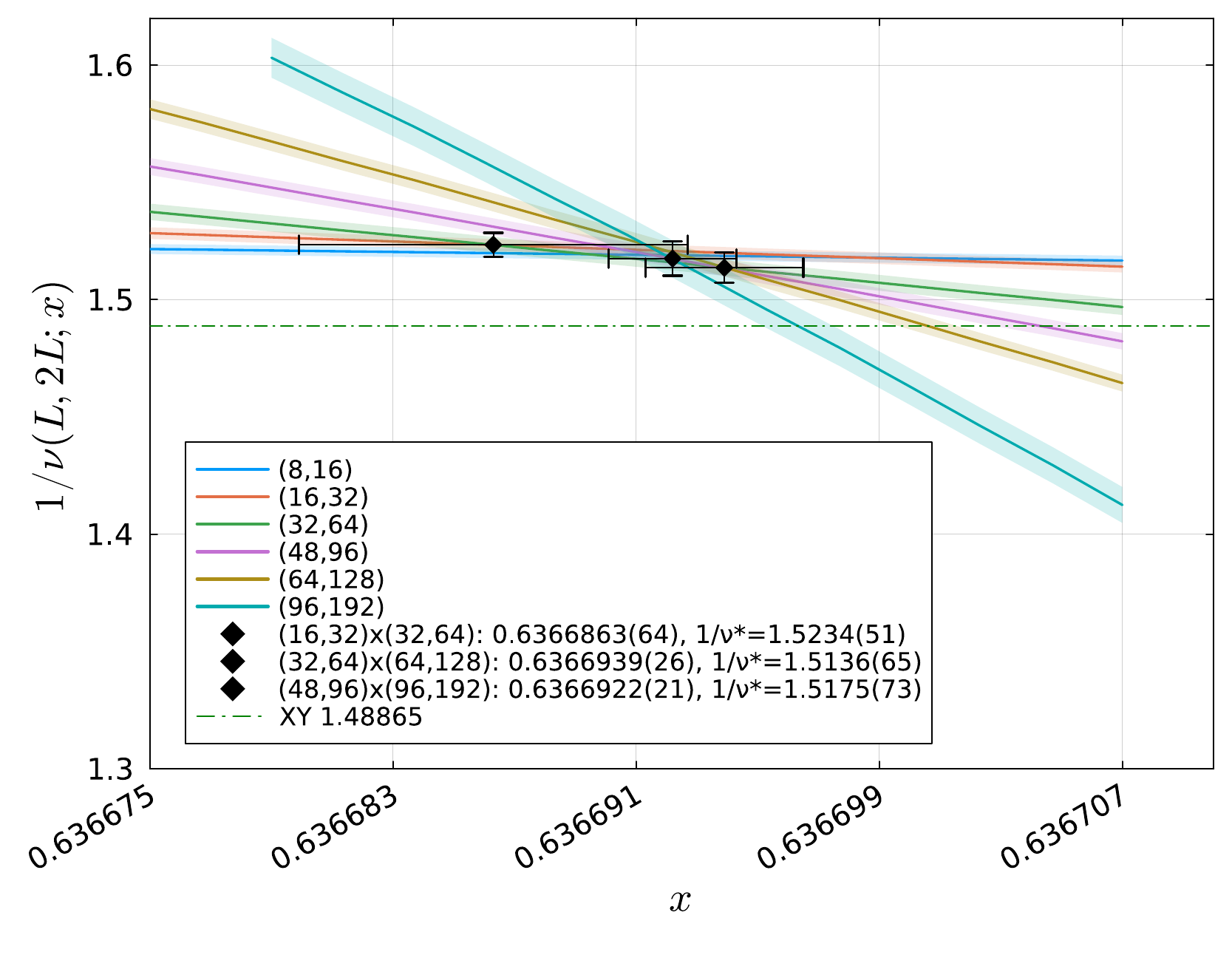}
    }\hfill
    \subfloat[\label{subfig:crossings xA}]{%
        \includegraphics[width=0.24\linewidth]{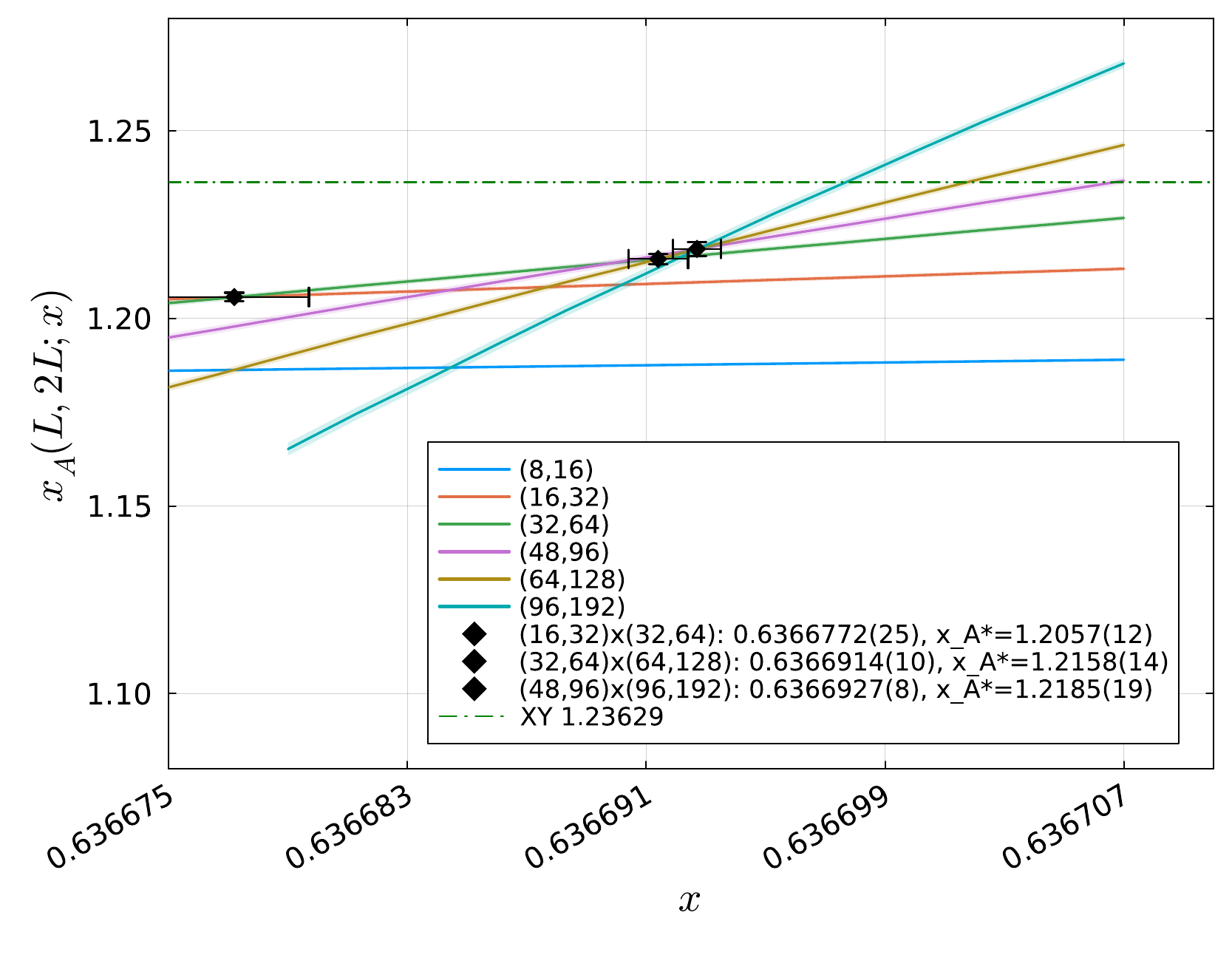}
    }\hfill
    \subfloat[\label{subfig:x_c flow all}]{%
        \includegraphics[width=0.24\linewidth]{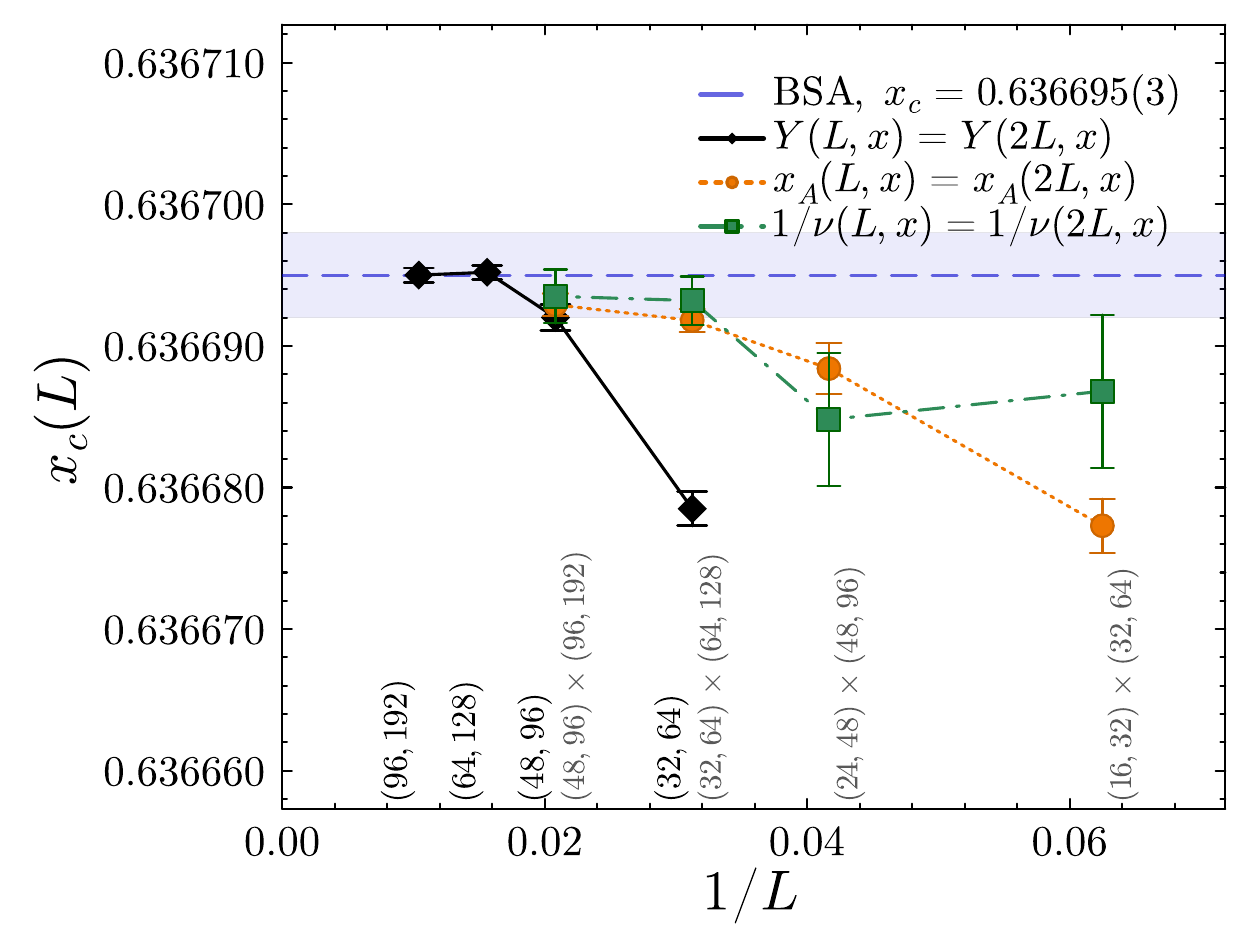}
    }\hfill

    \caption{\textbf{$x_c$ estimates from crossing points of different scaling functions -} The observables \textbf{(a)} $Y(L,x)$, \textbf{(b)} $1/\nu(L,x)$ and \textbf{(c)} $x_A(L,x)$ cross at finite-size critical points. The dashed lines in \textbf{(b)},\textbf{(c)} correspond to the XY values of the critical exponents. \textbf{(d)} The convergence of $x_c(L)$ for each observable along with the BSA value of $x_c$. For clarity, we write explicitly which $L$ values were used for each data point on the $1/L$ axis. The blue line is the BSA value of $x_c$ and the shaded blue region is its error.}
    \label{sup fig: pooled vs direct with crossings}
\end{figure*}

We display the crossing analysis for the above observables in \cref{subfig:crossings Y,subfig:crossings 1/nu,subfig:crossings xA}, and plot $x_c(L)$ for each of them as well as the BSA value in \cref{subfig:x_c flow all}. The different finite-size values of $x_c(L)$ agree well with each other for the system sizes at which they can be compared. Our estimate for $x_c$ is taken from the crossings of $Y$ for the two largest pairs of sizes, $x_c(L)\approx0.636695$, which have converged to within statistical error.

\subsection{Fitting with a leading correction to scaling }
\label{supp sec: fitting}

As stated in the main text, $Y(L,x_c(L)),1/\nu(L,x_c(L)),x_A(L,x_c(L))$ all converge to their corresponding universal values with some (effective) correction-to-scaling exponent $\omega$. Our goal in this section is to explain our fitting procedure for a single power law correction term. Concretely, we demonstrate that a single power law, i.e., an effective leading finite-size correction term, is appropriate to describe our data.

\begin{figure*}[b]
    \centering
    \subfloat[\label{subfig:Y joint 16}]{%
        \includegraphics[width=0.32\linewidth]{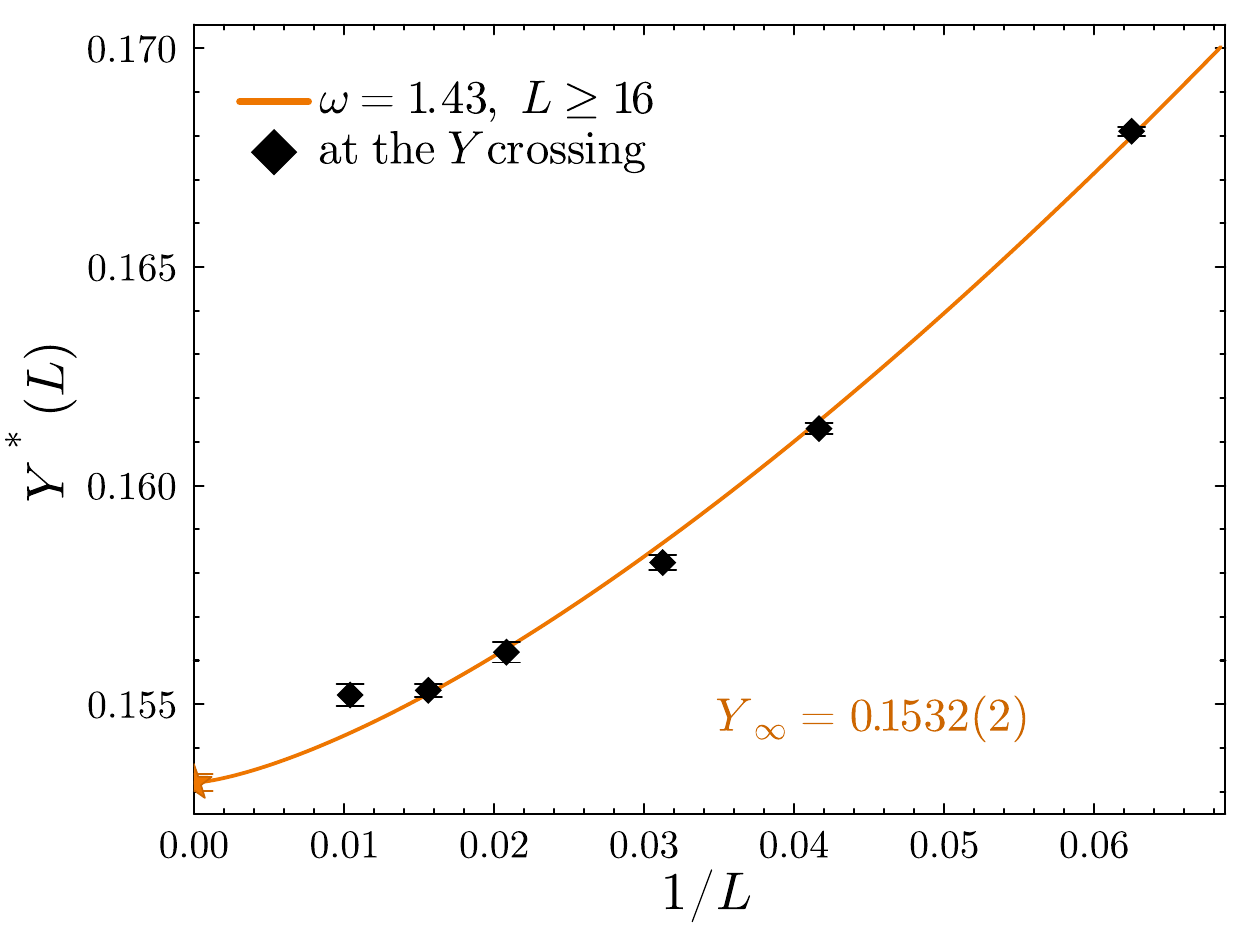}
    }\hfill
    \subfloat[\label{subfig:1/nu joint 16}]{%
        \includegraphics[width=0.32\linewidth]{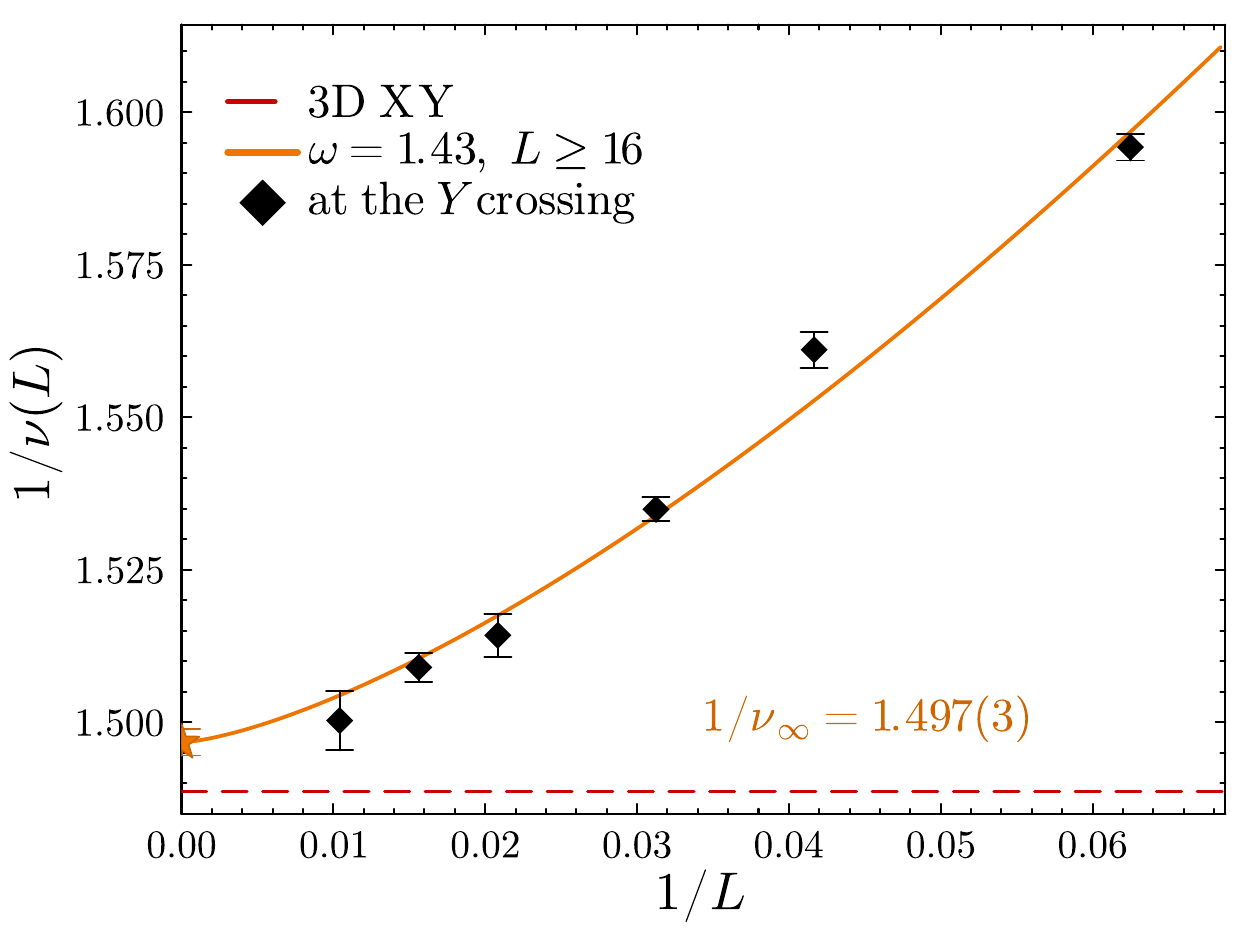}
    }\hfill
    \subfloat[\label{subfig:xA joint 16}]{%
        \includegraphics[width=0.32\linewidth]{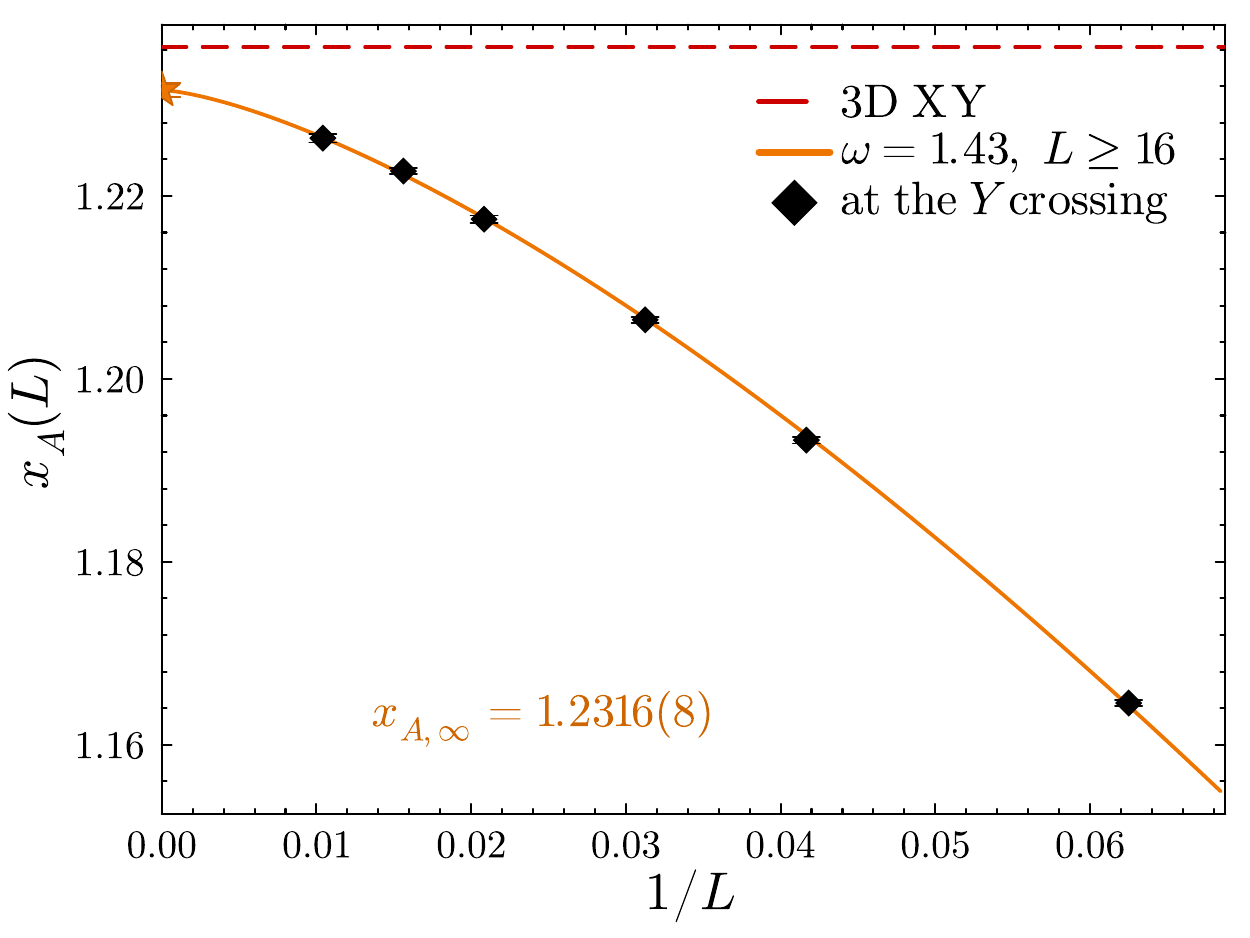}
    }
    \\[1ex]
    \subfloat[\label{subfig:Y joint 24}]{%
        \includegraphics[width=0.32\linewidth]{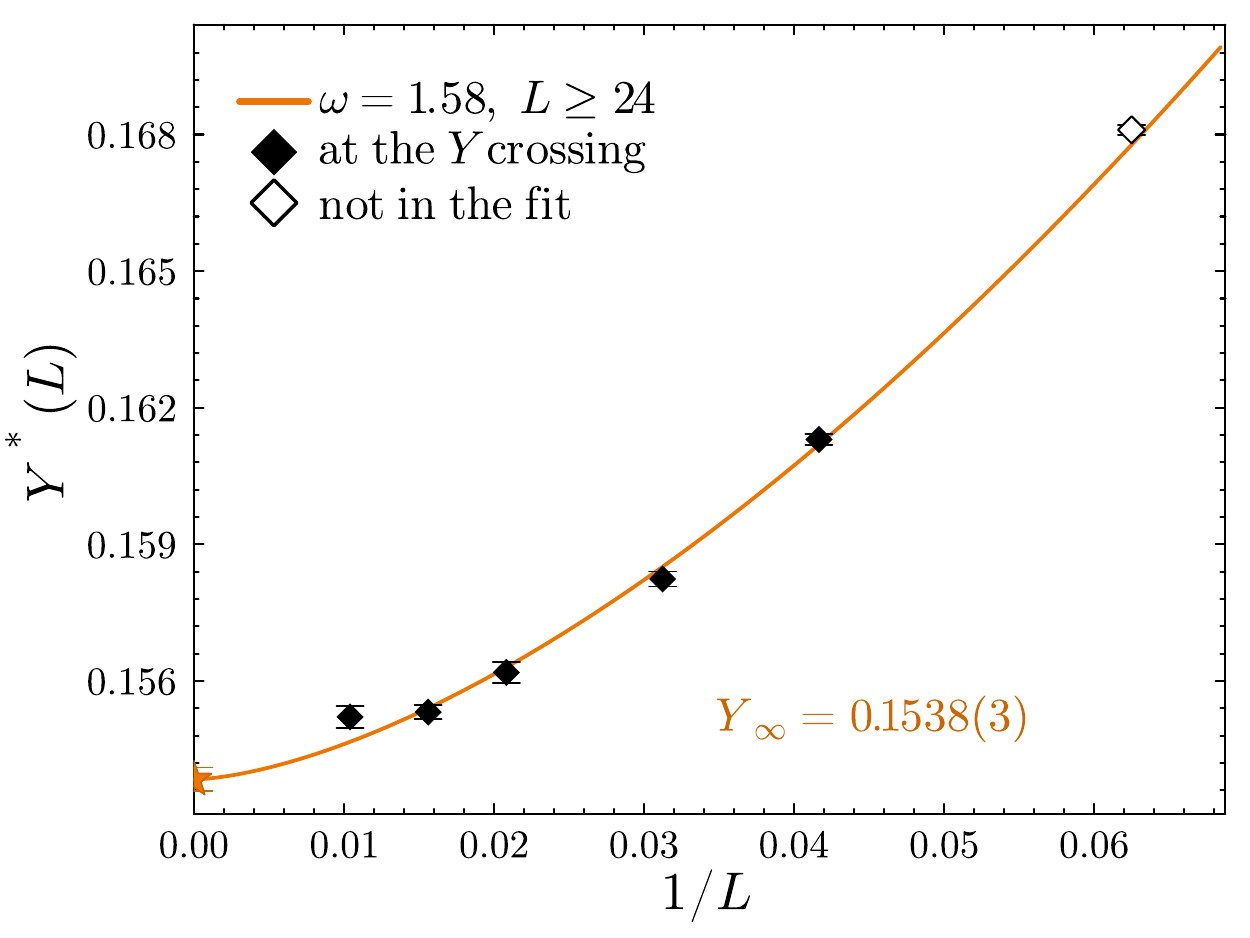}
    }\hfill
    \subfloat[\label{subfig:1/nu joint 24}]{%
        \includegraphics[width=0.32\linewidth]{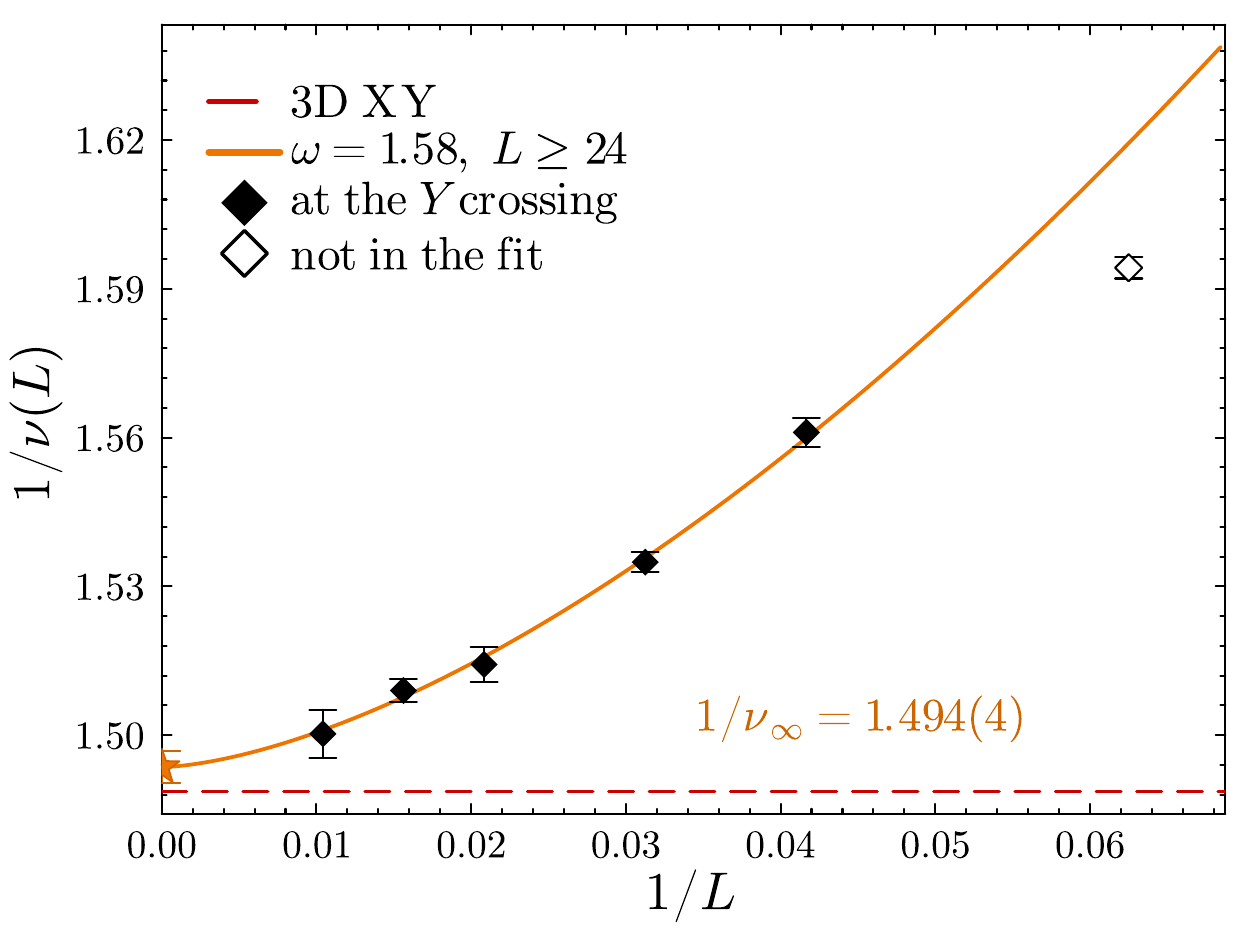}
    }\hfill
    \subfloat[\label{subfig:xA joint 24}]{%
        \includegraphics[width=0.32\linewidth]{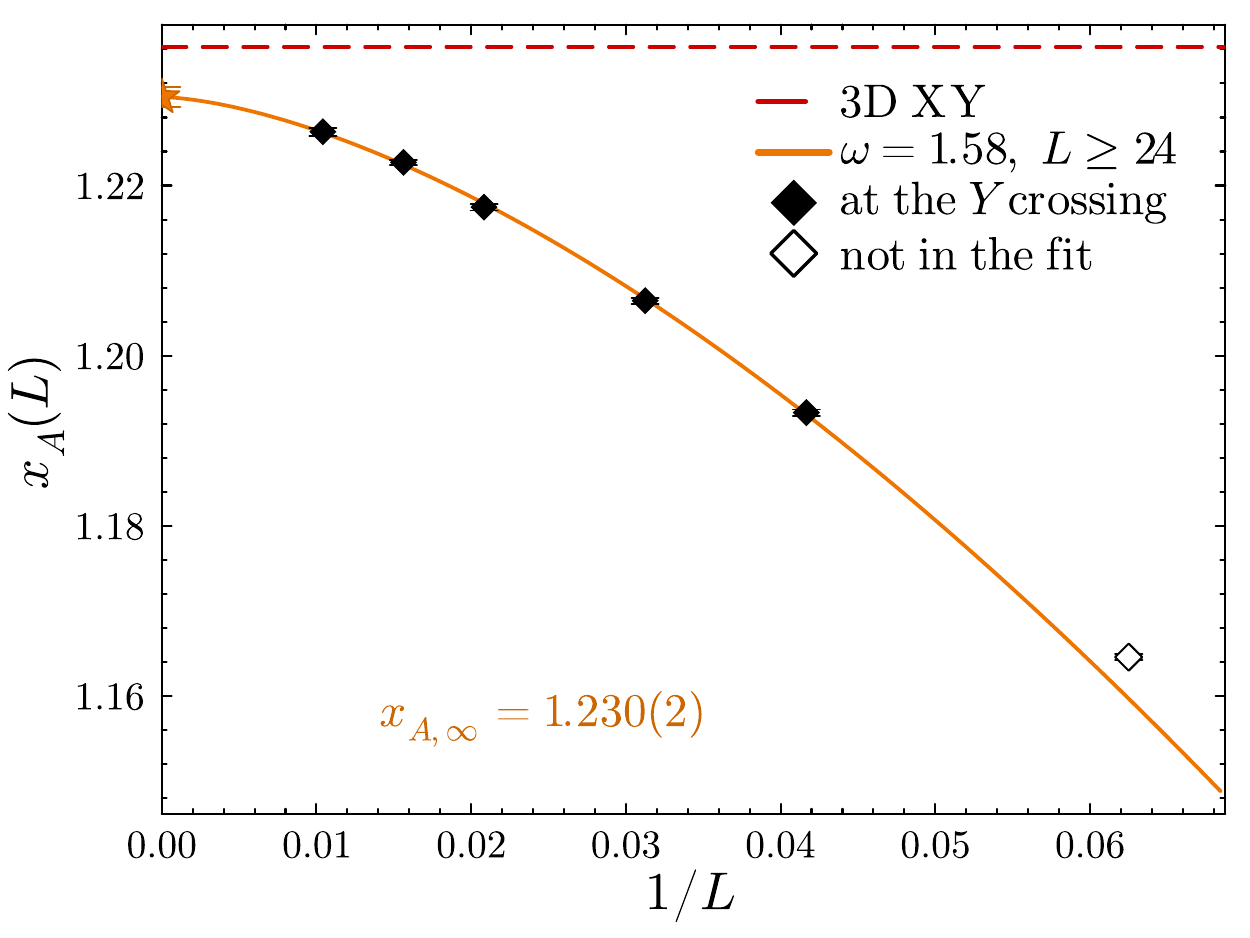}
    }
    \\[1ex]
    \subfloat[\label{subfig:Y joint 32}]{%
        \includegraphics[width=0.32\linewidth]{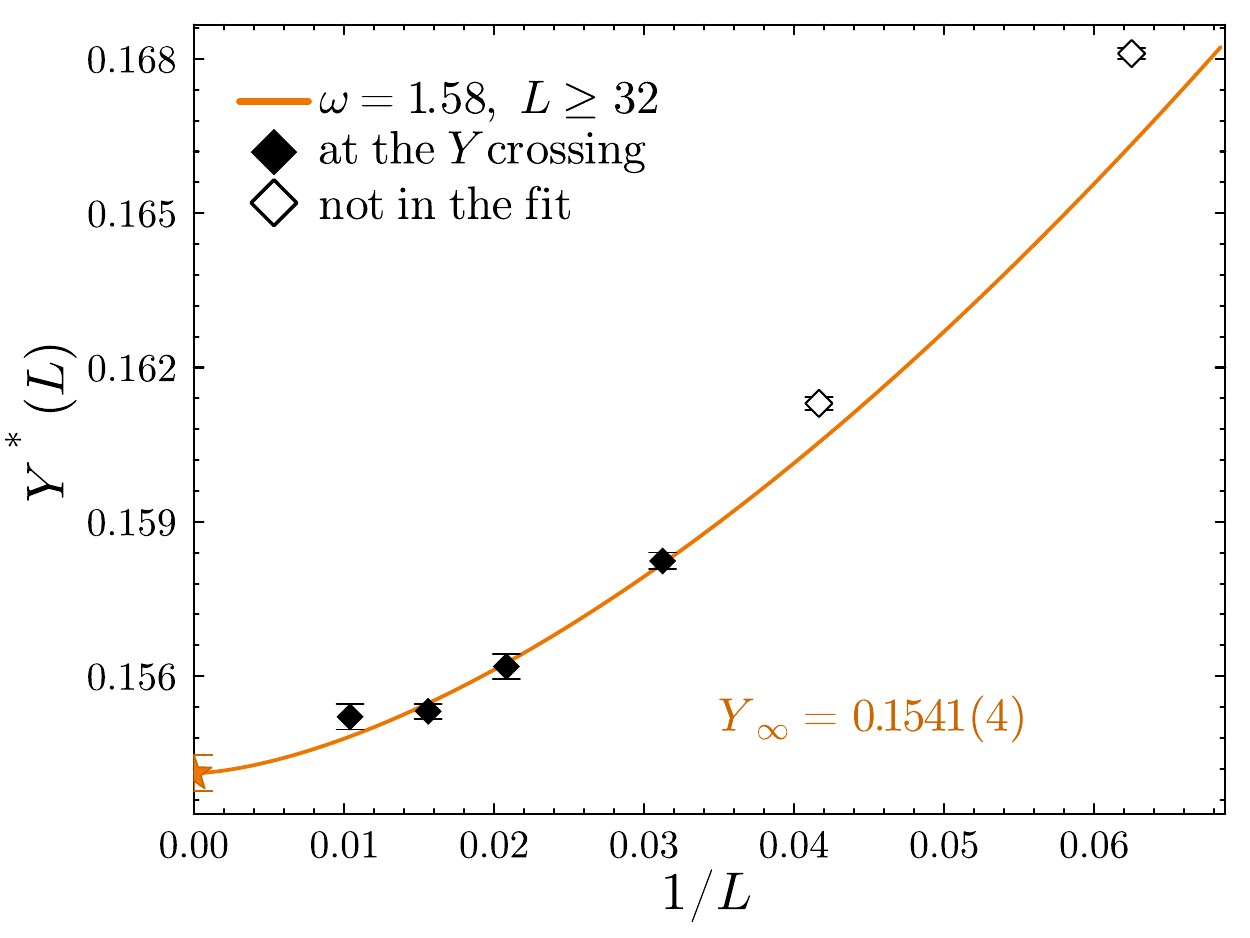}
    }\hfill
    \subfloat[\label{subfig:1/nu joint 32}]{%
        \includegraphics[width=0.32\linewidth]{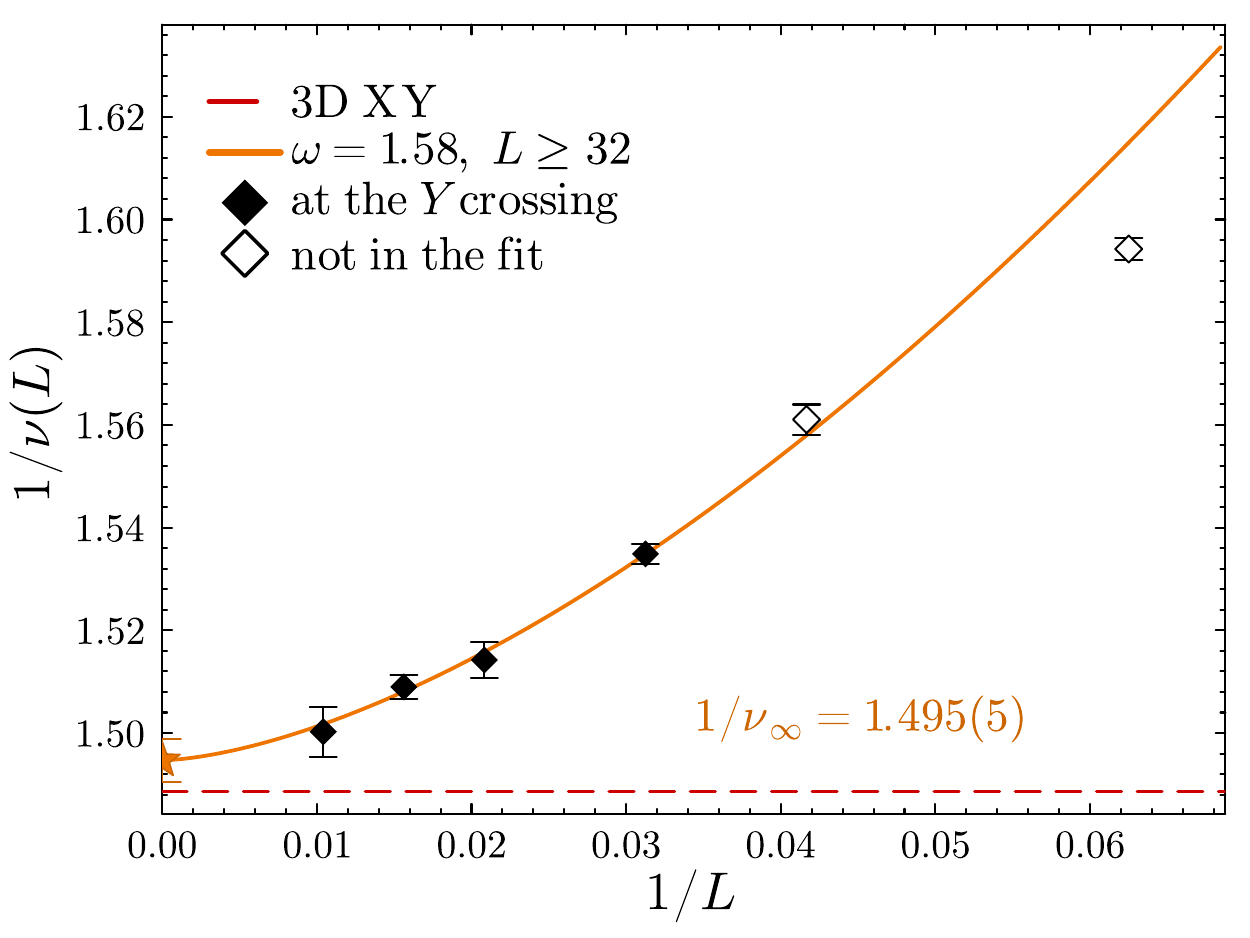}
    }\hfill
    \subfloat[\label{subfig:xA joint 32}]{%
        \includegraphics[width=0.32\linewidth]{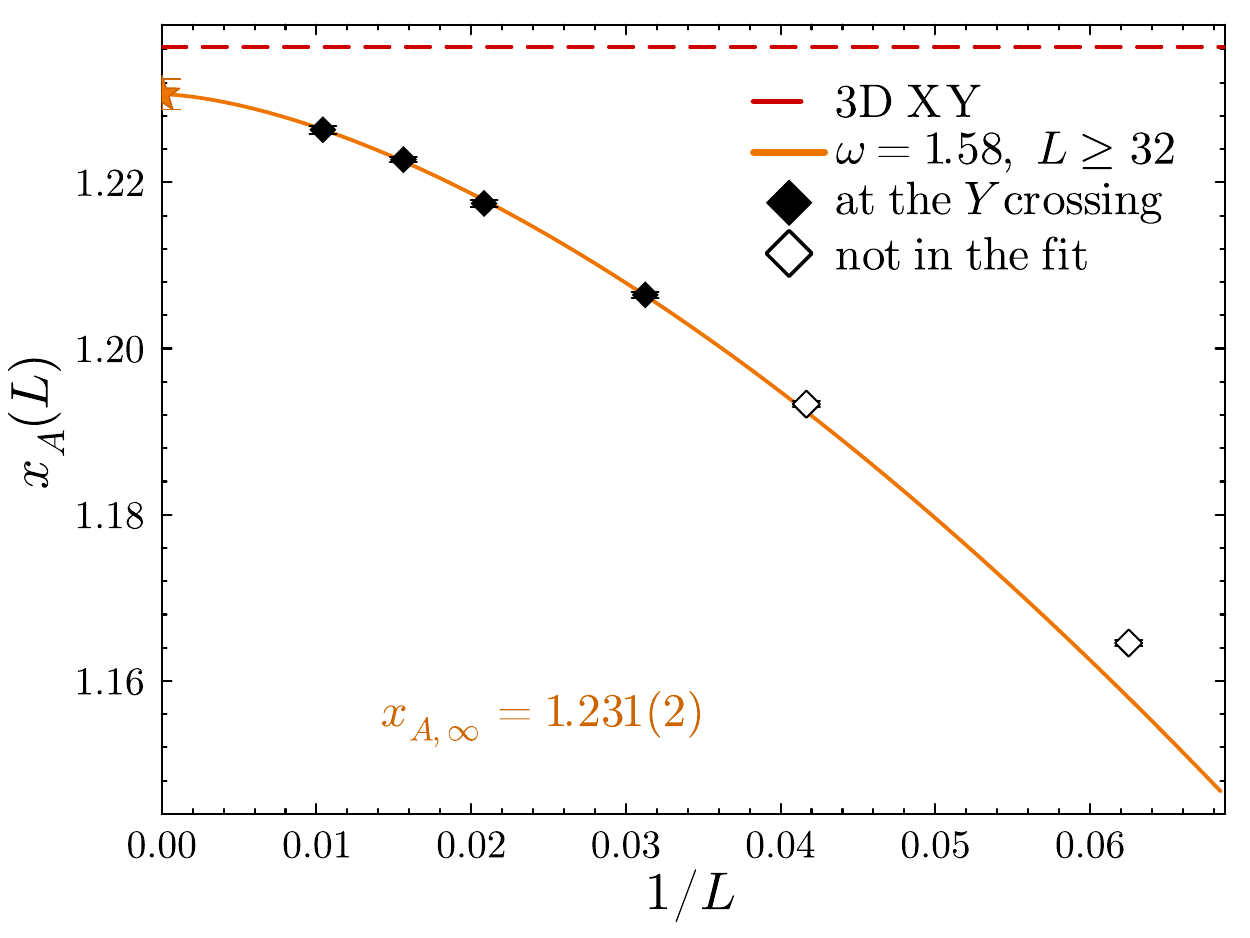}
    }
    \caption{\textbf{Joint power-law fit of $Y$, $1/\nu$ and $x_A$.}
    Rows correspond to $L_{\text{min}}=16$ (a--c), $L_{\text{min}}=24$ (d--f) and $L_{\text{min}}=32$ (g--i).}
    \label{sup fig: joint fits}
\end{figure*}

We assume the leading correction exponent $\omega$ is shared among all observables, and hence perform a joint fit. That is, we take $Y(L,x_c(L))=Y_\infty+aL^{-\omega}$, $1/\nu(L,x_c(L))=1/\nu+bL^{-\omega}$, and $x_A(L,x_c(L))=x_A+cL^{-\omega}$, and fit for $\omega,a,b,c,Y_\infty,1/\nu,x_A$ simultaneously. The consistency of this assumption is tested through the reduced $\chi^2$ of the joint fit, see \cref{tab:joint_fits}. We display those fits in \cref{sup fig: joint fits}. 

To find the correct range in which a single power law is a sufficient ansatz, we fit all pairs $(L,2L)$ with $L\geq L_{\text{min}}$ for systems of size $L_{\text{min}}=16,24,32$. For $L_\text{min}=24,32$ we find that $\omega$ is stable within the errors, indicating convergence towards the leading finite-size correction regime. As our data points are not independent, we use a reduced $\chi^2$ statistic that accounts for correlations among them \cite{bruno2023fits}. For $L_{\min}=16$ the fitted model does not provide a statistically acceptable description of the data, indicating that a single correction term is insufficient. For $L_{\min}=24,32$ the reduced $\chi^2$ is close to unity, indicating that a single correction term is sufficient in this range (see \cref{tab:joint_fits}). Conservatively, we report the critical exponent values as those obtained from the $L\geq32$ fits, and take their difference from $L\geq24$ as an estimate of the systematic error due to the choice of $L_{\text{min}}$.

\begin{table*}[b]
  \caption{Joint fit parameters for different values of $L_{\min}$. The fitted parameters are the finite-size correction exponent $\omega$, the universal amplitude $Y_\infty$, the critical exponents $1/\nu,x_A$, and the amplitudes $a,b,c$ used in the fits. Lastly, we display the reduced $\chi^2$.
  \label{tab:joint_fits}}
\begin{ruledtabular}
  \begin{tabular}{lD{.}{.}{-1}D{.}{.}{-1}D{.}{.}{-1}D{.}{.}{-1}D{.}{.}{-1}D{.}{.}{-1}D{.}{.}{-1}D{.}{.}{-1}}
    $L_{\min}$ & \multicolumn{1}{c}{$\omega$} & \multicolumn{1}{c}{$Y_{\infty}$} & \multicolumn{1}{c}{$1/\nu$} & \multicolumn{1}{c}{$x_A$} & \multicolumn{1}{c}{$a$} & \multicolumn{1}{c}{$b$} & \multicolumn{1}{c}{$c$} & \multicolumn{1}{c}{$\chi^2_{\text{red}}$} \\
    \colrule
    $16$ & 1.43(5) & 0.1532(2) & 1.497(3) & 1.2316(8) & 0.78(9) & 5.3(7) & -3.6(4) & 3.54 \\
    $24$ & 1.6(2) & 0.1538(3) & 1.494(4) & 1.230(2) & 1.1(4) & 10\rlap{$(4)$} & -6\rlap{$(2)$} & 1.66 \\
    $32$ & 1.6(3) & 0.1541(4) & 1.495(5) & 1.231(2) & 1.0(8) & 10\rlap{$(8)$} & -6\rlap{$(5)$} & 1.26 \\  \end{tabular}
  \end{ruledtabular}
\end{table*}

\subsection{Details regarding curve collapse analysis}
\label{supp sec: BSA}

In the main text, we report critical exponents extracted from the finite-size flow of RG-invariant quantities at the crossing points of $x_c(L)$; these constitute our most reliable estimates. Here we describe complementary curve collapse analysis, using the Bayesian Scaling Analysis (BSA) approach \cite{harada2011bayesian,harada2015kernel}. Unlike the crossing-point analysis, which uses data only at $x_c(L)$ and extrapolates explicitly in $L$, the BSA infers $x_c$, $1/\nu$, $\omega$, and the scaling functions simultaneously from a single nonlinear optimization over all data with $|\zeta|\le\zeta_0$ and $L\ge L_{\min}$. Its estimates therefore carry a systematic uncertainty that is difficult to quantify. As a result, the BSA estimate of $1/\nu$ obtained below lies about $1.3\%$ above the value quoted in the main text. The uncertainty we quote for the BSA reflects only the spread across the hyperparameter choices we explored and should not be read as the complete error.

Unless otherwise stated, we consider the scaling ansatz $\frac{\xi_A}{L}(x,L)=f(\zeta)+L^{-\omega}h(\zeta)$, which includes a correction to scaling controlled by the exponent $\omega$. 

\begin{figure*}[t]
    \centering
    \subfloat[\label{subfig:z_0p10}]{%
        \includegraphics[width=0.32\linewidth]{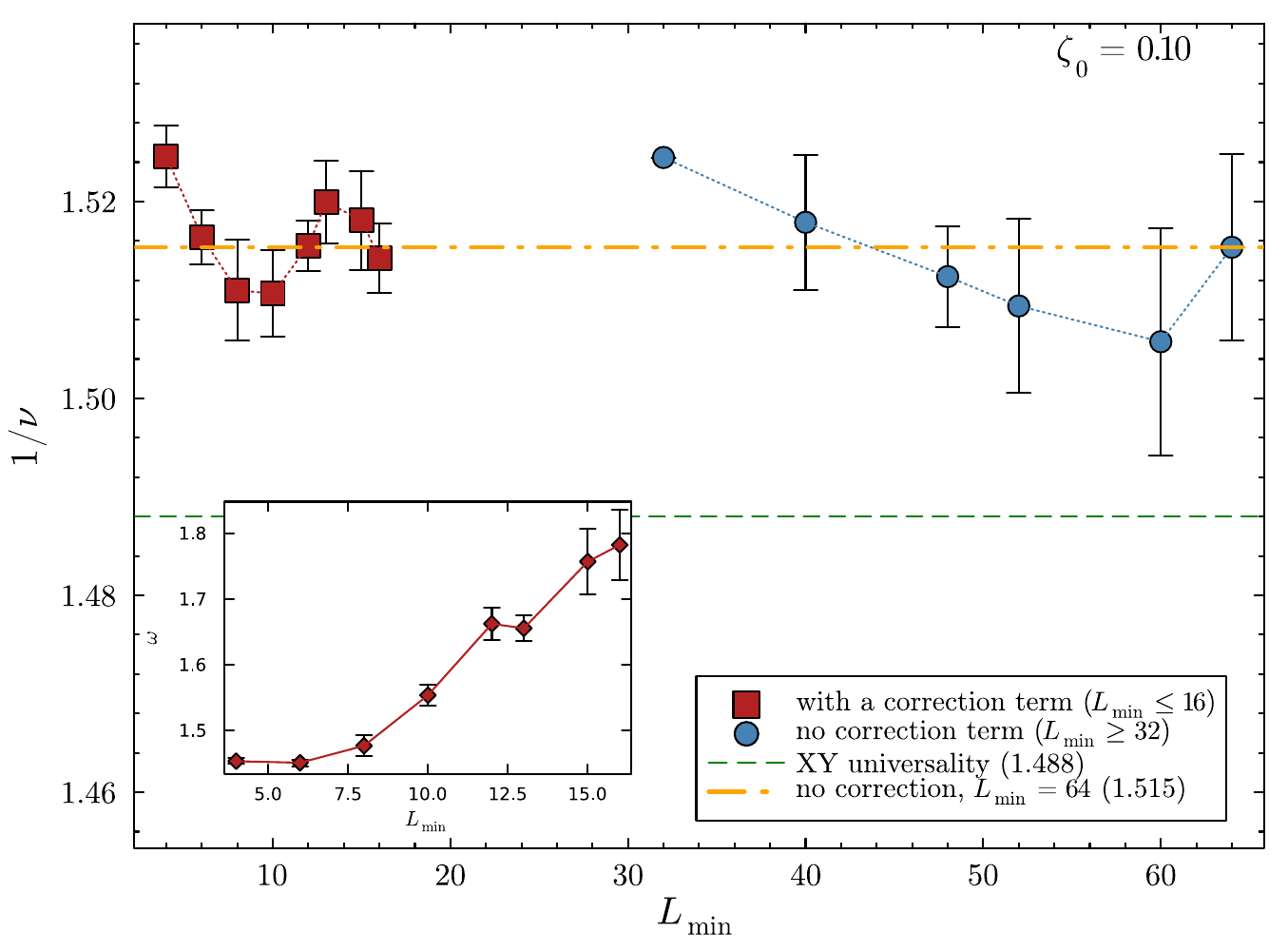}
    }\hfill
    \subfloat[\label{subfig:z_0p20}]{%
        \includegraphics[width=0.32\linewidth]{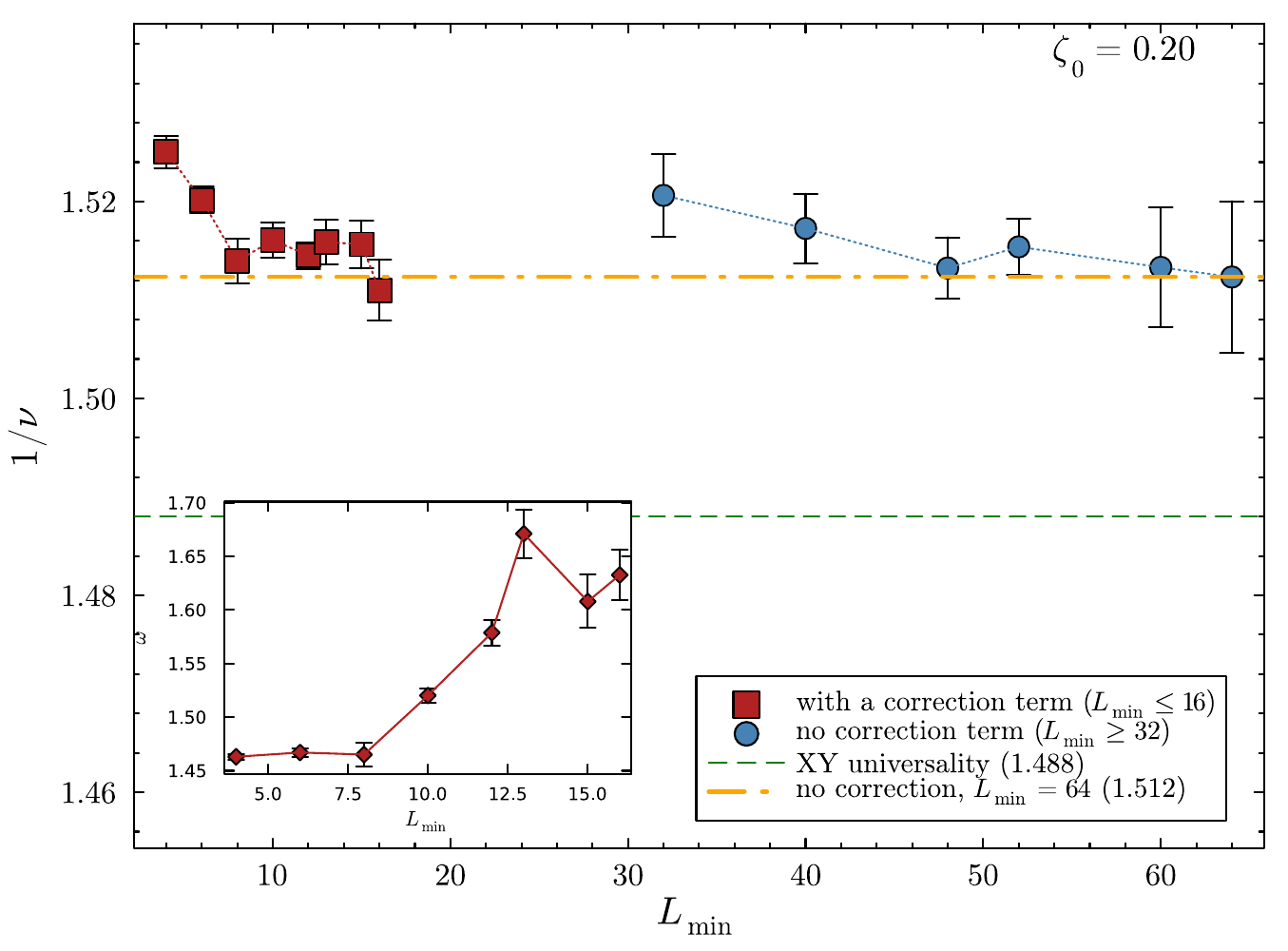}
    }\hfill
    \subfloat[\label{subfig:z_0p30}]{%
        \includegraphics[width=0.32\linewidth]{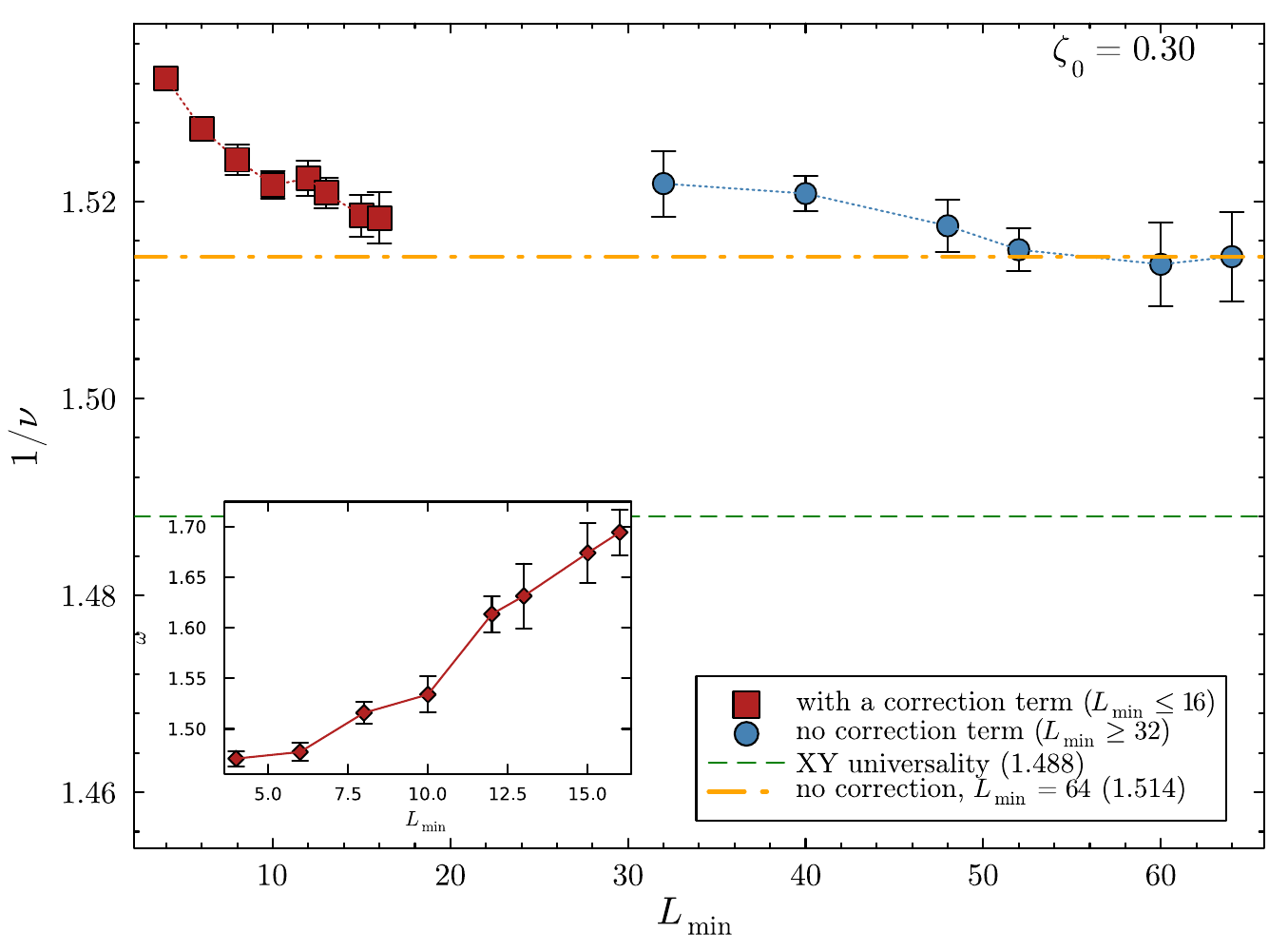}
    }\hfill
    \caption{\textbf{$1/\nu$ estimates for different scaling windows and minimal system sizes} - Curve collapse estimates for $1/\nu$ using BSA, (a) $\zeta_0=0.1$, (b) $\zeta_0=0.2$, and (c) $\zeta_0=0.3$. Estimates of $1/\nu$ with a correction term (red) converge to a plateau roughly at $L_{\text{min}}=10$. Estimates without a correction term (blue) converge roughly at $L_{\text{min}}=48$. The values of the correction-to-scaling exponent $\omega$ are displayed in the inset.} 
    \label{sup fig: BSA vs z_0}
\end{figure*}

Beyond the hyperparameters underlying the Gaussian process kernel definition \cite{harada2011bayesian,harada2015kernel}, the two additional hyperparameters explored are the scaling window from which data points are included, $\zeta\in[-\zeta_0,\zeta_0]$, and the minimal system size included in the fit, $L_{\text{min}}$. We expect subleading corrections to scaling to progressively decrease as we increase $L_{\text{min}}$. We compare the results for different choices of these parameters with and without correction to scaling in \cref{tab:invnu_vs_Lmin_z0} and \cref{sup fig: BSA vs z_0}. 

As $L_{\text{min}}$ increases from $4$ to $16$, the effect of higher-order corrections to scaling (beyond $\omega$) becomes negligible. This is evident in the plateau of $1/\nu$ as a function of $L_{\text{min}}$ seen for all values of $\zeta_0$ in \cref{sup fig: BSA vs z_0}. Further increasing  $L_{\text{min}}$ reduces the correction to scaling such that it becomes comparable to, or even smaller than, the accuracy of our data. Consequently, estimating $\omega$ becomes unstable due to a low signal-to-noise ratio. Therefore, for $L_{\text{min}}\geq32$ we fit the data to a scaling ansatz without a correction to scaling term. Indeed, as we increase $L_{\text{min}}$ the critical exponents reach a plateau (mainly for $\zeta_0=0.2,0.3$), indicating a convergence due to the smallness of the correction terms in this limit. Crucially, the fits with and without a correction term are in good agreement, suggesting a control over the correction to scaling term.

Overall, we estimate $1/\nu=1.515(5)$, where the uncertainty reflects the spread across our choices of hyperparameters and scaling ansatz considered above. 

\begin{table*}[t]
  \caption{Summary of BSA estimates of $1/\nu$ for different values of $L_{\text{min}}$ and $\zeta_0$, with and without a correction term. 
  \label{tab:invnu_vs_Lmin_z0}}
  \begin{ruledtabular}
  \begin{tabular}{lD{.}{.}{-1}D{.}{.}{-1}D{.}{.}{-1}D{.}{.}{-1}D{.}{.}{-1}}
    $L_{\min}$ & \multicolumn{1}{c}{$\zeta_0 = 0.10$} & \multicolumn{1}{c}{$\zeta_0 = 0.15$} & \multicolumn{1}{c}{$\zeta_0 = 0.20$} & \multicolumn{1}{c}{$\zeta_0 = 0.25$} & \multicolumn{1}{c}{$\zeta_0 = 0.30$} \\
    \colrule
    \multicolumn{6}{l}{With a correction term ($L_{\min} \leq 16$)} \\
    $4$ & 1.525(3) & 1.5238(7) & 1.525(2) & 1.529(1) & 1.532(1) \\
    $6$ & 1.516(3) & 1.518(2) & 1.520(1) & 1.5235(9) & 1.527(1) \\
    $8$ & 1.511(5) & 1.517(1) & 1.514(2) & 1.5179(9) & 1.524(2) \\
    $10$ & 1.511(4) & 1.512(3) & 1.516(2) & 1.517(2) & 1.522(1) \\
    $12$ & 1.515(3) & 1.514(2) & 1.515(1) & 1.517(2) & 1.522(2) \\
    $13$ & 1.520(4) & 1.519(3) & 1.516(2) & 1.517(2) & 1.521(2) \\
    $15$ & 1.518(5) & 1.515(4) & 1.516(2) & 1.517(2) & 1.519(2) \\
    $16$ & 1.514(4) & 1.513(4) & 1.511(3) & 1.518(2) & 1.518(3) \\
    \colrule
    \multicolumn{6}{l}{No correction term ($L_{\min} \geq 32$)} \\
    $32$ & 1.52(1) & 1.516(3) & 1.521(4) & 1.520(3) & 1.522(3) \\
    $40$ & 1.518(7) & 1.518(4) & 1.517(4) & 1.518(3) & 1.521(2) \\
    $48$ & 1.512(5) & 1.509(7) & 1.513(3) & 1.516(4) & 1.518(3) \\
    $52$ & 1.509(9) & 1.507(6) & 1.515(3) & 1.516(4) & 1.515(2) \\
    $60$ & 1.51(1) & 1.50(1) & 1.513(6) & 1.515(4) & 1.514(4) \\
    $64$ & 1.515(9) & 1.520(5) & 1.512(8) & 1.512(7) & 1.514(5) \\
  \end{tabular}
  \end{ruledtabular}
\end{table*}

\begin{figure*}[t]
    \centering
    \subfloat[\label{subfig:xc BSA z_0p10}]{%
        \includegraphics[width=0.32\linewidth]{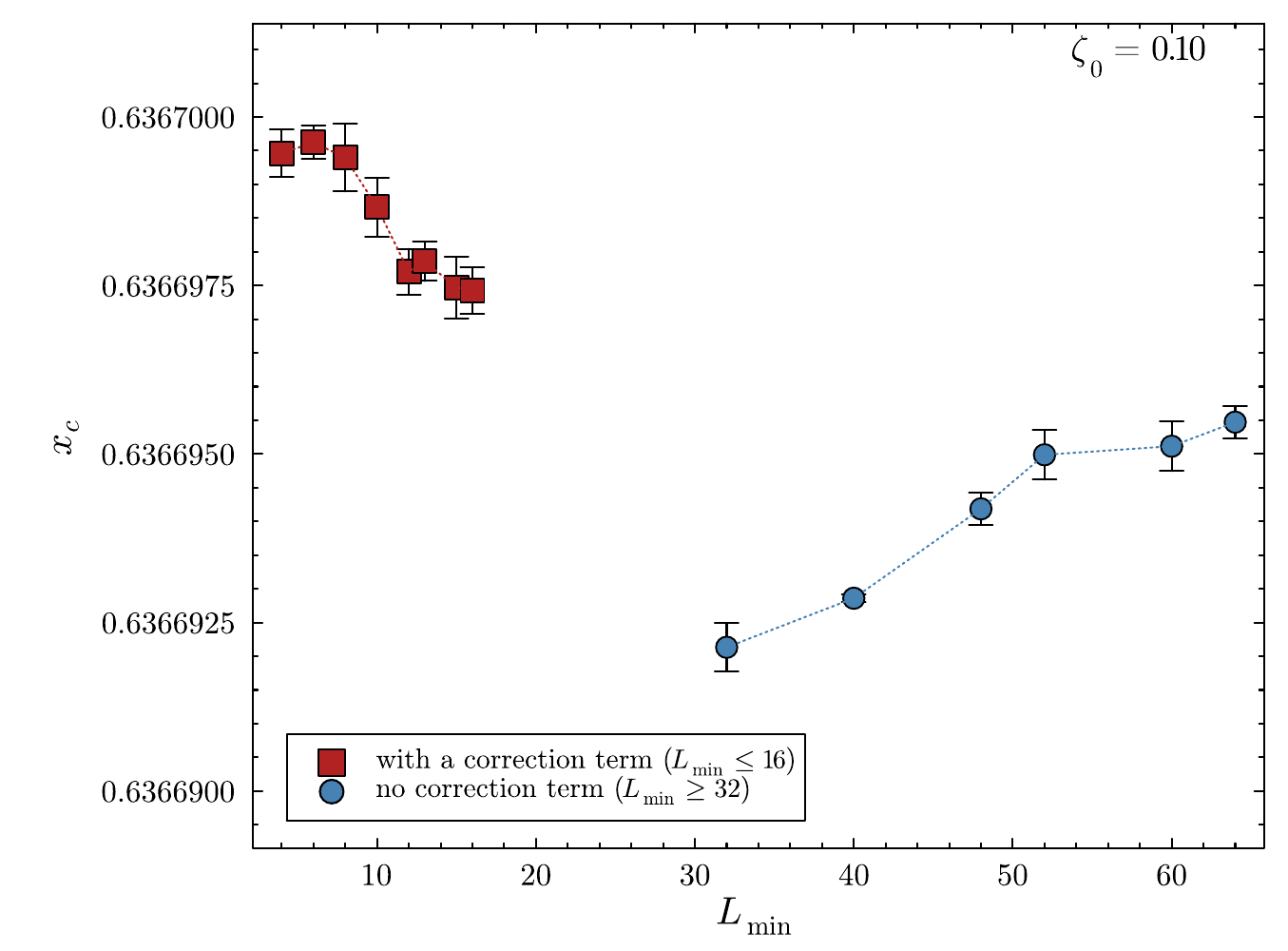}
    }\hfill
    \subfloat[\label{subfig:xc BSA z_0p20}]{%
        \includegraphics[width=0.32\linewidth]{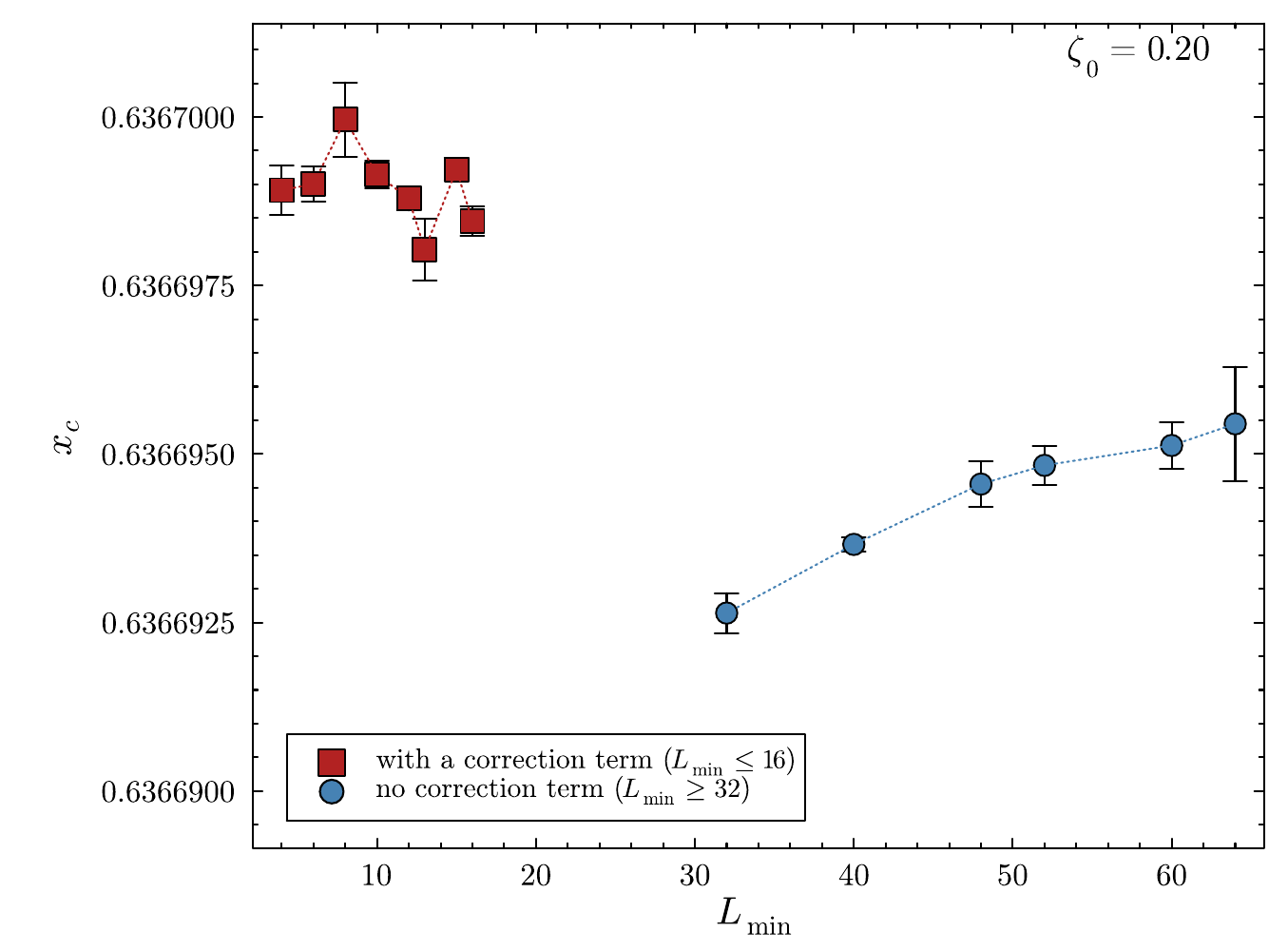}
    }\hfill
    \subfloat[\label{subfig:xc BSA z_0p30}]{%
        \includegraphics[width=0.32\linewidth]{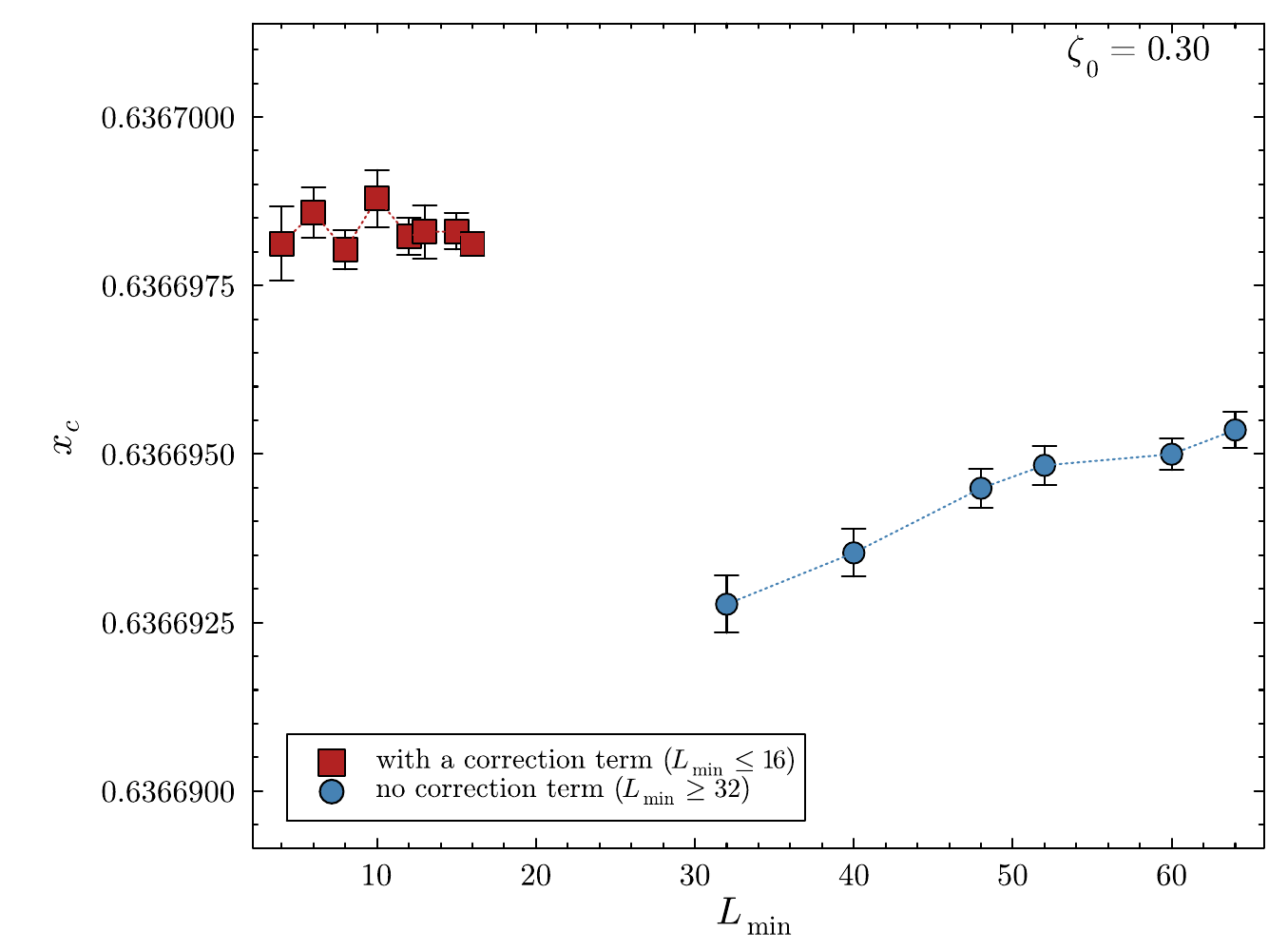}
    }\hfill
    \caption{\textbf{$x_c$ estimates for different scaling window and minimal system size -} The critical points obtained from BSA converge around $x_c=0.636695$ for fits without a correction term (blue), and to $x_c=0.636698$ with a correction term (red). This contributes to the systematic error in the BSA value of $x_c$.}
    \label{sup fig: BSA xc}
\end{figure*}

In addition, the BSA provides an estimate for the MCP, $x_c$, as shown in \cref{sup fig: BSA xc}. We obtain the BSA estimate $x_c=0.636695(3)$ where the error is the systematic error from different choices of $\zeta_0$ as well as the difference between the correction and no-correction to scaling fits. 

\textbf{Polynomial Fitting -} As a cross-check of the BSA, we use a simple polynomial model for the universal scaling function $\frac{\xi_A(x,L)}{L}=p(\zeta)+cL^{-\omega}$, with $p(\zeta)$ being a second-order polynomial. This model includes a finite-size correction to scaling with a constant (independent of $\zeta$) prefactor. For this reason, it is applicable only in the vicinity of the critical point, which limits the scaling window using this analysis to $|\zeta|\leq 0.15$. We find that the results depend very weakly on the polynomial degree up to $\deg p(\zeta)=4$, and fix $\deg p(\zeta)=2$.

\begin{figure*}[t]
    \centering
    \subfloat[\label{subfig:poly deg 2 z 0p10}]{%
        \includegraphics[width=0.32\linewidth]{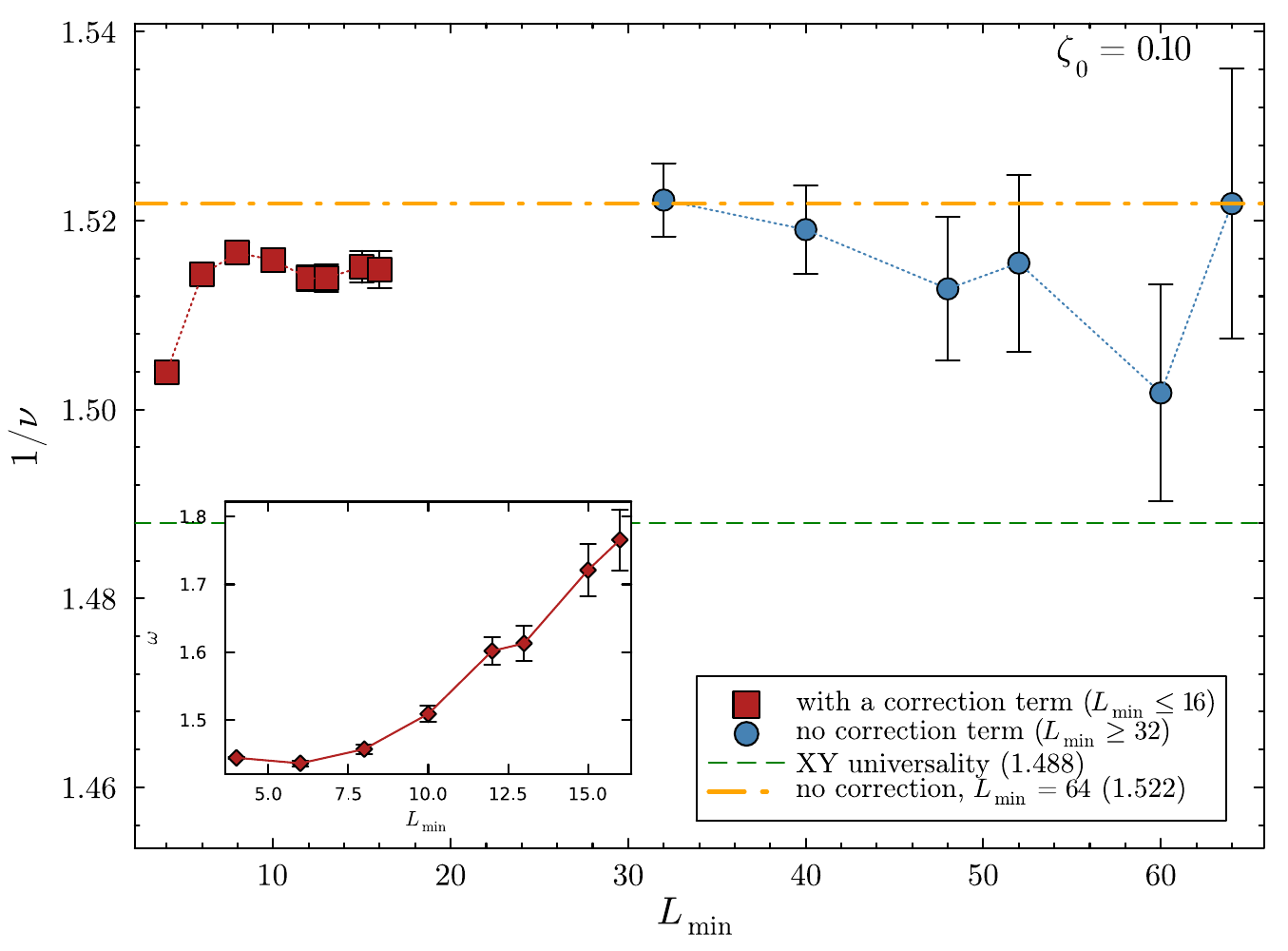}
    }
    \subfloat[\label{subfig:poly deg 2 z 0p15}]{%
        \includegraphics[width=0.32\linewidth]{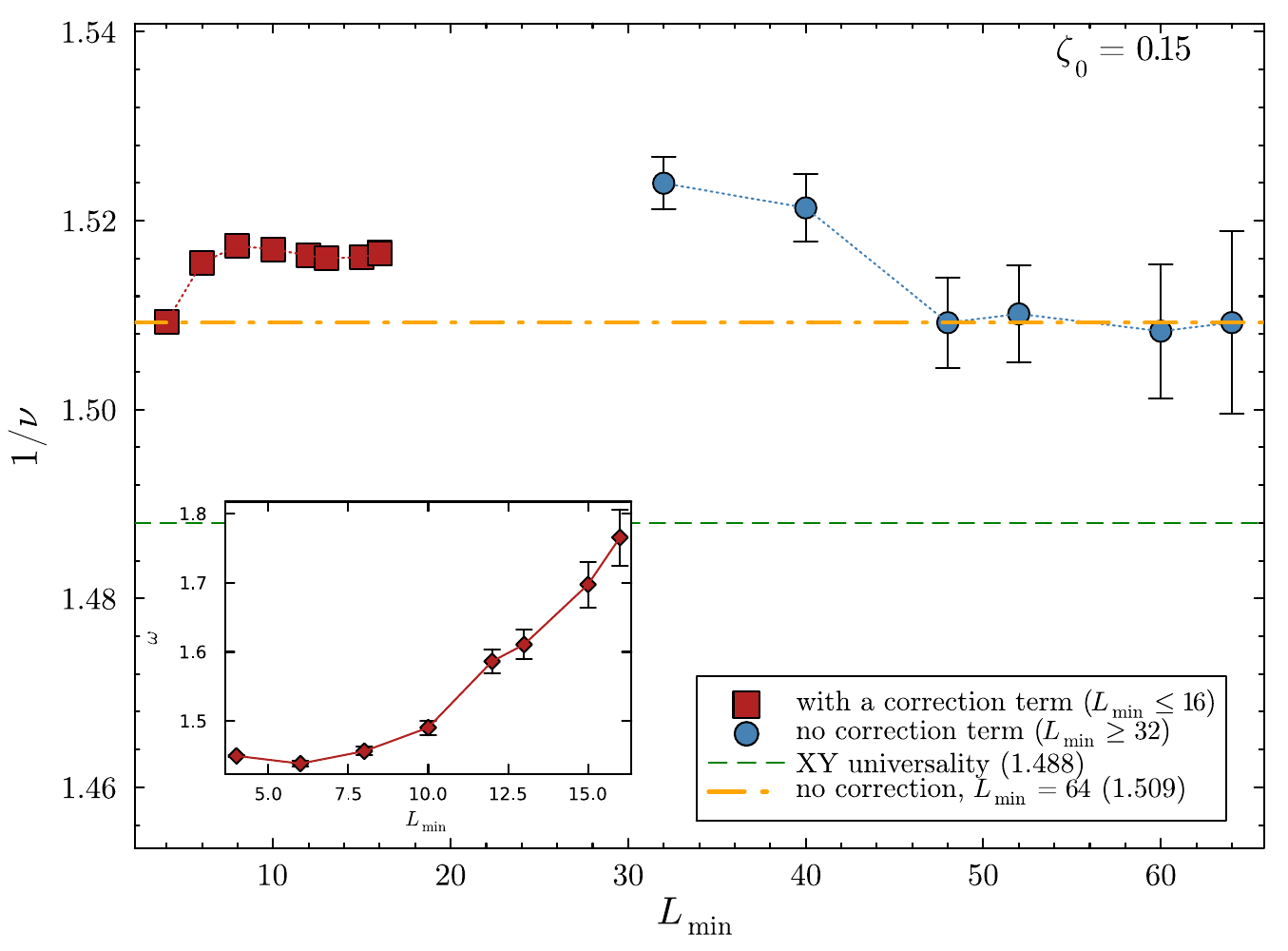}
    }\hfill
    \caption{\textbf{$1/\nu$ estimates using a polynomial model for different scaling window and minimal system size} - Estimates of $1/\nu$ obtained by modeling the scaling function with a degree-2 polynomial, with (red) and without (blue) a correction-to-scaling term. The results are qualitatively and quantitatively similar to those of the BSA. The values of the leading correction to scaling exponent $\omega$ are shown in the inset.}
    \label{sup fig: polynomial method 1/nu values}
\end{figure*}

The results are displayed in \cref{sup fig: polynomial method 1/nu values}, where estimates of both $1/\nu$ and $\omega$ and their dependence on minimal system size, as well as the use of correction to scaling are in good agreement with the BSA.

\end{document}